\documentclass[journal]{IEEEtran}
\usepackage{amsmath,amssymb,amsfonts}
\usepackage{graphicx}
\usepackage{bm}
\usepackage{cite}
\usepackage{booktabs}
\usepackage{array}
\usepackage{multirow}
\usepackage[final]{microtype}
\usepackage{pgfplots}
\pgfplotsset{compat=1.17}
\usepgfplotslibrary{groupplots,fillbetween}
\usetikzlibrary{calc,positioning,arrows.meta,decorations.pathreplacing,decorations.markings}
\usepackage[ruled,linesnumbered,noend]{algorithm2e}
\usepackage{dblfloatfix}
\usepackage{placeins}
\usepackage{balance}

\newcommand{\Hhat}{\widehat{\mathbf{H}}}
\newcommand{\Hsync}{\widetilde{\mathbf{H}}}
\newcommand{\Hres}{\mathbf{H}^{\mathrm{res}}}
\newcommand{\ue}{\mathrm{UE}}
\newcommand{\bs}{\mathrm{BS}}
\newcommand{\cv}{\mathrm{CV}}

\newcommand{\Eqref}[1]{Eq.~\eqref{#1}}
\newcommand{\Eqsref}[2]{Eqs.~\eqref{#1}--\eqref{#2}}
\graphicspath{{figure/}}

\definecolor{plotBlue}{RGB}{0,115,189}
\definecolor{plotRed}{RGB}{217,84,26}
\definecolor{plotGreen}{RGB}{51,158,77}
\definecolor{plotAmber}{RGB}{237,176,33}
\definecolor{plotOrange}{RGB}{230,159,0}
\definecolor{plotGray}{RGB}{115,115,115}
\definecolor{plotInk}{RGB}{38,38,38}
\definecolor{plotGrid}{RGB}{229,229,229}
\definecolor{plotViolet}{RGB}{126,47,142}
\definecolor{plotCyan}{RGB}{25,140,168}
\pgfplotsset{
  journal axis/.style={
    width=\columnwidth,
    height=5.05cm,
    xmin=0,
    ymin=0,
    ymax=1,
    axis on top,
    grid=major,
    major grid style={draw=plotGrid,line width=0.4pt},
    axis line style={draw=plotInk,line width=0.6pt},
    tick style={draw=plotInk,line width=0.6pt},
    tick align=inside,
    tick label style={font=\scriptsize,text=plotInk},
    label style={font=\footnotesize,text=plotInk},
    title style={font=\footnotesize,text=plotInk,yshift=-2pt},
    legend cell align=left,
    legend style={
      font=\scriptsize,
      fill=white,
      fill opacity=1,
      draw=black,
      line width=0.45pt,
      text opacity=1,
      inner sep=2.5pt,
      row sep=1.2pt
    }
  },
  proposed line/.style={plotBlue,line width=1.5pt,
    mark=*,mark size=1.7pt,mark repeat=10,mark phase=1,
    mark options={solid,fill=plotBlue,draw=plotBlue}},
  secondary line/.style={plotGreen,line width=1.4pt,
    dash pattern=on 5pt off 2pt on 1pt off 2pt,
    mark=triangle*,mark size=2.2pt,mark repeat=10,mark phase=1,
    mark options={solid,fill=plotGreen,draw=plotGreen}},
  baseline line/.style={plotRed,line width=1.4pt,
    dash pattern=on 5pt off 3pt,
    mark=square*,mark size=1.7pt,mark repeat=10,mark phase=1,
    mark options={solid,fill=plotRed,draw=plotRed}},
  reference line/.style={plotGray,line width=0.9pt,dash pattern=on 4pt off 2.5pt}
}
\tikzset{reference line/.style={plotGray,line width=0.9pt,dash pattern=on 4pt off 2.5pt}}

\pgfplotsset{
  panel axis/.style={
    axis on top,
    grid=major,
    major grid style={draw=plotGrid,line width=0.4pt},
    minor grid style={draw=plotGrid,line width=0.25pt},
    axis line style={draw=plotInk,line width=0.6pt},
    tick style={draw=plotInk,line width=0.6pt},
    tick align=inside,
    tick label style={font=\scriptsize,text=plotInk},
    label style={font=\footnotesize,text=plotInk},
    title style={font=\scriptsize,text=plotInk,yshift=-1.5pt},
    legend cell align=left,
    legend style={
      font=\scriptsize,fill=white,fill opacity=0.94,draw=plotInk,
      line width=0.4pt,text opacity=1,inner sep=2pt,row sep=0.8pt,
      legend cell align=left
    }
  },
  proposed mark/.style={plotBlue,line width=1.45pt,
    mark=*,mark size=1.9pt,mark options={solid,fill=plotBlue,draw=plotBlue}},
  baseline mark/.style={plotRed,line width=1.3pt,dash pattern=on 5pt off 3pt,
    mark=square*,mark size=1.9pt,mark options={solid,fill=plotRed,draw=plotRed}},
  secondary mark/.style={plotGreen,line width=1.3pt,
    dash pattern=on 5pt off 2pt on 1pt off 2pt,
    mark=triangle*,mark size=2.4pt,mark options={solid,fill=plotGreen,draw=plotGreen}},
  uav marks/.style={only marks,mark=*,mark size=1.7pt,
    draw=plotBlue,fill=plotBlue!42!white,line width=0.5pt},
  bird marks/.style={only marks,mark=*,mark size=1.7pt,
    draw=plotRed,fill=plotRed!42!white,line width=0.5pt}
}
\makeatletter\g@addto@macro\normalsize{\setlength\abovedisplayskip{4pt plus 2pt minus 2pt}\setlength\belowdisplayskip{4pt plus 2pt minus 2pt}}\makeatother
\usepackage{adjustbox}
\newlength{\suppfigw}
\begin{document}
\bstctlcite{IEEEexample:BSTcontrol}

\title{Multistatic UAV Detection, Localization, and Velocity Estimation from 5G Uplink Pilots}

\author{Wenyu~Huang,~\IEEEmembership{Graduate Student Member,~IEEE}, Nuria~Gonz\'alez-Prelcic,~\IEEEmembership{Fellow,~IEEE}, Vishnu~Ratnam,~\IEEEmembership{Member,~IEEE}, Murat~Bayraktar,~\IEEEmembership{Member,~IEEE}, and~Charlie~Jianzhong~Zhang,~\IEEEmembership{Fellow,~IEEE}\thanks{W. Huang and N. Gonz\'alez-Prelcic are with the Department of Electrical and Computer
Engineering, University of California San Diego, USA. V. Ratnam, M. Bayraktar and
C. J. Zhang are with the Standards and Mobility Innovation Lab, Samsung Research America, USA.
This work was supported in part by Samsung Research America.}}
\maketitle
\begin{abstract}
Uplink sounding reference signals (SRS) give a base station (BS) several bistatic views of an unmanned aerial vehicle (UAV) without a dedicated sensing waveform. However, the channel estimates exported by a standard receiver carry timing, phase, gain, and frequency-reference residuals that differ across user equipments (UEs) and SRS occasions, and the UAV echo is weak on every link, so detecting on each link before fusion can discard it. We present FUSE, a BS receiver that uses the line-of-sight path of each UE to restore slow-time coherence and combines geometrically consistent evidence from all UEs before a detection threshold. Position follows from the BS arrival direction and the fused bistatic range, and velocity from the rate of change of the arrival direction, which avoids the Doppler bias of reflected paths. In a statistical channel, FUSE localizes the UAV within $10$\,m in $98$ of $100$ trials, with one false declaration in $100$ target-free scenes, and meets both the $10$\,m and $5$\,m/s limits in $96$ of $100$ trials, against at most $11$ of $40$ for detection before fusion. In an urban digital twin, FUSE declares $40$ of $42$ coherent processing intervals (CPIs), all within $10$\,m, and the median position and velocity errors of the declared CPIs are $1.6$\,m and $1.6$\,m/s.
\end{abstract}

\section{Introduction}\label{sec:intro}
\IEEEPARstart{U}{nmanned} aerial vehicles (UAVs) are becoming more common at low altitudes in urban areas, where reliable surveillance is needed~\cite{laeisac}.
A network operator may need to detect an unknown aerial object and estimate its position and velocity.
Dedicated radar offers good performance, but it needs its own spectrum, hardware, and sites, so citywide coverage is costly~\cite{mimoofdmradar}.
Cellular integrated sensing and communication (ISAC) avoids this cost by reusing the signals and infrastructure already deployed~\cite{isac6g}.
UAV surveillance is therefore an important ISAC application, and 3GPP is developing ISAC channel models in Release~19~\cite{rel19isac}.

Most cellular UAV sensing studies use downlink signals from one or more base stations (BSs). Cooperative designs form sensing cells that track and hand over a UAV~\cite{zhao2025}, combine estimates from several BSs~\cite{tang2025,yan2026asynchronous,coopdetect}, steer transmit beams toward targets~\cite{li2025tvt,coopbf}, or reuse broadcast signals~\cite{jopanya2025ssb,khawaja2026twostage} and the data resource grid~\cite{zhou2025}. These methods benefit from BS transmit power and large arrays, but each strategy has its own constraint. A single BS that senses its own downlink must suppress its self-interference~\cite{bayraktar2026fd}. Observations from several BSs can be combined only after the sites are synchronized or their offsets are estimated, and with inter-site coordination~\cite{tang2025,yan2026asynchronous,behdad2024multistatic}. Beam steering spends time and power that would otherwise serve users, synchronization signal blocks occupy a narrow bandwidth, so their delay resolution is coarse, and the data grid depends on the traffic load. Centralized cell-free detectors fuse the received signals before thresholding, but they require synchronized access points~\cite{behdad2024multistatic}. Fusing all links in the position domain before a decision is also the principle of direct position determination~\cite{weiss2004dpd,barshalom2011direct} and of MIMO radar with widely separated antennas~\cite{haimovich2008mimo}.

Passive radar leaves the network unchanged and uses a separate surveillance receiver. Experiments with GSM~\cite{gsmpcl} and LTE~\cite{lte4g} signals, and recent systems with digital arrays~\cite{dlarray} and Doppler trajectory recovery~\cite{dopplermultistatic}, confirm that communication signals carry useful UAV echoes. The receiver, however, needs its own array and reference channel, and its illumination depends on the downlink traffic~\cite{g5pr}. These downlink systems usually correlate a reference with the surveillance signal, remove the direct path and static clutter, apply a constant false alarm rate (CFAR) test to each link, associate the declared targets across links, and filter the estimates over time~\cite{dlarray,lte4g,tnse2026,zhao2025}. Track before detect can also combine weak echoes over time before a decision~\cite{gsmtbd}. The detect-then-fuse order relies on two assumptions that do not hold in the uplink considered here, a clean timing, frequency, and phase reference, which passive radar obtains from a dedicated antenna or a shared clock, and a target that each link can detect before fusion.

Uplink sounding reference signal (SRS) pilots offer a third option. Every scheduled user equipment (UE) transmits them periodically across the band with a broad beam, and the serving BS already estimates each UE channel on every array element for communication. When a UAV crosses the cell, it reflects the pilots from several UEs and creates several bistatic views at the same BS. This arrangement avoids the main constraints above. All views form at one site, so there is no inter-site synchronization or coordination, and the BS only receives. The pilots are transmitted periodically regardless of the downlink traffic and can span the full carrier, up to about $98$\,MHz at $30$\,kHz subcarrier spacing, which gives about $3$\,m of bistatic range resolution, against about $42$\,m for the $7.2$\,MHz of a synchronization signal block.

Few studies use uplink signals for sensing.
They estimate target parameters from asynchronous uplink signals~\cite{ni2021uplink,hu2025anchor,li2026uplinkasync,bao2026uplink}.
A UAV tracker based on multi-user uplink reference signals assumes no timing or frequency offsets between UEs and a target known to be present%
~\cite{he2026uplink}, and an SRS based detector processes each link separately~\cite{gurung2026srs}.
They do not passively detect a weak external target from the channel estimates already available at the serving BS.

The uplink receiver first faces a synchronization problem.
Timing advance (TA), frequency correction, gain control, and phase tracking leave different residuals for each UE and SRS occasion.
The exported channel estimates therefore have no common delay, Doppler, or phase reference.
Existing methods for asynchronous bistatic sensing remove these offsets in two main ways~\cite{bistaticasync}.
Cross antenna methods form a ratio between two receive antennas that share one clock.
Related WiFi preprocessing removes gain and phase errors from channel state information~\cite{ratnam2024}.
Reference path methods instead use a static propagation path as a common timing and phase reference.
This approach has been studied with fixed transceivers~\cite{pegoraro2024jump,wang2025clock}, moving transceivers~\cite{asymov}, static anchor points~\cite{hu2025anchor}, and several uplink UEs whose line of sight (LOS) paths calibrate the timing~\cite{bao2026uplink}. The latter assumes fixed UEs at known distances from the BS, which does not hold for mobile users.
Most of these methods consider one transmitter and receiver pair, often with static devices, and none places the links of several mobile UEs on a common reference.

The receiver also faces a detection problem, because a UE transmits much less power than a BS.
Even with BS transmit power, a commercial 5G Advanced BS that tracks UAVs up to 1~km reports more than 100 false points for each UAV point~\cite{bsense}.
For a small UAV, the echo can remain below the direct path and urban clutter on every UE link, so detect-then-fuse chains discard it. Fusing before detection, as in direct position determination and cell-free detectors, requires a common reference that the links of uplink UEs do not have.

Urban multipath also affects position and velocity after detection.
A strong target echo may include a building reflection before reaching the target.
Its Doppler follows the reflected path rather than the direct bistatic path assumed by common velocity estimators~\cite{yang2019,zhao2025}.
Temporal filtering of the Doppler estimates cannot remove this fixed error.
The delays from ground UEs provide weak information about target height, so the BS arrival angle is needed for a stable solution in three dimensions~\cite{kang2023,aerpaw}.

We develop FUSE, a fuse-then-detect uplink receiver that performs all sensing at the serving BS using standard SRS channel estimates.
FUSE extends the receiver of~\cite{fuseconf}, to our knowledge the first to sense UAVs from the channel estimates of a standard 5G New Radio (NR) receiver, with their residual offsets, by fusing several UE links before detection.
Compared with that receiver, FUSE normalizes the candidate refinement over the whole ray instead of a local window, uses the rotor modulation of the echo envelope to separate the UAV from static reflections of high buildings, estimates velocity from the BS arrival angle, and is evaluated in an urban digital twin. Our contributions are summarized below.
\begin{itemize}
\item \textbf{LOS-referenced synchronization of exported channel estimates.} We develop a synchronization algorithm for the SRS channel estimates of a standard receiver that uses the LOS path of each UE as its delay, Doppler, and phase reference. TA locates the LOS path, and the changes between adjacent SRS occasions reveal the timing, phase, and gain variations, which are then removed from every path of that UE. This restores slow-time coherence and measures all delays and Doppler shifts of a UE relative to its LOS path, without changing the waveform, the hardware, or UE operation.
\item \textbf{Fuse-then-detect detection.} The receiver maps the synchronized observations of all UEs to a common 3D candidate grid, normalizes each UE score over the whole candidate ray, and fuses the UE scores before a single detection threshold, so several weak observations can support one detection even when no UE is reliable alone. The rotor modulation of the echo envelope then separates the UAV from static reflections of high buildings that pass the geometric checks.%

\item \textbf{Velocity estimation in urban multipath.} Position follows from the BS arrival angle and the fused range. Velocity follows from the rate of change of this angle instead of the Doppler of reflected paths, and Doppler measurements that pass delay and Doppler consistency checks add the radial component.
\item \textbf{Evaluation.} Statistical trials quantify the gain of fusing before detection at a fixed false-alarm rate. A Wireless InSite urban digital twin evaluates localization and velocity against recent baselines, and further experiments evaluate sensitivity to array size, bandwidth, number and placement of UEs, target altitude and speed, CPI length, UE position error, echo strength, and NLOS UEs.
\end{itemize}
\vspace*{-3mm}\section{System Model}\label{sec:system}

\subsection{Uplink Sensing and Channel Estimation}
\begin{figure}[!t]
\centering
\includegraphics[page=1,width=0.95\columnwidth]{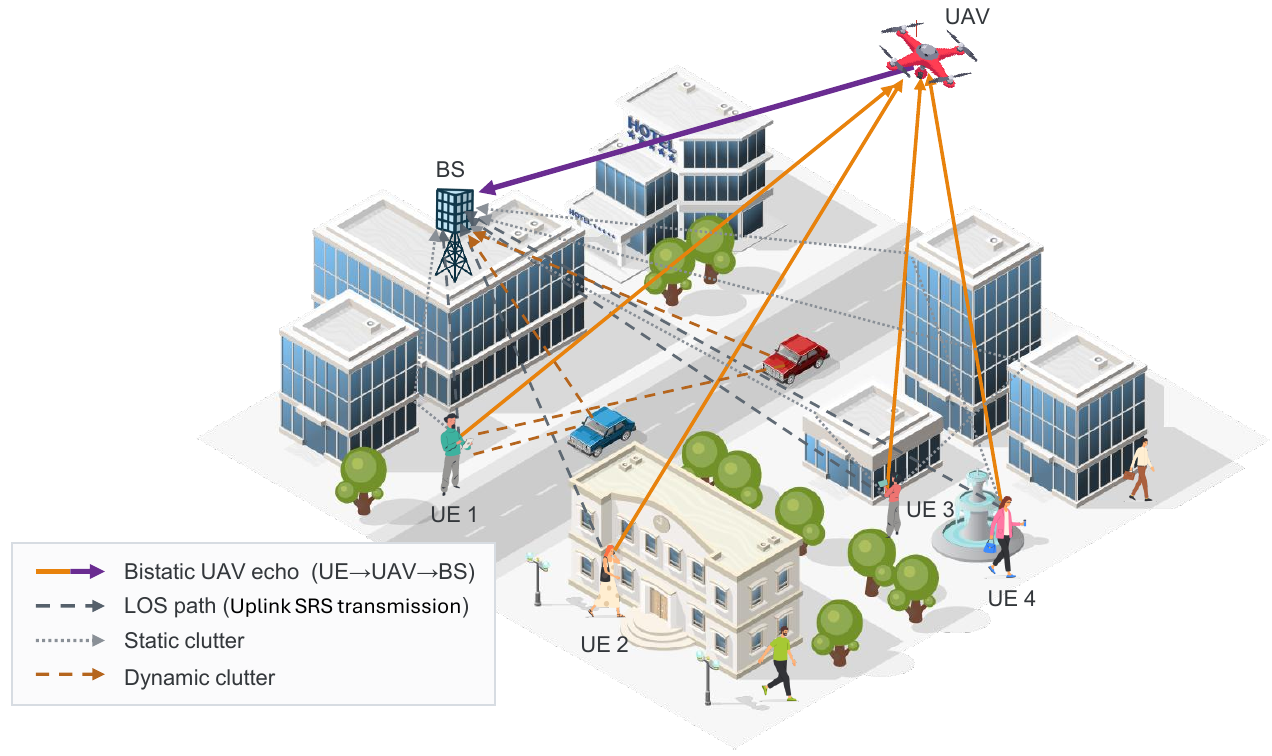}
\caption{Uplink passive UAV sensing model. Ground UEs transmit standard SRS pilots. The BS receives the direct uplink paths, UAV echoes, and static and dynamic clutter.}
\label{fig:system_model}
\vspace{-2mm}
\end{figure}

As shown in Fig.~\ref{fig:system_model}, we consider one 5G NR cell with a BS at $\mathbf{p}_\bs\in\mathbb{R}^3$ and $K$ ground UEs. We assume that the UEs are walking and that each UE transmits the SRS from one antenna port, so no UE array response appears in the model. The position of UE~$k$ at SRS occasion~$s$ is $\mathbf{p}_{\ue,k}[s]\in\mathbb{R}^3$, where $k\in\{1,\ldots,K\}$ and $s\in\{0,\ldots,S{-}1\}$. Within one coherent processing interval (CPI) of $S$ occasions, a walking UE moves much less than one delay resolution cell, so its delay is treated as constant, while its velocity still shifts the Doppler of the target path. The UE velocity also shifts the Doppler of its paths to static reflectors. These paths are therefore not static relative to the UE LOS path, and their Doppler relative to it is bounded by $2v_{\ue,\max}/\lambda$, about $23$\,Hz at $1$\,m/s and $3.5$\,GHz.
An aerial target such as a UAV at $\mathbf{q}[s]\in\mathbb{R}^3$ reflects the uplink signal while moving through the cell. The BS receives the direct UE-BS path and other reflected paths. The reference model assumes a usable UE-BS LOS path for each selected UE. In an urban cell with many scheduled UEs, the BS can select $K$ UEs with a LOS path, for instance by comparing the LOS delay and direction with the reported UE position. %

The BS uses a uniform planar array (UPA) of $M=M_xM_z$ isotropic elements spaced by half a wavelength, with $M_x$ horizontal and $M_z$ vertical elements. We assume far-field propagation and calibrated relative gain and phase responses across the BS antennas. The carrier frequency is $f_c$ and the wavelength is $\lambda=c/f_c$, where $c$ is the speed of light. The active subcarrier set $\mathcal{N}=\{0,\ldots,N{-}1\}$ has spacing $\Delta f$ and occupied bandwidth $B=N\Delta f$. The $S$ SRS occasions are separated by the SRS period $T_{\mathrm{srs}}$ and span a CPI of $T_{\mathrm{obs}}=S T_{\mathrm{srs}}$. The sampling times are $t_s=sT_{\mathrm{srs}}$, with $\mathbf q[s]=\mathbf q(t_s)$.

\begin{figure}[!b]
\centering
\begin{tikzpicture}[font=\scriptsize,yscale=0.8,
  tooth/.style={draw=white,line width=0.5pt},
  empty/.style={draw=plotGrid,fill=white,line width=0.4pt}]
\def\w{0.40}\def\h{0.26}
\colorlet{ue1}{plotBlue}\colorlet{ue2}{plotGreen!85!black}
\colorlet{ue3}{plotOrange}\colorlet{ue4}{plotRed!85}
\foreach \k/\col in {1/ue1,2/ue2,3/ue3,4/ue4}{
  \pgfmathsetmacro{\y}{(4-\k)*0.40+1.05}
  \node[anchor=east,text=\col] at (0.30,\y+0.5*\h) {UE\,\k};
  \foreach \n in {0,...,15}{
    \pgfmathsetmacro{\x}{0.45+\n*\w}
    \pgfmathtruncatemacro{\m}{mod(\n-\k+1,4)}
    \ifnum\m=0
      \fill[\col] (\x,\y) rectangle ++(\w-0.05,\h);
    \else
      \draw[empty] (\x,\y) rectangle ++(\w-0.05,\h);
    \fi}}
\draw[decorate,decoration={brace,amplitude=2.6pt},plotInk]
  (0.45,2.68) -- (2.00,2.68) node[midway,above=2.5pt,text=plotInk]{$K_{\mathrm{TC}}=4$};
\pgfmathsetmacro{\yb}{0.28}
\node[anchor=east,text=plotInk] at (0.30,\yb+0.5*\h) {BS};
\foreach \n in {0,...,15}{
  \pgfmathsetmacro{\x}{0.45+\n*\w}
  \pgfmathtruncatemacro{\m}{mod(\n,4)}
  \ifcase\m \fill[ue1] (\x,\yb) rectangle ++(\w-0.05,\h);
  \or \fill[ue2] (\x,\yb) rectangle ++(\w-0.05,\h);
  \or \fill[ue3] (\x,\yb) rectangle ++(\w-0.05,\h);
  \or \fill[ue4] (\x,\yb) rectangle ++(\w-0.05,\h);
  \fi}
\draw[-{Latex[length=1.6mm]},plotInk!70,line width=0.7pt] (3.65,1.00) -- (3.65,0.62);
\node[anchor=south,text=plotInk!85,inner sep=1pt] at (6.15,0.56) {\emph{orthogonal comb allocation}};
\draw[-{Latex[length=1.6mm]},plotInk!70,line width=0.6pt] (0.45,0.06) -- (6.95,0.06);
\node[anchor=north west,text=plotInk!70,inner sep=1.5pt] at (5.15,0.06) {subcarrier $n$};
\end{tikzpicture}
\caption{Comb 4 SRS multiplexing. UE $k$ uses every fourth subcarrier at
offset $k{-}1$. The four pilot combs are interleaved and do not collide.}
\label{fig:srs_comb}
\vspace{-2mm}
\end{figure}
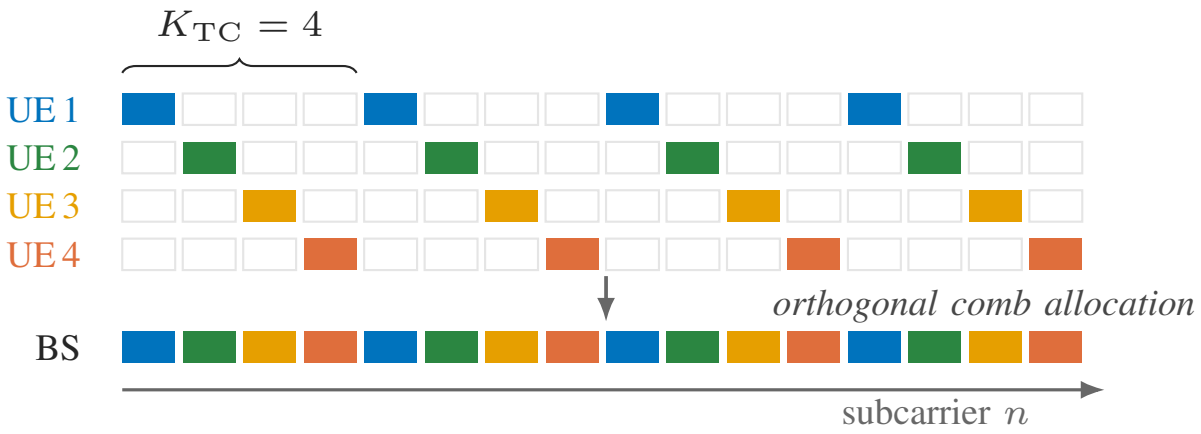

The transmitter and receiver follow the 5G NR uplink SRS procedure in TS~38.211~\cite{srs38211}. UE~$k$ maps its known SRS symbol $x_k[n,s]\in\mathbb{C}$ to the comb
\begin{equation}
\mathcal{N}_k=\left\{n\in\mathcal{N}:n\bmod K_{\mathrm{TC}}=k-1\right\},
\label{eq:srs_comb_set}
\end{equation}
where $K_{\mathrm{TC}}$ is the transmission comb factor.
Up to $K_{\mathrm{TC}}$ UEs share one SRS symbol on distinct comb offsets, so their pilots do not overlap, as Fig.~\ref{fig:srs_comb} shows for $K=K_{\mathrm{TC}}=4$. The BS therefore separates the UEs without cyclic shifts, which would add UE dependent phase rotations to the channel estimates. We use comb $4$ by default and comb $8$ for more than four UEs in Section~\ref{sec:param}. The pilots are modulated by orthogonal frequency division multiplexing (OFDM) without any sensing specific change, and the SRS is not precoded. Each UE sends one SRS port on one OFDM symbol each occasion, without frequency hopping. The bandwidth configuration is $C_{\mathrm{SRS}}=61$ and $B_{\mathrm{SRS}}=0$~\cite{srs38211}, giving $272$ resource blocks or $N=3264$ subcarriers.
With one SRS symbol every $10$\,ms, a standard periodicity of $20$ slots at $30$\,kHz~\cite{srs38211}, four UEs on comb $4$ share one in every $280$ OFDM symbols.

After timing alignment, cyclic prefix removal, and the OFDM discrete Fourier transform, the received signal for UE~$k$ on $n\in\mathcal{N}_k$ is
\begin{equation}
\mathbf{y}_k[n,s]=x_k[n,s]\mathbf{H}_k[n,s]+\mathbf{z}_k[n,s].
\label{eq:srs_rx}
\end{equation}
Here, $\mathbf{y}_k[n,s]\in\mathbb{C}^{M}$ contains the received samples at the $M$ BS antennas, $\mathbf{H}_k[n,s]\in\mathbb{C}^{M}$ is the effective uplink channel before estimation, and $\mathbf{z}_k[n,s]\in\mathbb{C}^{M}$ is the receiver noise.

The BS performs least squares (LS) channel estimation (CE) by dividing the received sample by the known pilot
\begin{equation}
\Hhat_k[n,s]=\frac{\mathbf{y}_k[n,s]}{x_k[n,s]},
\qquad n\in\mathcal{N}_k.
\label{eq:ls_ce}
\end{equation}
It then interpolates linearly to all active subcarriers. It does not remove the comb delay ambiguity. The unambiguous delay window is $1/(K_{\mathrm{TC}}\Delta f)$, which covers the paths considered here. Thus $\Hhat_k[n,s]\in\mathbb{C}^{M}$ denotes the exported CE for UE~$k$ on active subcarrier~$n$ at occasion~$s$. Stacking the estimates over the four dimensions gives the sensing input
\begin{equation}
\Hhat \in \mathbb{C}^{M\times N\times K\times S}.
\label{eq:tensor}
\end{equation}
The dimensions $M$, $N$, $K$, and $S$ provide angle, delay, bistatic diversity, and slow time information. The delay resolution is about $1/B$. The unambiguous Doppler interval is $[-1/(2T_{\mathrm{srs}}),1/(2T_{\mathrm{srs}}))$. A wider bandwidth improves delay resolution, while a shorter SRS period reduces Doppler aliasing. The sensing algorithm only requires the BS to retain the CE at every array element in Eq.~\eqref{eq:tensor}.

\vspace*{-2mm}
\subsection{Receiver Processing Residuals}\label{sec:impairments}
We model a BS receiver that follows the SRS and uplink timing procedures of TS~38.211 and TS~38.213~\cite{srs38211,ta38213} and performs TA, frequency correction, automatic gain control (AGC), phase tracking, and CE before exporting $\Hhat$. These operations align the signal for communication but change the absolute delay, Doppler, amplitude, and phase that sensing needs, so we model their residuals at the CE output.

\subsubsection{Residual Timing}
The TA compensates the round trip delay, so half of the commanded TA gives a coarse estimate $T_{\mathrm{TA},k}=\tau_k^{\mathrm{prop}}+e_{\mathrm{TA},k}$ of the LOS delay $\tau_k^{\mathrm{prop}}=\|\mathbf{p}_{\ue,k}-\mathbf{p}_\bs\|_2/c$, where $e_{\mathrm{TA},k}$ is the TA estimation and quantization error. After TA, the LOS arrives close to zero delay in the receiver timing. The BS knows the TA it commanded, so it maps the exported CE onto an absolute delay axis, and we use $T_{\mathrm{TA},k}$ only to locate the LOS path. The remaining offset, common to all paths of UE~$k$, is
\begin{equation}
\Delta t_k[s]= b_{k,t}+\epsilon_{k,t}[s].
\label{eq:timing_residual}
\end{equation}
The bias $b_{k,t}$ is fixed within the CPI and collects the TA errors and the clock offset. The jitter $\epsilon_{k,t}[s]$ collects the updates of the receiver fine timing point%
~\cite{bistaticasync}, which appear directly across occasions because each occasion has one SRS symbol. The bias range in Table~\ref{tab:receiver_parameters}, $\pm130$\,ns, is half the $260$\,ns TA step at $30$\,kHz%
~\cite{ta38213}. Uncorrected changes of $\Delta t_k[s]$ across occasions can be confused with target motion.

\subsubsection{Removed Frequency Reference}
A frequency loop, updated once in each slot or pilot block, removes a common frequency offset from each UE before CE, and a fine loop removes the common phase error. The removed term compensates the carrier frequency offset (CFO) and part of the dominant propagation Doppler. With $\bar{\nu}_{k\ell}$ the physical Doppler of path~$\ell$ of UE~$k$, constant within one CPI, and $\nu_{\mathrm{ref},k}$ the mean removed reference, the Doppler left in the exported CE is
\begin{equation}
\nu_{k\ell}^{\mathrm{obs}} = \bar{\nu}_{k\ell} - \nu_{\mathrm{ref},k}.
\label{eq:doppler_reference}
\end{equation}
The reference is not observable from $\Hhat_k$, so each UE has its own Doppler origin and Doppler values cannot be fused directly across UEs. Since the same reference is removed from all paths of one UE, a Doppler measured relative to the UE LOS path remains observable. In the simulations $\nu_{\mathrm{ref},k}$ is drawn anew at every occasion, with no phase continuity.

\subsubsection{Common Gain and Phase}
The complex scalar $G_k[s]$ collects the remaining gain and phase changes, which come from the AGC setting, oscillator phase noise, residual CFO, the common phase error left after phase tracking, and the changes of the frequency reference between occasions. It varies with UE and occasion but multiplies all paths of one UE equally. Its phase disrupts coherent slow time integration, and its magnitude changes the measured power across UEs and occasions.

\subsubsection{Observed Channel}
Let $\alpha_{k\ell}[s]\in\mathbb{C}$ and $\tau_{k\ell}[s]$ denote the complex gain and propagation delay of path~$\ell$. Its azimuth and elevation at the BS are $\phi_{k\ell}[s]$ and $\theta_{k\ell}[s]$. The UPA response in this direction is $\mathbf{a}_\bs(\phi_{k\ell}[s],\theta_{k\ell}[s])\in\mathbb{C}^{M}$. The path contribution can be written as
\begin{align}
\mathbf{h}_{k\ell}[n,s]
&=\underbrace{\alpha_{k\ell}[s]\,
\mathbf{a}_\bs(\phi_{k\ell}[s],\theta_{k\ell}[s])}
_{\text{spatial gain}}\nonumber\\[-1mm]
&\quad\times
\underbrace{e^{-j2\pi n\Delta f\tau_{k\ell}[s]}
e^{j2\pi sT_{\mathrm{srs}}\bar{\nu}_{k\ell}}}
_{\text{physical delay and Doppler}}\nonumber\\[-1mm]
&\quad\times
\underbrace{G_k[s]
e^{-j2\pi n\Delta f\Delta t_k[s]}
e^{-j2\pi sT_{\mathrm{srs}}\nu_{\mathrm{ref},k}}}
_{\text{receiver residuals}}.
\label{eq:path_model}
\end{align}
The first two factors in Eq.~\eqref{eq:path_model} describe the physical channel. The final factor is created by receiver processing and is common to every path of UE~$k$. The timing residual changes the subcarrier phase slope, the removed frequency reference shifts the slow time Doppler, and $G_k[s]$ changes both amplitude and phase. Without synchronization, coherent integration fails and the measurements of different UEs cannot be combined.

The exported CE is the sum of five components
\begin{align}
\Hhat_k[n,s]
&= \mathbf{h}^{\mathrm{LOS}}_k[n,s]
 + \mathbf{h}^{\mathrm{tgt}}_k[n,s]
 + \mathbf{h}^{\mathrm{st}}_k[n,s]\nonumber\\
&\quad + \mathbf{h}^{\mathrm{dy}}_k[n,s]
 + \mathbf{w}_k[n,s],
\label{eq:channel_decomp}
\end{align}
where $\mathbf{h}^{\mathrm{LOS}}_k[n,s]$ is the direct UE-BS path and $\mathbf{h}^{\mathrm{tgt}}_k[n,s]$ collects paths that scatter from the aerial target, including paths with additional building reflections. The terms $\mathbf{h}^{\mathrm{st}}_k[n,s]$ and $\mathbf{h}^{\mathrm{dy}}_k[n,s]$ collect static and dynamic clutter. The vector $\mathbf{w}_k[n,s]$ contains thermal noise and CE error.

\vspace*{-2mm}
\subsection{UAV Motion Model}\label{sec:micromotion}

During one CPI, the target follows $\mathbf{q}(t)=\mathbf{q}_0+\mathbf{v}t$, which sets the delay, arrival angle, and bulk Doppler of each path. As a modeling approximation, all target paths of UE~$k$ share one micro motion factor $u_{k}(t)$, which enters $\mathbf{h}^{\mathrm{tgt}}_k$ in Eq.~\eqref{eq:channel_decomp} through $\alpha_{k\ell}(t)=\bar{\alpha}_{k\ell}(t)u_{k}(t)$, where $\bar{\alpha}_{k\ell}(t)$ is the gain of path~$\ell$ without micro motion. Following~\cite{mdmodel,weitwc}, $u_k(t)$ adds a body term, which carries a fraction $\rho_{\mathrm U}$ of the power and vibrates, and the returns of $P$ rotors with $N_b$ blades each, with the parameters of Table~\ref{tab:receiver_parameters}. {The blade and vibration phase changes are
\begin{align}
\delta\varphi_{k,p,b}(t) &= \frac{2\pi r_b A_{k,p}}{\lambda}\cos\!\left(2\pi f_{\mathrm{rot},p}t+\varphi^{0}_{p,b}\right), \label{S-eq:rotor}\\
\varphi_{k,v}(t) &= \frac{2\pi D_v A_{k,v}}{\lambda}\sin\!\left(2\pi f_vt+\varphi^{0}_v\right), \label{S-eq:body_vibration}
\end{align}
where $p\in\{1,\ldots,P\}$ and $b\in\{1,\ldots,N_b\}$ index the rotors and blades. The quantities $r_b$, $f_{\mathrm{rot},p}$, and $\varphi^{0}_{p,b}$ are the blade radius, rotor rate, and initial phase. The quantities $D_v$, $f_v$, and $\varphi^{0}_v$ are the body vibration displacement, frequency, and initial phase. The factors $A_{k,p}$ and $A_{k,v}$ project the blade and vibration motions onto the bistatic path. The resulting UAV modulation is
\begin{equation}
u_{k}(t)=\sqrt{\rho_{\mathrm{U}}}\,e^{j\varphi_{k,v}(t)}+\sqrt{\frac{1-\rho_{\mathrm{U}}}{PN_b}}\sum_{p=1}^{P}\sum_{b=1}^{N_b}e^{j\delta\varphi_{k,p,b}(t)},
\label{S-eq:uav_motion_model}
\end{equation}
where $\rho_{\mathrm{U}}\in[0,1]$ is the UAV body power fraction, while the remaining power is shared by the blades. $u_k(t)$ is normalized by the power fractions only. Since the two blades of a rotor are opposed, the blade sum adds coherently to the body term, so the mean power over a CPI changes by a few decibels with the aspect of the target. It averages to about one over the trajectories, so $\sigma_{\mathrm{tgt}}$ is the mean RCS.} We set $\rho_{\mathrm U}=0.91$, so the blades return $10$\,dB less than the body, the level measured at S band for a quadcopter with carbon blades~\cite{ritchie2016}. Plastic blades and the K band measurements of~\cite{rahman2018} give $20$\,dB or more, and Table~\ref{S-tab:supp_final} also reports this case.

The rotor and vibration terms vary the slow time envelope, which Section~\ref{sec:cv} uses against static clutter%
.

\vspace*{-2mm}
\subsection{Problem Formulation}\label{sec:problem}
The BS obtains the UE positions from GNSS reports or NR positioning~\cite{pos38305}, with errors of a few meters (Appendix~\ref{S-sec:supp_robust}). At each CPI, it uses $\Hhat$, the BS and UE positions, the coarse delay estimates $T_{\mathrm{TA},k}$, and an upper bound $v_{\ue,\max}$ on UE speed. It first decides whether an airborne target is present through $\hat d\in\{0,1\}$. When $\hat d=1$, it estimates the position $\hat{\mathbf q}$ and the velocity $\hat{\mathbf v}$. The flag $r_v$ states whether the full velocity or only its transverse component is available. At most one target is reported in each CPI.
\vspace*{-3mm}\section{FUSE Receiver Overview}\label{sec:overview}
\begin{figure*}[!t]
\centering
\resizebox{\textwidth}{!}{%
\providecolor{plotViolet}{RGB}{126,47,142}\providecolor{plotCyan}{RGB}{25,140,168}\begin{tikzpicture}[font=\footnotesize,line cap=round,
  box/.style={draw=plotInk!60,rounded corners=1.4pt,fill=white,line width=0.5pt,
    inner xsep=2.6pt,inner ysep=2.2pt,align=center,minimum height=0.5cm},
  outp/.style={box,fill=plotGrid!45,rounded corners=2.8pt,draw=plotInk!70,line width=0.6pt},
  op/.style={circle,draw=plotInk!70,fill=white,line width=0.6pt,inner sep=0.9pt,font=\small},
  arr/.style={-{Latex[length=1.5mm]},plotInk!75,line width=0.6pt},
  farr/.style={-{Latex[length=1.7mm]},plotBlue,line width=0.85pt},
  note/.style={plotGray,font=\scriptsize\itshape,align=center,inner sep=0pt},
  narr/.style={-{Latex[length=1.1mm]},plotGray,line width=0.5pt},
  grp/.style 2 args={rounded corners=4pt,draw=#1,fill=#2,line width=0.4pt},
  gtit/.style={font=\footnotesize\bfseries,plotInk,anchor=north west,align=left,inner sep=0pt},
  badge/.style={circle,inner sep=0.7pt,font=\scriptsize\bfseries,text=white}]
\definecolor{plotBlue}{RGB}{27,54,93}\definecolor{plotCyan}{RGB}{38,100,112}\definecolor{plotViolet}{RGB}{92,70,118}\definecolor{plotGreen}{RGB}{58,118,88}\definecolor{plotAmber}{RGB}{214,160,52}%

\def\yT{7.34}\def\yB{0.89} \def\yTit{7.17} \def\yBad{7.05} \def\yNote{1.09} \def\rA{6.08}\def\rB{4.98}\def\rK{3.66}\def\rV{4.30} \def\yD{5.67} \def\yM{3.74} \def\yV{2.62} %

\draw[grp={plotBlue!45}{plotBlue!5}] ( 1.30,\yB) rectangle ( 3.84,\yT);
\draw[grp={plotGreen!55}{plotGreen!6}] ( 3.94,\yB) rectangle ( 6.72,\yT);
\draw[grp={plotAmber!75}{plotAmber!9}] ( 6.82,\yB) rectangle (13.06,\yT);
\draw[grp={plotViolet!45}{plotViolet!5}](13.35,4.45) rectangle (18.72,\yT);
\draw[grp={plotCyan!50}{plotCyan!6}] (13.35,\yB) rectangle (18.72,4.35);

\node[badge,fill=plotBlue] at (1.49,\yBad) {1};
\node[gtit] at (1.73,\yTit) {LOS-referenced\\synchronization};
\node[badge,fill=plotGreen!80!black] at (4.13,\yBad) {2};
\node[gtit] at (4.37,\yTit) {Clutter\\removal};
\node[badge,fill=plotAmber!80!black] at (7.01,\yBad) {3};
\node[gtit] at (7.25,\yTit) {Fuse UE evidence, then detect\\and declare the target};
\node[badge,fill=plotViolet] at (13.54,\yBad) {4};
\node[gtit] at (13.78,\yTit) {Localization};
\node[badge,fill=plotCyan!85!black] at (13.54,4.06) {5};
\node[gtit] at (13.78,4.18) {Estimate velocity};

\foreach \y/\lab in {\rA/1,\rB/2,\rK/K}{
  \draw[plotInk!70,line width=0.5pt,rounded corners=0.6pt,fill=plotGrid!40]
    (-0.04,\y-0.24) rectangle (0.24,\y+0.24);
  \draw[plotInk!70,line width=0.5pt] (0.18,\y+0.24) -- (0.26,\y+0.40);
  \fill[plotInk!70] (0.26,\y+0.40) circle (0.55pt);
  \node[font=\scriptsize,plotInk] at (0.10,\y-0.44) {UE$_{\lab}$};
  \draw[arr] (0.32,\y) -- (1.26,\y);
  \node[note,anchor=south] at (0.79,\y+0.07) {CSI $\Hhat_{\lab}$};
  \draw[plotInk!55,line width=0.45pt] (1.55,\y-0.18) -- (2.45,\y-0.18);
  \draw[plotBlue,line width=0.9pt] (1.72,\y-0.18) -- (1.72,\y+0.30);
  \fill[plotBlue] (1.72,\y+0.36) -- (1.66,\y+0.46) -- (1.78,\y+0.46) -- cycle;
  \draw[plotGray,line width=0.7pt] (2.02,\y-0.18) -- (2.02,\y+0.10);
  \draw[plotGray,line width=0.7pt] (2.22,\y-0.18) -- (2.22,\y+0.02);
  \node[op] (sub\lab) at (3.08,\y) {$-$};
  \draw[arr] (2.50,\y) -- (sub\lab.west);
  \node[box] (hp\lab) at (4.94,\y) {static $+$ elev.\\clutter filter};
  \draw[arr] (sub\lab.east) -- (hp\lab.west);
  \draw[arr] (hp\lab.east) -- (6.03,\y);
  \begin{scope}[shift={(6.05,\y-0.20)}]
    \foreach \i in {0,1,2,3}{\foreach \j in {0,1,2}{
      \fill[plotBlue!14] (\i*0.14,\j*0.14) rectangle ++(0.12,0.12);}}
    \fill[plotRed] (2*0.14,1*0.14) rectangle ++(0.12,0.12);
    \draw[plotBlue!40,line width=0.3pt] (0,0) rectangle (0.54,0.40);
  \end{scope}
}
\foreach \x in {0.10,3.08,4.94,6.32}{\node[plotGray] at (\x,\rV) {$\vdots$};}

\node[font=\footnotesize,text=plotInk!75,align=center] at (2.57,2.86)
  {$\tilde\tau=\tau-\tau_{\mathrm{LOS}}$\\[1pt]$\Delta\nu=\nu-\nu_{\mathrm{LOS}}$};
\begin{scope}[shift={(1.71,1.80)}]
  \draw[plotInk!50,line width=0.4pt] (0,0.30) -- (0.62,0.30);
  \draw[plotBlue,line width=0.8pt] (0.14,0.30) -- (0.14,0.54);
  \draw[plotInk!50,line width=0.4pt] (0,0) -- (0.62,0);
  \draw[plotBlue,line width=0.8pt] (0.32,0) -- (0.32,0.24);
  \draw[plotRed,dash pattern=on 1pt off 0.8pt,line width=0.45pt] (0.14,0.58) -- (0.32,-0.04);
  \draw[narr] (0.74,0.27) -- (1.00,0.27);
  \draw[plotInk!50,line width=0.4pt] (1.10,0.30) -- (1.72,0.30);
  \draw[plotBlue,line width=0.8pt] (1.24,0.30) -- (1.24,0.54);
  \draw[plotInk!50,line width=0.4pt] (1.10,0) -- (1.72,0);
  \draw[plotBlue,line width=0.8pt] (1.24,0) -- (1.24,0.24);
  \draw[plotGray,dash pattern=on 1pt off 0.8pt,line width=0.45pt] (1.24,0.58) -- (1.24,-0.04);
\end{scope}
\node[note,anchor=south] at (2.57,\yNote) {own LOS as reference,\\no extra signaling};

\begin{scope}[shift={(4.30,2.84)}]
  \draw[plotInk!50,line width=0.4pt] (0,0) -- (0.55,0);
  \draw[plotGray,line width=0.9pt] (0.22,0) -- (0.22,0.34);
  \draw[plotRed,line width=0.7pt] (0.40,0) -- (0.40,0.13);
\end{scope}
\draw[narr] (4.99,3.01) -- (5.27,3.01);
\begin{scope}[shift={(5.37,2.84)}]
  \draw[plotInk!50,line width=0.4pt] (0,0) -- (0.55,0);
  \draw[plotGray,line width=0.9pt] (0.22,0) -- (0.22,0.06);
  \draw[plotRed,line width=0.7pt] (0.40,0) -- (0.40,0.13);
\end{scope}
\node[note] at (5.33,2.47) {zero-Doppler clutter\\subtracted};
\begin{scope}[shift={(4.43,1.76)}]
  \fill[plotGray!22] (0.22,0.42) -- (1.70,0.09) -- (1.70,0) -- (0.22,0) -- cycle;
  \draw[plotInk!50,line width=0.45pt] (0,0) -- (1.80,0);
  \draw[plotInk!70,line width=0.6pt] (0.22,0) -- (0.22,0.42);
  \draw[plotInk!70,line width=0.5pt] (0.12,0.42) -- (0.32,0.42);
  \draw[plotGray,dash pattern=on 1.2pt off 1pt,line width=0.45pt] (0.22,0.42) -- (1.70,0.09);
  \fill[plotGray] (0.85,0.13) circle (0.8pt);
  \fill[plotGray] (1.20,0.10) circle (0.8pt);
  \fill[plotGray] (1.48,0.06) circle (0.8pt);
  \fill[plotBlue] (1.45,0.30) circle (1.2pt);
\end{scope}
\node[note,anchor=south] at (5.33,\yNote) {low-elevation clutter\\projected out};

\begin{scope}[shift={(7.20,5.18)}]
  \def\ca{0.78}\def\cdx{0.27}\def\cdy{0.20}\def\cn{3}
  \fill[plotAmber!14] (0,0) rectangle (\ca,\ca);
  \fill[plotAmber!28] (0,\ca) -- (\ca,\ca) -- (\ca+\cdx,\ca+\cdy) -- (\cdx,\ca+\cdy) -- cycle;
  \fill[plotAmber!42] (\ca,0) -- (\ca+\cdx,\cdy) -- (\ca+\cdx,\ca+\cdy) -- (\ca,\ca) -- cycle;
  \fill[plotRed!35] (2*\ca/\cn-0.03,\ca/\cn-0.03) rectangle (3*\ca/\cn+0.03,2*\ca/\cn+0.03);
  \fill[plotRed] (2*\ca/\cn,\ca/\cn) rectangle (3*\ca/\cn,2*\ca/\cn);
  \foreach \i in {0,...,\cn} {
    \draw[plotAmber!70!black,line width=0.3pt] (\i*\ca/\cn,0) -- (\i*\ca/\cn,\ca) -- (\i*\ca/\cn+\cdx,\ca+\cdy);
    \draw[plotAmber!70!black,line width=0.3pt] (0,\i*\ca/\cn) -- (\ca,\i*\ca/\cn) -- (\ca+\cdx,\i*\ca/\cn+\cdy);
    \draw[plotAmber!70!black,line width=0.3pt] (\i*\cdx/\cn,\ca+\i*\cdy/\cn) -- (\ca+\i*\cdx/\cn,\ca+\i*\cdy/\cn);
    \draw[plotAmber!70!black,line width=0.3pt] (\ca+\i*\cdx/\cn,\i*\cdy/\cn) -- (\ca+\i*\cdx/\cn,\ca+\i*\cdy/\cn);
  }
  \draw[plotAmber!80!black,line width=0.5pt] (0,0) rectangle (\ca,\ca);
  \draw[plotAmber!80!black,line width=0.5pt] (0,\ca) -- (\cdx,\ca+\cdy) -- (\ca+\cdx,\ca+\cdy) -- (\ca+\cdx,\cdy) -- (\ca,0);
  \draw[plotAmber!80!black,line width=0.5pt] (\ca,\ca) -- (\ca+\cdx,\ca+\cdy);
  \node[font=\scriptsize,plotInk,anchor=north,inner sep=1pt] at (\ca/2,-0.02) {$\phi$};
  \node[font=\scriptsize,plotInk,anchor=east,inner sep=0.5pt] at (-0.03,\ca/2) {$\theta$};
  \node[font=\scriptsize,plotInk,anchor=north west,inner sep=0.5pt] at (\ca+\cdx-0.02,\cdy-0.06) {$\rho$};
\end{scope}
\coordinate (cubeE) at (8.25,\yD);
\draw[plotInk!75,line width=0.6pt,rounded corners=2pt]
  (6.72,\rA) -- (6.94,\rA) -- (6.94,\rK) -- (6.72,\rK);
\draw[plotInk!75,line width=0.6pt] (6.72,\rB) -- (6.94,\rB);
\fill[plotInk!75] (6.94,\rB) circle (1pt);
\fill[plotInk!75] (6.94,5.80) circle (1pt);
\draw[arr] (6.94,5.80) -- (7.20,5.80);
\node[note] at (7.84,4.70) {shared grid};

\node[box] (det) at (9.10,\yD) {strongest\\grid peaks};
\node[box] (cvb) at (12.14,\yD) {envelope\\excess $\zeta$};
\path let \p1=(det.east),\p2=(cvb.west) in
  node[box] (ref) at ({0.5*\x1+0.5*\x2},\yD) {local refine,\\score $G_c$};
\draw[arr] (cubeE) -- (det.west);
\draw[arr] (det.east) -- (ref.west);
\draw[arr] (ref.east) -- (cvb.west);

\draw[plotGray,dotted,line width=0.4pt] (det.south) -- (det.south |- 0,\yM+0.53);
\draw[plotGray,dotted,line width=0.4pt] (ref.south) -- (ref.south |- 0,\yM+0.53);
\draw[plotGray,dotted,line width=0.4pt] (cvb.south) -- (cvb.south |- 0,\yM+0.53);
\begin{scope}[shift={(7.30,\yM)}]
  \foreach \k in {2,1,0}{
    \begin{scope}[shift={(\k*0.10,\k*0.10)}]
      \fill[white] (0,0) rectangle (0.50,0.38);
      \foreach \i in {0,1,2}{\foreach \j in {0,1}{
        \fill[plotAmber!18] (\i*0.15+0.03,\j*0.15+0.05) rectangle ++(0.12,0.12);}}
      \fill[plotRed!35] (1*0.15+0.03,1*0.15+0.05) rectangle ++(0.12,0.12);
      \draw[plotAmber!70!black,line width=0.3pt] (0,0) rectangle (0.50,0.38);
    \end{scope}}
\end{scope}
\node[note] at (7.68,\yM-0.52) {weak single-UE\\evidence};
\begin{scope}[shift={(8.60,\yM)}]
  \draw[plotInk!50,line width=0.4pt] (0,0) -- (1.00,0);
  \draw[plotGray,dash pattern=on 1.2pt off 1pt,line width=0.45pt] (0,0.34) -- (1.00,0.34);
  \foreach \x/\h in {0.12/0.13,0.30/0.21,0.72/0.18,0.88/0.11}{
    \draw[plotGray,line width=0.8pt] (\x,0) -- (\x,\h);}
  \draw[plotRed,line width=0.9pt] (0.50,0) -- (0.50,0.56);
\end{scope}
\node[note] at (9.10,\yM-0.52) {confident\\fused peak};
\path let \p1=(ref.center) in coordinate (rc) at (\x1,\yM);
\begin{scope}[shift={($(rc)+(-0.48,0)$)}]
  \draw[plotInk!50,line width=0.4pt] (0,0) -- (0.96,0);
  \draw[plotBlue,line width=0.6pt] (0.04,0.10) .. controls (0.36,0.62) and (0.60,0.62) .. (0.92,0.08);
  \fill[plotBlue] (0.10,0.14) circle (0.7pt); \fill[plotBlue] (0.48,0.49) circle (0.7pt);
  \fill[plotBlue] (0.86,0.11) circle (0.7pt);
  \draw[plotRed,dash pattern=on 1pt off 0.8pt,line width=0.45pt] (0.44,0) -- (0.44,0.52);
\end{scope}
\node[note] at ($(rc)+(0,-0.52)$) {local grid,\\UEs agree};
\begin{scope}[shift={(11.66,\yM)}]
  \draw[plotInk!50,line width=0.4pt] (0,0.62) -- (0,0) -- (0.98,0);
  \draw[plotGray,line width=0.6pt] (0.06,0.50) .. controls (0.22,0.22) and (0.52,0.14) .. (0.94,0.11);
  \fill[plotGray] (0.56,0.165) circle (0.9pt);
  \draw[plotRed,line width=0.5pt,{Latex[length=0.9mm]}-{Latex[length=0.9mm]}] (0.56,0.20) -- (0.56,0.47);
  \fill[plotRed] (0.56,0.50) circle (1.1pt);
  \node[font=\scriptsize,plotInk,anchor=south west,inner sep=0.6pt] at (0.02,0.56) {CV};
  \node[font=\scriptsize,plotInk,anchor=west,inner sep=1pt] at (0.98,0.02) {$\eta$};
\end{scope}
\node[note] (cvnote) at (12.14,\yM-0.52) {extra variation\\from rotors};
\draw[narr] (8.18,\yM+0.20) -- (8.42,\yM+0.20);
\draw[narr] ($(rc)+(-0.86,0.20)$) -- ++(0.24,0);
\draw[narr] ($(rc)+(0.62,0.20)$) -- ++(0.24,0);

\node[note,anchor=south west,align=left] at (7.02,\yNote)
  {\textbf{fuse before detect:}\\UE evidence is summed on one\\grid before any threshold, so\\weak echoes still add up};
\node[outp,font=\scriptsize,anchor=north,inner ysep=2.6pt,minimum height=0.42cm] (chip) at (11.52,2.66)
  {declare if $D_c\geq D_{\min}$};
\path let \p1=(rc) in coordinate (rcn) at (\x1,\yM-0.82);
\draw[narr] (rcn) -- (rcn |- chip.north);
\draw[narr] (12.14,\yM-0.82) -- (12.14,0 |- chip.north);
\begin{scope}[shift={(11.10,0)}]
  \fill[plotAmber!45] (0,1.72) rectangle (1.05,1.94);
  \fill[plotRed!75] (1.05,1.72) rectangle (1.72,1.94);
  \fill[plotAmber!45] (0,1.38) rectangle (1.15,1.60);
  \draw[plotInk!70,dash pattern=on 1.2pt off 1pt,line width=0.5pt] (1.32,1.30) -- (1.32,2.02);
  \node[font=\scriptsize,plotInk,inner sep=0pt] at (0.52,1.83) {$G_c$};
  \node[font=\scriptsize,white,inner sep=0pt] at (1.385,1.83) {$w_\zeta\zeta$};
  \node[font=\scriptsize,plotInk,inner sep=0pt] at (0.57,1.49) {$G_c$};
  \node[note,anchor=east] at (-0.07,1.83) {UAV};
  \node[note,anchor=east] at (-0.07,1.49) {building};
  \node[font=\scriptsize,plotInk,anchor=south,inner sep=0pt] at (1.32,\yNote) {$D_{\min}$};
\end{scope}

\def\yA{6.30}\def\yR{5.36}\def\yP{5.83}
\node[box,anchor=west,minimum width=1.98cm] (bsd) at (13.55,\yA) {BS direction $\hat{\mathbf u}$\\fused range $\hat\rho_{\mathrm{fuse}}$};
\node[box,anchor=west,minimum width=1.98cm] (tau) at (13.55,\yR) {UE delays $\Delta\hat\tau_k$\\check range};
\begin{scope}[shift={(15.84,\yA)},xscale=0.84]
  \coordinate (PT) at (0.74,-0.60);
  \draw[plotGray,line width=0.5pt,rotate around={18:(0.443,-0.825)}] (0.443,-0.825) ellipse (0.46 and 0.19);
  \draw[plotGray!75,line width=0.5pt,rotate around={-22:(0.842,-0.80)}] (0.842,-0.80) ellipse (0.34 and 0.17);
  \draw[plotBlue,line width=0.6pt] (0.30,0) -- (PT);
  \fill[plotBlue] (0.25,-0.05) rectangle (0.35,0.05);
  \fill[plotRed] (PT) circle (1.2pt);
\end{scope}
\draw[arr] (bsd.east) -- (16.03,\yA);
\draw[arr] (tau.east) -- (15.82,\yR);
\node[outp,anchor=east] (pos) at (18.45,\yP) {position $\hat{\mathbf q}$\\ \scriptsize on BS ray\\ \scriptsize + local fit};
\draw[arr] (16.82,\yP) -- (pos.west);
\node[note,anchor=south] at (16.04,4.58) {point on the fused BS ray, no second search};

\def\yTr{3.36}\def\yRd{2.30}\def\yVo{2.83}
\begin{scope}[shift={(13.66,\yTr-0.30)},xscale=0.82]
  \draw[plotInk!50,line width=0.4pt] (0,0) -- (0.98,0);
  \draw[plotInk!50,line width=0.4pt] (0,0) -- (0,0.62);
  \draw[plotRed,line width=0.6pt] (0.06,0.10) -- (0.92,0.52);
  \foreach \x/\y in {0.14/0.10,0.30/0.26,0.46/0.27,0.62/0.39,0.78/0.41,0.90/0.54}{
    \fill[plotBlue] (\x,\y) circle (0.8pt);}
  \node[font=\scriptsize,plotInk,anchor=north,inner sep=1pt] at (0.49,0) {$s$};
\end{scope}
\node[box,anchor=west,minimum width=2.08cm] (trv) at (14.62,\yTr) {transverse:\\angular rate $\dot\phi,\dot\theta$};
\draw[arr] (14.42,\yTr) -- (trv.west);
\begin{scope}[shift={(13.75,\yRd)}]
  \fill[plotGray!22] (0,-0.09) rectangle (0.58,0.09);
  \draw[plotGray,dash pattern=on 1.2pt off 1pt,line width=0.45pt] (0,0) -- (0.58,0);
  \fill[plotGray] (0.29,0.27) circle (0.9pt);
  \fill[plotBlue] (0.29,0.02) circle (1.1pt);
  \fill[plotGray] (0.29,-0.25) circle (0.9pt);
\end{scope}
\node[box,anchor=west,minimum width=2.08cm] (rad) at (14.62,\yRd) {radial: Doppler\\after wrap test};
\draw[arr] (14.42,\yRd) -- (rad.west);
\draw[narr] ([xshift=-0.88cm]trv.south) -- ([xshift=-0.88cm]rad.north);
\node[note,anchor=west] at ($([xshift=-0.80cm]trv.south)!0.5!([xshift=-0.80cm]rad.north)$) {predicts Doppler};
\node[outp,anchor=east] (vout) at (18.45,\yVo) {velocity $\hat{\mathbf v}$};
\draw[plotInk!75,line width=0.6pt,rounded corners=2pt]
  (trv.east) -- (16.86,\yTr) -- (16.86,\yRd) -- (rad.east);
\fill[plotInk!75] (16.86,\yVo) circle (1pt);
\draw[arr] (16.86,\yVo) -- (vout.west);
\node[note] at (16.04,1.70) {one wrap test per UE, no search over wraps};
\node[note,anchor=south] at (16.04,\yNote) {no Doppler passes: radial part marked uncertain};

\draw[plotBlue,line width=0.85pt] (cvb.east) -- (13.20,\yD);
\draw[farr,rounded corners=2pt] (13.20,\yD) |- (bsd.west);
\draw[farr] (13.20,\yR) -- (tau.west);
\draw[farr] (13.20,\yTr) -- (13.62,\yTr);
\draw[farr,rounded corners=2pt] (13.20,\yD) |- (13.71,\yRd);
\fill[plotBlue] (13.20,\yD) circle (1.2pt);
\fill[plotBlue] (13.20,\yR) circle (1.2pt);
\fill[plotBlue] (13.20,\yTr) circle (1.2pt);

\end{tikzpicture}%
}
\caption{Stages of the FUSE receiver for one CPI.}
\label{fig:arch}
\vspace{-2mm}
\end{figure*}
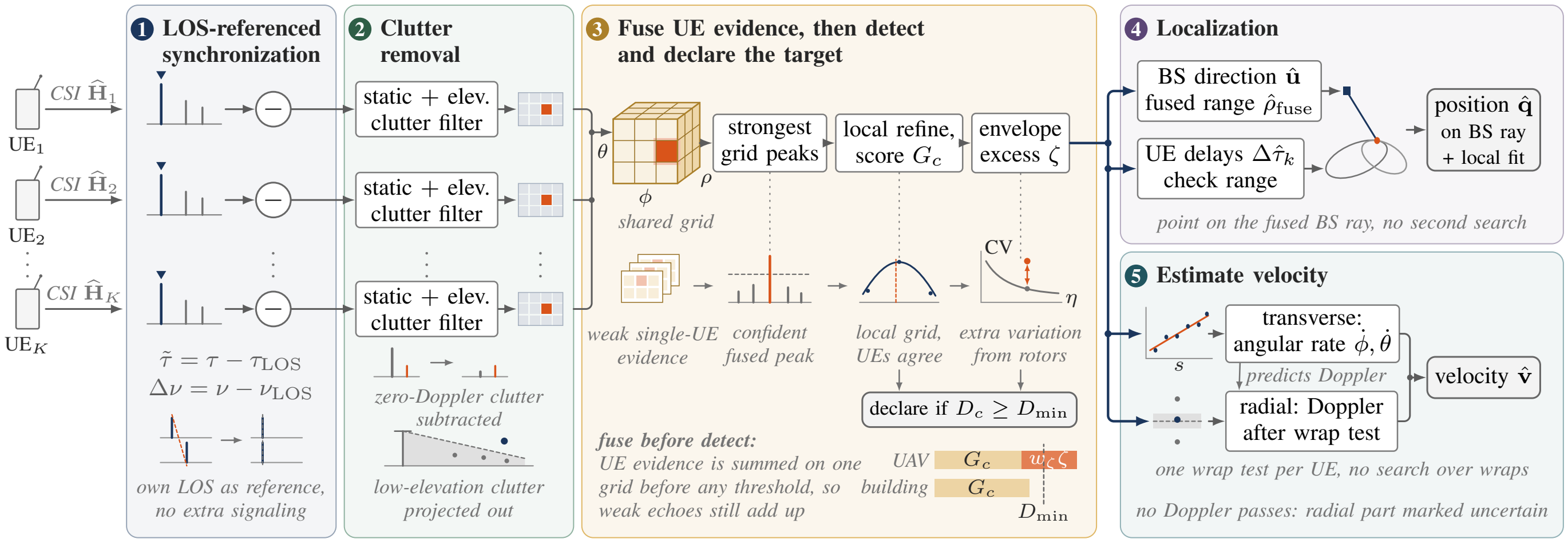

Fig.~\ref{fig:arch} shows how FUSE processes the exported channel estimates of one CPI. The receiver first synchronizes each UE link with its own LOS path (Section~\ref{sec:sync}), because the residuals of Section~\ref{sec:impairments} differ across UEs and occasions and must be removed before the links can be combined. It then suppresses static and low-elevation clutter, fuses the evidence of all UEs on a common 3D position grid, and only then declares a target, after refining the candidates and checking their geometric consistency and slow time envelope (Section~\ref{sec:detect}). Detection comes after fusion because the echo can be too weak on every single link. Position follows from the fused BS direction and range, and velocity is estimated only for the declared target, from the BS angular rate and the Doppler measurements that pass the consistency checks (Section~\ref{sec:velocity}). Algorithm~\ref{S-alg:pipeline} lists the complete sequence with the equations used at each step.

\vspace*{-3mm}\section{LOS-Referenced Synchronization}\label{sec:sync}\label{sec:sync_rationale}

Coherent processing across $N$ subcarriers and $S$ SRS occasions gives delay and Doppler resolution. However, the receiver residuals destroy this coherence. The timing residual $\Delta t_k[s]$ shifts the delay axis. The complex scalar $G_k[s]$ changes the gain and phase for each occasion. The removed Doppler reference $\nu_{\mathrm{ref},k}$ gives each UE a different Doppler origin.

These effects cannot all be recovered from the exported channel alone. As in the reference path methods of Section~\ref{sec:intro}, we use a propagation path as the common reference, here the strong UE-BS LOS. Unlike~\cite{pegoraro2024jump,wang2025clock}, the transceivers are not static and there is no single link. The UEs walk, and the LOS of every UE must place its link on one delay and Doppler origin shared by all UEs, so that their evidence can be fused before detection. Unlike~\cite{bao2026uplink}, the UE distances are not known in advance.
All paths from one UE share the same receiver changes, so the correction estimated on this path applies to the complete UE channel. TA gives the approximate LOS delay, and later fusion measures target delay relative to the LOS, whereas a reflected static path has an unknown excess delay.

\subsection{LOS Delay and Direction Estimation}\label{sec:sync_step1}

The TA based estimate gives the coarse delay $\hat{\tau}_{k}^{(0)}=T_{\mathrm{TA},k}$.
We apply an inverse discrete Fourier transform (IDFT) across the subcarriers to map the exported CE to the delay domain
\begin{equation}
\mathbf{H}_{k}^{\mathrm{del}}[p,s]
=\frac{1}{N}\sum_{n=0}^{N-1}\Hhat_k[n,s]\,e^{j2\pi np/N}\in\mathbb{C}^{M},
\label{eq:delay_idft}
\end{equation}
where $p$ is the delay bin and $\Hhat_k[n,s]$ is the exported CE in Eq.~\eqref{eq:ls_ce}. Using the first $S_0<S$ occasions, the BS searches a small window $\mathcal{W}$ around the TA bin
\begin{equation}
p_k = \arg\max_{p\in\mathcal{W}}
\sum_{s=0}^{S_0-1}\big\|\mathbf{H}_{k}^{\mathrm{del}}[p,s]\big\|_2^2.
\label{eq:delay_search}
\end{equation}
The power sum is insensitive to the varying phase of $G_k[s]$, so a larger $S_0$ would average the noise without assuming slow time coherence.
We set $S_0=1$, since occasion $0$ defines the delay origin of all later corrections. The window $\mathcal W$ is centered on the TA bin, wraps at zero delay, and covers the bias range, the TA error, and three jitter standard deviations. A parabola through the log power of $p_k$ and its two neighbors refines the peak between bins.

At the refined bin $p_k$, the LOS spatial direction is estimated from the sample spatial covariance matrix
\begin{equation}
\mathbf{R}_{k}
= \frac{1}{S_0}\sum_{s=0}^{S_0-1}
\mathbf{H}_{k}^{\mathrm{del}}[p_k,s]\,
\left(\mathbf{H}_{k}^{\mathrm{del}}[p_k,s]\right)^{H}.
\label{eq:los_covariance}
\end{equation}
The principal eigenvector $\hat{\mathbf{a}}_k\in\mathbb{C}^{M}$ of $\mathbf{R}_k$ estimates the LOS steering vector.

\vspace*{-3mm}
\subsection{LOS Reference Construction}\label{sec:sync_step2}

The BS projects the channel onto $\hat{\mathbf{a}}_k$ and removes the coarse LOS delay
\begin{equation}
y_k^{\mathrm{ref}}[n,s]
= \hat{\mathbf{a}}_{k}^{H}\Hhat_k[n,s]\,
e^{j2\pi n\Delta f\,\hat\tau_{k}^{(0)}},
\label{eq:los_projection}
\end{equation}
where $y_k^{\mathrm{ref}}[n,s]\in\mathbb{C}$ is the scalar reference. Removing $\hat{\tau}_{k}^{(0)}$ brings the LOS close to zero delay. The remaining offset $\tau_{k,\mathrm{LOS}}-\hat\tau_{k}^{(0)}+\Delta t_k[s]$ contains the TA error and the timing bias, so it can reach about $130$\,ns, and Section~\ref{sec:sync_step4} removes it. The projection keeps the LOS dominant but cannot remove clutter from the same direction.

One occasion of $y_k^{\mathrm{ref}}[n,s]$ thus reveals two quantities. Its slope over $n$ gives the timing residual, and its flat phase gives the LOS phase at that occasion. The flat phase is the sum of the LOS Doppler phase and $\angle G_k[s]$. These two contributions cannot be separated from the channel estimate.

\vspace*{-3mm}
\subsection{Inter-Occasion Differencing}\label{sec:sync_step3}
We estimate the changes of both between adjacent occasions with the differential product
\begin{equation}
R_k[n,s] = y_k^{\mathrm{ref}}[n,s]\,
\overline{y_k^{\mathrm{ref}}[n,s{-}1]},
\qquad s=1,\ldots,S{-}1,
\label{eq:diff_product}
\end{equation}
where the overline denotes complex conjugation and $R_k[n,s]\in\mathbb{C}$ is the adjacent occasion product. It converts unknowns into increments across occasions
\begin{equation}
R_k[n,s]
\approx A_k[s]\,
e^{j\psi_k[s]}\,
e^{-j2\pi n\Delta f\,\delta\tau_k[s]},
\label{eq:R_model}
\end{equation}
where
\begin{itemize}
\item $\delta\tau_k[s]$ is the change in residual LOS delay between adjacent occasions and determines the slope over $n$. It is mainly caused by receiver timing drift, since UE motion is negligible during the CPI.
\item $\psi_k[s]$ is the flat phase increment. It includes the LOS Doppler step and the change in $\angle G_k[s]$.
\item $A_k[s]\geq0$ is the amplitude factor.
\end{itemize}
The dependence on $n$ separates the two increments.

Each occasion could also be corrected on its own from Eq.~\eqref{eq:los_projection}. The two forms differ only by a delay and phase common to all paths of the UE. Increments are used because the fixed bias $b_{k,t}$, the TA error, and the LOS phase at occasion $0$ cancel in Eq.~\eqref{eq:diff_product}. They remain in the channel as a common delay and phase, and the last step removes the delay.

\vspace*{-3mm}
\subsection{Residual Estimation and Correction}\label{sec:sync_step4}
The phase of $R_k[n,s]$ is linear in $n$, with slope $-2\pi\Delta f\,\delta\tau_k[s]$ and intercept $\psi_k[s]$. We unwrap this phase along $n$ and denote it by $\phi_k[n,s]$. A weighted least squares line fit then gives the slope estimate
\begin{equation}
\widehat{\delta\tau}_k[s]
=-\frac{1}{2\pi\Delta f}\,
\frac{\sum_{n}w_n\,(n-\bar n)\,(\phi_k[n,s]-\bar\phi)}{\sum_{n}w_n\,(n-\bar n)^2},
\label{eq:delta_tau_est}
\end{equation}
where $w_n=|R_k[n,s]|^2$, and $\bar n$ and $\bar\phi$ are the means of $n$ and $\phi_k[n,s]$ with weights $w_n$. Subtracting them removes $\psi_k[s]$ from the fit.
In Eq.~\eqref{eq:psi_est} and in \Eqref{eq:sync_channel}, the index $n$ in the phase ramp is measured from the band center as $n-(N-1)/2$, so an error in $\widehat{\delta\tau}_k[s]$ does not leak into the phase estimate. After removing this slope, coherent summation gives the phase increment
\begin{equation}
\hat\psi_k[s]
=\angle\!\left(\sum_{n=0}^{N-1}R_k[n,s]\,
e^{j2\pi n\Delta f\,\widehat{\delta\tau}_k[s]}\right).
\label{eq:psi_est}
\end{equation}
Starting from occasion $s=0$, the increments give the cumulative timing and phase corrections
\begin{equation}
\hat D_k[s]=\sum_{u=1}^{s}\widehat{\delta\tau}_k[u],
\qquad
\hat\Psi_k[s]=\sum_{u=1}^{s}\hat\psi_k[u],
\label{eq:cumulative}
\end{equation}
where $\hat D_k[0]=\hat\Psi_k[0]=0$. Each timing increment is unambiguous when $|\delta\tau_k[s]|<1/(2K_{\mathrm{TC}}\Delta f)\approx4\,\mu$s, the limit of the comb interpolated channel. The timing drift stays far below it, and so does a TA update during the CPI, one TA step of about $260$\,ns, so the increments follow both like the jitter. The phase increment is needed only modulo $2\pi$.

The relative amplitude estimate
\begin{equation}
\hat\gamma_k[s]
=\frac{\operatorname{median}_{n}\big|\hat{\mathbf{a}}_{k}^{H}\Hhat_k[n,s]\big|}
{\operatorname{median}_{n}\big|\hat{\mathbf{a}}_{k}^{H}\Hhat_k[n,0]\big|}
\label{eq:amp_est}
\end{equation}
tracks $|G_k[s]|/|G_k[0]|$. The median reduces sensitivity to individual subcarriers. The accumulated corrections refer every occasion to occasion $0$, where the LOS still lies at the offset $\delta_{k,0}=\tau_{k,\mathrm{LOS}}-\hat\tau_{k}^{(0)}+\Delta t_k[0]$. We estimate this offset from the refined bin $p_k$ of Eq.~\eqref{eq:delay_search} and remove it, so that the LOS lies at zero delay for every UE.
Finally, the synchronized channel is
\begin{equation}
\Hsync_k[n,s]
=\frac{\Hhat_k[n,s]\,
e^{j2\pi n\Delta f(\hat\tau_{k}^{(0)}+\hat\delta_{k,0}+\hat D_k[s])}\,
e^{-j\hat\Psi_k[s]}}{\hat\gamma_k[s]}.
\label{eq:sync_channel}
\end{equation}
Each path $\ell$ then has the form
\begin{multline}
\widetilde{\alpha}_{k\ell}\,
e^{-j2\pi n\Delta f\,\widetilde\tau_{k\ell}}\,
e^{j2\pi sT_{\mathrm{srs}}\,\Delta\nu_{k\ell}}\\
\times\mathbf{a}_\bs(\phi_{k\ell},\theta_{k\ell})
+\widetilde{\mathbf{w}}_k[n,s],
\label{eq:sync_path}
\end{multline}
where $\widetilde{\alpha}_{k\ell}$ and $\widetilde{\mathbf w}_k[n,s]$ are the corrected path gain and noise. The delay $\widetilde\tau_{k\ell}=\tau_{k\ell}-\tau_{k,\mathrm{LOS}}+b_{k,\tau}$ is measured from the LOS, and $b_{k,\tau}$ is the small error in the estimate of $\delta_{k,0}$ and of the increments. The Doppler $\Delta\nu_{k\ell}=\bar\nu_{k\ell}-\bar\nu_{k,\mathrm{LOS}}+b_{k,\nu}$ is measured from the physical LOS Doppler $\bar\nu_{k,\mathrm{LOS}}$. The residual biases $b_{k,\tau}$ and $b_{k,\nu}$ are covered by the geometric gates.

Two effects limit these corrections, noise and reflections inside the LOS beam.

The noise does not accumulate in Eq.~\eqref{eq:cumulative}. The noise of occasion $s$ enters increments $s$ and $s{+}1$ with opposite signs and cancels in the sum, so $\hat D_k[s]$ has the error of a single increment. For the line fit of Eq.~\eqref{eq:delta_tau_est} this error is $\sigma_\tau\approx\sqrt{12}/(2\pi B\sqrt{N_{\mathrm{occ}}\,\mathrm{SNR}})$, where $N_{\mathrm{occ}}=N/K_{\mathrm{TC}}$ is the number of occupied subcarriers and SNR is that of $y_k^{\mathrm{ref}}$ on one of them. At a fixed UE power the comb does not change $N_{\mathrm{occ}}\mathrm{SNR}$. At our LOS SNR $\sigma_\tau$ is far below one delay bin, as Section~\ref{sec:sync_results} reports. The increments need closely spaced occasions, so with missing or irregular ones, correcting each occasion on its own is preferable.

The reference $y_k^{\mathrm{ref}}$ contains the LOS and every other path inside the LOS beam. A reflection $i$ inside the beam with power $\rho_i\ll1$ relative to the LOS and Doppler $\Delta\nu_i$ relative to it, for example a static reflector seen by a walking UE, makes the reference oscillate. Because the increments telescope, the accumulated correction $\hat\Psi_k[s]$ equals the phase of the reference at occasion $s$ relative to occasion $0$. It therefore carries no mean Doppler bias, but a bounded ripple of about $\sqrt{\rho_i}$\,rad at $\Delta\nu_i$, and Eq.~\eqref{eq:amp_est} adds a gain ripple of the same order. Both are imposed on every path of the UE, so static clutter acquires sidebands at $\pm\Delta\nu_i$ about $10\log_{10}\rho_i$\,dB below its level. These sidebands can fall outside the static clutter notch of Section~\ref{sec:clutter}. A reflection resolved in delay instead shifts the Doppler of every path by a constant, which Table~\ref{tab:sync_cmp} reports. The target echo is far weaker than the LOS, so it does not move the reference.

The method does not estimate the absolute UE clock or reconstruct the frequency reference removed by the communication receiver. It does not need them, because all delays and Doppler shifts are measured from the LOS of each UE. Synchronization does not remove the Doppler that UE motion adds to non-LOS paths relative to the LOS. This Doppler is bounded by $2v_{\ue,\max}/\lambda\approx23$\,Hz, which lies inside the unambiguous interval of $\pm50$\,Hz at $T_{\mathrm{srs}}=10$\,ms.

\vspace*{-3mm}\section{Multistatic Detection, Declaration%
, and Localization}\label{sec:detect}
Many networked ISAC receivers follow a detect-then-fuse order, where each link first declares a peak in delay, Doppler, and angle, and only the resulting detections are associated across links~\cite{tang2025,zhao2025}.
Centralized detectors that fuse before thresholding exist for synchronized access points~\cite{behdad2024multistatic}. The uplink adds unsynchronized UEs and residuals that differ for each link.
The detect-then-fuse order is poorly suited to passive uplink sensing.
The limited UE transmit power and small UAV radar cross section (RCS) can make the target echo much weaker than the LOS path and urban clutter.
A single link may then reject the target before the other UE views can support it.

FUSE reverses this order. At each point of a shared 3D position grid, it aligns every UE response with its predicted excess delay and the common BS arrival direction before combining the evidence. Unrelated clutter is unlikely to agree in both delay and direction across several UEs. Geometry can still select a consistent clutter object, so the receiver also uses the rotor modulation of the slow time envelope to separate the UAV from static clutter%
.

\vspace*{-3mm}
\subsection{Clutter Suppression}\label{sec:clutter}

Before fusion, two mild filters suppress selected clutter.

\subsubsection{Static clutter subtraction}
Static scatterers change little during one CPI when seen from a static UE. We subtract the slow time mean at every subcarrier and antenna
\begin{equation}
\mathbf{H}_k^{(1)}[n,s]
= \Hsync_k[n,s] - \frac{1}{S}\sum_{s'=0}^{S-1}\Hsync_k[n,s'].
\label{eq:static_subtract}
\end{equation}
This is a notch of width $1/T_{\mathrm{obs}}$ around zero Doppler, so it also removes the body echo of a hovering target. A slow UAV keeps its body echo once its bistatic Doppler leaves this $2$\,Hz notch, which takes only about $0.1$\,m/s, and even a hovering UAV keeps its rotor sidebands. Static clutter has neither, which separates a slow UAV from it. Small synchronization errors make strong building echoes vary slightly over slow time, so the mean subtraction leaves a residue. We therefore also remove the one or two strongest slow time components of each UE when they stand far above the rest. The weak target echo never dominates and is kept. For a walking UE, reflections from static scatterers have a Doppler of up to $2v_{\ue,\max}/\lambda\approx23$\,Hz relative to the LOS and are not removed by this notch. The elevation filter and the fusion across UEs must reject them.

\subsubsection{Low-elevation spatial projection}
Moving ground clutter mainly arrives from low elevation. Let $\mathbf{A}_{\mathrm{low}}\in\mathbb{C}^{M\times D}$ contain $D$ steering vectors over $[\theta_{\mathrm{low}},\theta_{\mathrm{high}}]$. The projection onto this low-elevation subspace is $\mathbf{P}_{\mathrm{low}}=\mathbf{A}_{\mathrm{low}}(\mathbf{A}_{\mathrm{low}}^H\mathbf{A}_{\mathrm{low}}+\epsilon_{\mathrm{el}}\mathbf{I}_D)^{-1}\mathbf{A}_{\mathrm{low}}^H$. The small constant $\epsilon_{\mathrm{el}}>0$ stabilizes the inverse. We use the soft filter $\mathbf{F}=\mathbf{I}_M-\xi\mathbf{P}_{\mathrm{low}}$, which gives
\begin{equation}
\Hres_k[n,s]
= \mathbf{F}\,\mathbf{H}_k^{(1)}[n,s].
\label{eq:elevation_filter}
\end{equation}
The factor $\xi\in(0,1)$ controls the suppression. The filter is soft because a hard projection may also remove UAV energy when the array is small or the UAV lies near the elevation boundary.

\vspace*{-3mm}
\subsection{Geometry-Coupled Evidence Fusion}\label{sec:fusion}

\subsubsection{Candidate state space and bistatic delay prediction}
Let $\bm{\theta}=(\phi_c,\theta_c,\rho_c)$ denote a grid point with BS side azimuth, elevation, and range. Its position is $\mathbf{q}_c=\mathbf{p}_\bs+\rho_c\hat{\mathbf{u}}(\phi_c,\theta_c)$, where $\hat{\mathbf{u}}(\phi_c,\theta_c)$ is the unit direction. Let $d_k=\|\mathbf{p}_{\ue,k}-\mathbf{p}_\bs\|$. The predicted excess delay for UE~$k$ is
\begin{equation}
\tau_k^{\mathrm{pred}}(\bm{\theta})
= \frac{
\|\mathbf{p}_{\ue,k}-\mathbf{q}_c\|+\rho_c
-d_k
}{c}.
\label{eq:pred_delay}
\end{equation}

\subsubsection{Delay-Doppler evidence map}
For each candidate direction, the BS beamforms the residual channel
\begin{equation}
X_k[n,s;\bm{\theta}]
= \mathbf{a}_\bs^H(\phi_c,\theta_c)\,\Hres_k[n,s].
\label{eq:beamform}
\end{equation}
Then an IDFT over $n$ gives delay. A discrete Fourier transform (DFT) over $s$ gives Doppler. The resulting power map is $\mathcal{P}_k(\tau,\nu;\bm{\theta})=|X_k(\tau,\nu;\bm{\theta})|^2$.

\subsubsection{Geometry gated log-contrast}
The geometry gate keeps only bins consistent with the candidate
\begin{equation}
\mathcal{G}_k(\bm{\theta})
= \big\{(\tau,\nu)\,:\,
|\tau-\tau_k^{\mathrm{pred}}(\bm{\theta})|\le W_\tau,\;
|\nu|\le \nu_{\mathrm{N}}\big\},
\label{eq:gate}
\end{equation}
where $W_\tau$ is the delay tolerance and $\nu_\mathrm{N}=1/(2T_{\mathrm{srs}})$ is the Nyquist Doppler. The Doppler condition keeps the full observable band because the target Doppler is unknown before detection. The local evidence is
\begin{equation}
\mathcal{L}_k(\bm{\theta})
= \log\!\max_{(\tau,\nu)\in\mathcal{G}_k}\!
\mathcal{P}_k(\tau,\nu;\bm{\theta})
- \log \mu_k^{\mathrm{bg}}(\bm{\theta}),
\label{eq:log_contrast}
\end{equation}
where $\mu_k^{\mathrm{bg}}(\bm{\theta})$ is the $p_0$th percentile of the delay profile outside a $\pm120$\,ns guard around $\tau_k^{\mathrm{pred}}(\bm{\theta})$. This score compares the gated peak with its local background rather than using raw power, since UE link budgets differ widely.

\subsubsection{Range axis normalization}
A strong reflector can raise $\mathcal{L}_k$ over many range hypotheses because of delay sidelobes. A target should form a local peak only near its range. We therefore normalize each fixed-direction range profile $\mathcal{L}_k(\phi_c,\theta_c,\cdot)$
\begin{equation}
\chi_k(\bm{\theta})
= \frac{
\mathcal{L}_k(\bm{\theta})
- \operatorname{med}_{\rho}\!\big[\mathcal{L}_k(\phi_c,\theta_c,\cdot)\big]
}{
\operatorname{MAD}_{\rho}\!\big[\mathcal{L}_k(\phi_c,\theta_c,\cdot)\big]
+ \epsilon
},
\label{eq:chi}
\end{equation}
where $\operatorname{med}_\rho$ and $\operatorname{MAD}_\rho$ are the median and median absolute deviation over $\rho$ for a fixed direction. The normalized score $\chi_k$ measures how well the response is localized in range. Flat clutter gives $\chi_k\approx0$. A target gives a sharp peak at its range.

\subsubsection{Cross-UE evidence fusion}
\begin{figure}[!t]
\centering\setlength{\suppfigw}{1.1\columnwidth}
\begin{tikzpicture}[font=\footnotesize]
\begin{groupplot}[group style={group size=1 by 2,vertical sep=0.30cm,
    xlabels at=edge bottom,xticklabels at=edge bottom},
  panel axis,scale only axis=true,width=0.76\suppfigw,
  clip mode=individual,axis on top=false,set layers=standard,
  xmin=45,xmax=198,xtick={60,80,...,180},
  every axis plot/.append style={line width=0.95pt},
  ylabel style={yshift=-2pt}]
\nextgroupplot[height=2.55cm,ylabel={$\chi_k(\rho)$},
  ymin=-3,ymax=17,ytick={0,5,10,15},
  legend columns=4,legend style={at={(0.5,1.04)},anchor=south,font=\scriptsize,
    draw=none,fill=none,column sep=5pt,inner sep=0pt,
    legend image post style={xscale=0.7}}]
  \begin{pgfonlayer}{axis background}
  \fill[plotAmber!25] (axis cs:127,-3) rectangle (axis cs:141,17);
  \end{pgfonlayer}
  \addplot[plotBlue] table[x=rho,y=chi]{figure/fusion_ue1.dat};
  \addlegendentry{UE$_1$}
  \addplot[plotRed] table[x=rho,y=chi]{figure/fusion_ue2.dat};
  \addlegendentry{UE$_2$}
  \addplot[plotGreen] table[x=rho,y=chi]{figure/fusion_ue3.dat};
  \addlegendentry{UE$_3$}
  \addplot[plotViolet] table[x=rho,y=chi]{figure/fusion_ue4.dat};
  \addlegendentry{UE$_4$}
  \draw[plotInk,line width=0.6pt,dash pattern=on 2.2pt off 1.6pt]
    (axis cs:134,-3) -- (axis cs:134,17);
  \node[anchor=north west,align=left,font=\scriptsize,text=plotViolet,inner sep=1pt]
    at (axis cs:89,15.4) {UE$_4$: no return\\near $\hat\rho$,\\trimmed away};
  \node[anchor=north west,align=left,font=\scriptsize,text=plotInk,inner sep=1pt]
    at (axis cs:146,16.6) {UE$_1$--UE$_3$ peak\\together at $\hat\rho$};
  \draw[plotInk,line width=0.5pt,->,>={Latex[length=1.3mm]}]
    (axis cs:146,11.2) -- (axis cs:137,7.8);
\nextgroupplot[height=1.95cm,xlabel={candidate range $\rho$ [m]},
  ylabel={$\mathcal S(\rho)$},ymin=-0.6,ymax=7,ytick={0,2,4,6}]
  \begin{pgfonlayer}{axis background}
  \fill[plotAmber!25] (axis cs:127,-0.6) rectangle (axis cs:141,7);
  \end{pgfonlayer}
  \addplot[name path=S,draw=none,forget plot]
    table[x=rho,y=S]{figure/fusion_fused.dat};
  \path[name path=zero] (axis cs:45,0) -- (axis cs:198,0);
  \addplot[fill=plotBlue,fill opacity=0.20,draw=none,forget plot] fill between[of=S and zero];
  \addplot[plotBlue,line width=1.1pt]
    table[x=rho,y=S]{figure/fusion_fused.dat};
  \draw[plotInk,line width=0.6pt,dash pattern=on 2.2pt off 1.6pt]
    (axis cs:134,-0.6) -- (axis cs:134,7);
  \addplot[only marks,mark=star,mark size=3.2pt,plotRed,
    mark options={line width=0.9pt},forget plot] coordinates {(133.5,5.88)};
  \node[anchor=west,font=\scriptsize,text=plotRed,inner sep=1pt]
    at (axis cs:138,5.9) {$\hat\rho=134$\,m};
  \node[anchor=south west,align=left,font=\scriptsize,text=plotInk,inner sep=1pt]
    at (axis cs:142,0.4) {trimmed mean of the\\three strongest UEs};
  \node[anchor=west,align=left,font=\tiny,text=plotGray,inner sep=1pt]
    at (axis cs:62,5.3) {only UE$_3$, UE$_4$};
\end{groupplot}
\end{tikzpicture}
\caption{Cross-UE evidence fusion along one candidate range slice.}
\label{S-fig:fusion_concept}
\end{figure}
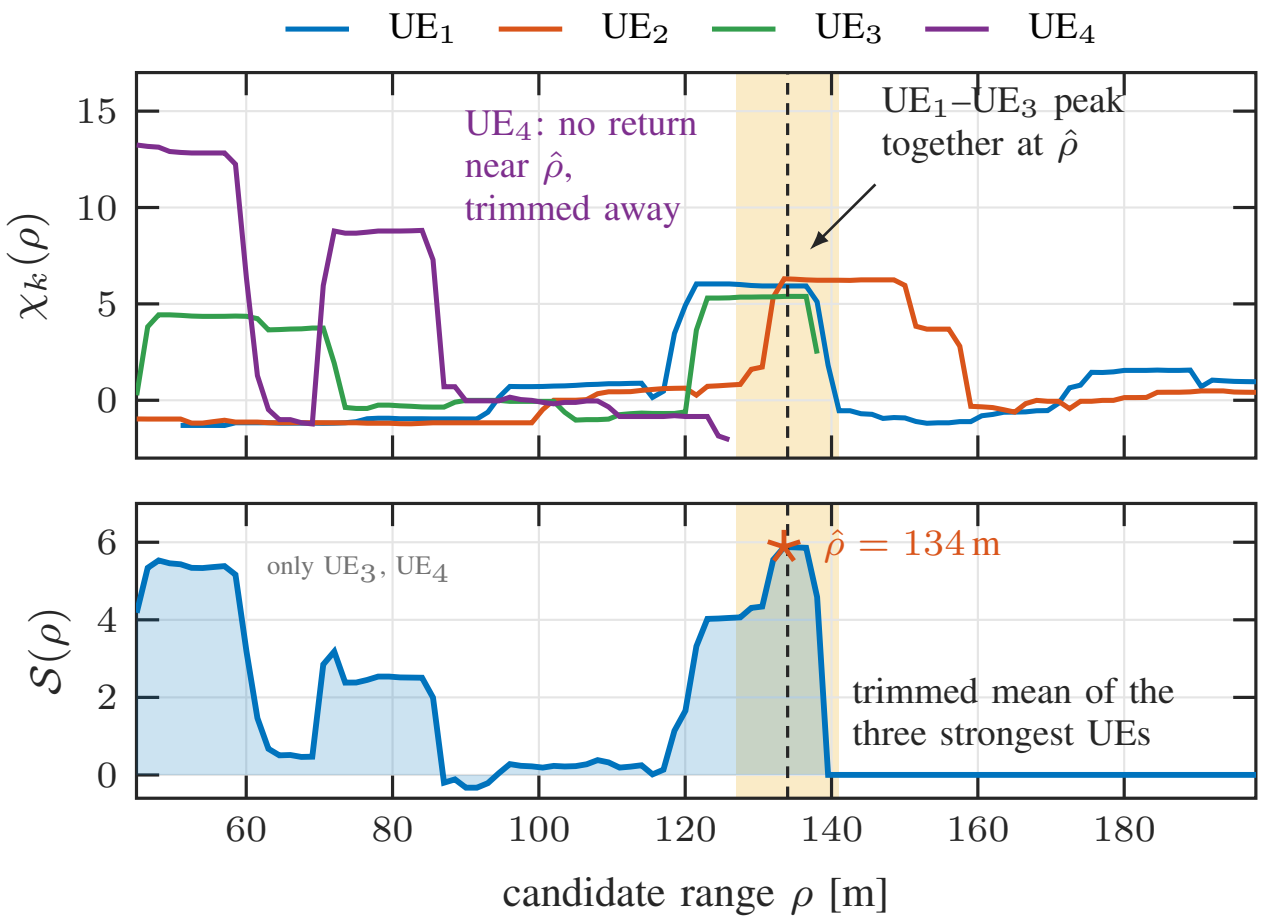

A real target raises $\chi_k$ at the same candidate position for several UEs. Let $\mathcal L_{[1]}(\bm{\theta})\geq\cdots\geq\mathcal L_{[K]}(\bm{\theta})$ be the sorted UE contrasts. We average the $K-1$ largest and normalize the average over range as in Eq.~\eqref{eq:chi}
\begin{equation}
\begin{aligned}
\bar{\mathcal L}(\bm{\theta})&=\frac{1}{K-1}\sum_{i=1}^{K-1}\mathcal L_{[i]}(\bm{\theta}),\\
\mathcal{S}(\bm{\theta})&=\frac{\bar{\mathcal L}(\bm{\theta})-\operatorname{med}_{\rho}\!\big[\bar{\mathcal L}(\phi_c,\theta_c,\cdot)\big]}{\operatorname{MAD}_{\rho}\!\big[\bar{\mathcal L}(\phi_c,\theta_c,\cdot)\big]+\epsilon}.
\end{aligned}
\label{eq:fused_score}
\end{equation}
The trimmed mean removes the weakest UE, so one blocked link cannot suppress a valid candidate. The implementation also subtracts half the standard deviation of the kept contrasts, clips the normalized score, and adds a small term that breaks ties, as Appendix~\ref{S-sec:supp_fusion} details. A candidate with fewer than $K_{\min}$ UEs that satisfy $\chi_k\geq\chi_{\min}$ receives a score penalty, so a response seen on only one link ranks lower but is not rejected.
Fig.~\ref{S-fig:fusion_concept} illustrates this fusion along one candidate range slice. {In Fig.~\ref{S-fig:fusion_concept}, UE$_1$ to UE$_3$ peak together at the target range $\hat\rho$, while UE$_4$ has no return there. Dropping the smallest $\mathcal L_k$ removes UE$_4$, so the fused score keeps a clear peak at $\hat\rho$.}

\vspace*{-3mm}
\subsection{Candidate Refinement and Declaration%
}
\label{sec:refine}\label{sec:cv}

We refine the strongest coarse candidates on a finer local grid, recomputing the fused score of Eq.~\eqref{eq:fused_score} over a small range neighborhood with a narrower gate around the coarse Doppler peak. The preliminary receiver of~\cite{fuseconf} took the median and MAD of Eq.~\eqref{eq:chi} from a local window around each refined candidate. Such a window lies mostly on the delay sidelobes of the target itself, so the MAD grows and a narrow clutter residue can outrank the target. We therefore take the median and MAD over the whole candidate ray on the coarse range grid and use the fine grid only to locate the peak. Parabolic interpolation of the refined range profile gives a range estimate between grid points. The angle is refined afterwards from the sum of the angle maps of the UEs. We then check the UEs separately for similar BS arrival directions and for bistatic delays that give consistent target ranges. Candidates that fail either check are flagged as sidelobes or unrelated multipath components%
, and the declaration gates reject them%
. The UEs that pass both checks form the supporting set $\mathcal K_c$ of candidate $c$, and the later stages use only these UEs.

 The geometric score $G_c$ measures how well one moving target at the candidate explains what the supporting UEs observe. It combines three checks, each mapped to $[0,1]$. The fusion check $g_S$ grows with the fused score $\mathcal S_c$. The velocity check $g_v$ is large when one horizontal velocity explains all Doppler shifts within the margin of UE walking speed. The coupling check $g_\tau$ is large when each delay changes at the rate that its Doppler implies, $\nu_k\approx-f_c\,\dot{\hat\tau}_k$, since target motion changes both together. The three checks give
\begin{equation}
G_c=\kappa_c\,(w_S\,g_S+w_v\,g_v+w_\tau\,g_\tau)\in[0,1],
\label{eq:gc}
\end{equation}
where the weights $w_S$, $w_v$, and $w_\tau$ sum to one and $\kappa_c\in[0.65,1]$ lowers the score when the UEs disagree on the BS direction. Both Doppler checks enter only as soft weights, so a Doppler biased by a reflected path lowers the score of a candidate but never sets its velocity, which Section~\ref{sec:velocity} estimates from the BS angle. Appendix~\ref{S-sec:supp_score} details the three checks.

Geometric consistency alone cannot separate the UAV from static reflections of high buildings, which may pass the same checks%
. We therefore examine the slow time return at each refined candidate. For UE~$k$, we beamform the residual channel $\Hres_k$ toward the estimated BS direction and select the response at its predicted delay. This gives the complex sample $y_k[s]$. Rotor motion causes the envelope of $y_k[s]$ to vary. We measure this variation by
\vspace*{-2mm}
\begin{equation}
\cv_k
:=\frac{\operatorname{std}_{s}\{|y_k[s]|\}}
{\operatorname{mean}_{s}\{|y_k[s]|\}},
\label{eq:cv}
\end{equation}
where $\cv_k$ is the envelope coefficient of variation of UE~$k$. It does not depend on the received power level or on the position of spectral lines, which aliasing moves at a low SRS rate. Let $\eta_k$ be the envelope SNR, the mean power of $y_k[s]$ over the noise floor after the same beamforming and delay gate, which the BS estimates without target information. Over the supporting UEs with valid samples $\mathcal K_v\subseteq\mathcal K_c$, we take the mean CV $\overline{\cv}$ and the median SNR $\eta_{\mathrm{med}}$, and set the score to zero if $|\mathcal K_v|<2$. %

An echo without rotors also has a varying envelope, because noise and the range walk of a moving target through the delay gate both change it. At low SNR the envelope is mostly noise and its CV approaches $\sqrt{(4-\pi)/\pi}\approx0.52$, so a fixed CV threshold would mistake a weak echo without rotors for a rotor target. We therefore compare $\overline{\cv}$ with the CV expected without rotors at the same SNR, $\cv_0(\eta)=\sqrt{c_0+c_1/\eta}$ with $\eta$ in linear units. Its floor $c_0$ is the fluctuation left at high SNR, and $c_1/\eta$ adds the noise. Both are fitted on calibration trials with a target without rotors. The envelope score keeps only the excess over this baseline
\begin{equation}
\zeta=
\sigma\!\Big(\tfrac{\eta_{\mathrm{med}}-\eta_0}{s_\eta}\Big)\,
\min\!\Big\{\tfrac{[\,\overline{\cv}-\cv_0(\eta_{\mathrm{med}})]_+}{\delta_\zeta},\,1\Big\},
\label{eq:cvconf}
\end{equation}
where $[x]_+=\max(x,0)$ and $\sigma(z)=(1+e^{-z})^{-1}$. The first factor switches the score on above the SNR $\eta_0$, below which noise alone can produce an excess, and $s_\eta$ sets how sharply. The second factor is the excess, scaled by $\delta_\zeta$ and capped at one. An echo without rotors thus scores close to zero, so $\zeta$ can only raise a candidate. It lifts a UAV near the threshold above static building reflections that pass the geometric checks, while a target without rotors is still declared when $G_c$ is high enough. The excess also serves as a rotor flag, only an indication, since weak blades leave little excess.

A candidate must first pass three gates
\begin{equation}
\hat z\geq z_{\min},\qquad
\hat\theta_{\mathrm{BS}}\geq\theta_{\min},\qquad
G_c\geq G_{\min},
\label{eq:declgate}
\end{equation}
where $\hat z$ is the candidate height and $\hat\theta_{\mathrm{BS}}$ is its BS elevation. With $\theta_{\min}=15^\circ$ and the BS at $27$\,m, a target at $60$\,m height is covered up to $123$\,m horizontally from the BS and one at $40$\,m up to $49$\,m, and targets below the BS height are not covered. Each remaining candidate receives the declaration score \begin{equation}
D_c=G_c+w_\zeta\zeta,
\label{eq:declscore}
\end{equation}
and is declared when $D_c\geq D_{\min}$. The threshold $D_{\min}$ of each configuration is the largest score in its target-free calibration CPIs plus $0.01$. Table~\ref{S-tab:receiver_constants} lists all gates, weights, and $D_{\min}$, which are selected on separate calibration data and stay fixed during evaluation.
The threshold $D_{\min}$ sets the false alarm rate, which Section~\ref{sec:evaluation} measures in scenes without a target.
The highest scoring candidate is reported.

The fusion reads the evidence of each UE at the delay predicted by the candidate state, so the UE measurements are associated in the state space without an assignment step, and several UAVs would give separate peaks of $\mathcal S$. A ghost built from two UAVs would need echoes within one BS beam that also match the predicted delays of $K_{\min}$ UEs. Closely spaced UAVs can still merge into one peak, and successive cancellation with multi-target tracking is left for future work.
\vspace*{-4mm}
\subsection{Position Recovery}
The refined direction $\hat{\mathbf u}$ and fused range $\hat\rho_{\mathrm{fuse}}$ of the accepted candidate give the initial position
\begin{equation}
\hat{\mathbf q}_0
=\mathbf p_\bs+\hat\rho_{\mathrm{fuse}}\hat{\mathbf u}.
\label{eq:position_fused}
\end{equation}
This range is supported by several UE maps at the same candidate, so we keep it as the main position estimate. %

We use the individual UE delays to check and refine this estimate. Let $\Delta\hat{\tau}_k$ be the target delay relative to the direct LOS path from UE~$k$ to the BS
\begin{equation}
\begin{aligned}
\Delta\hat{\tau}_k
&=\hat{\tau}_{k,\mathrm{tgt}}-\hat{\tau}_{k,\mathrm{LOS}},\\
c\,\Delta\hat{\tau}_k
&=\|\mathbf p_{\ue,k}-\mathbf q\|_2
+\|\mathbf q-\mathbf p_\bs\|_2\\
&\quad-\|\mathbf p_{\ue,k}-\mathbf p_\bs\|_2.
\end{aligned}
\label{eq:los_referenced_excess_delay}
\end{equation}
The subtraction removes the common timing offset and keeps the excess path length. Substituting a position $\mathbf{p}_\bs+\rho\hat{\mathbf u}$ on the fused BS ray into Eq.~\eqref{eq:los_referenced_excess_delay} gives the range implied by UE~$k$
\begin{equation}
\hat{\rho}_k
= \frac{
c\,\Delta\hat\tau_k\,\big(c\,\Delta\hat\tau_k+2d_k\big)
}{
2\big(\mathbf{d}_k^T\hat{\mathbf{u}}
+ c\,\Delta\hat\tau_k + d_k\big)
},
\label{eq:rho_closed}
\end{equation}
where $\mathbf{d}_k=\mathbf{p}_\bs-\mathbf{p}_{\ue,k}$ and $d_k=\|\mathbf d_k\|_2$. We reject UE delays whose implied ranges disagree with the fused candidate.

Starting from $\hat{\mathbf q}_0$, a local refinement uses the remaining UE delays to make a small 3D correction. Its Huber cost keeps an outlying delay from dominating the fit. We accept the correction only when it reduces the delay mismatch, keeps the position and BS direction changes within fixed limits, and stays inside the allowed airspace. Otherwise, we report $\hat{\mathbf q}_0$. This prevents one reflected UE path from pulling the position far from the declared target. The experimental limits are given in Table~\ref{S-tab:receiver_constants}.

Eq.~\eqref{eq:rho_closed} is exact for a direct UE-target-BS path. A reflected path can still support localization if its last hop preserves the target angle of arrival (AoA) and the reflection adds little length to the UE-target segment. Its measured AoA and delay are then close to those of the direct path. A UE side wall reflection can meet both conditions even though it changes the illumination direction at the target. Its delay still helps localization, but its Doppler can be biased, which motivates our velocity method.

\vspace*{-3mm}\section{Angular Rate Aided Velocity Estimation}\label{sec:velocity}

Velocity is estimated only after a candidate is declared and its position $\hat{\mathbf q}$ is known. The estimated
position gives the BS-target direction. Two problems remain. The SRS period can wrap the Doppler, and urban multipath can make the Doppler inconsistent with the direct bistatic geometry.

A common approach estimates velocity from several unwrapped Doppler measurements and assumes that direct UE-target-BS paths dominate~\cite{dopplermultistatic,yang2019}.
This assumption often fails in urban multipath. A strong signal may reflect from a wall before reaching the target, so its Doppler does not give the radial velocity under the direct path model.
Differencing the positions of two consecutive CPIs turns a position error of a few meters into a velocity error of several m/s at $T_{\mathrm{obs}}=0.5$\,s, and a tracker needs several CPIs before its velocity converges.
We therefore estimate velocity from the BS angular rate and call this estimator angular rate velocity (ARV). ARV runs for every declared target and gives a velocity from each CPI, which a tracker can refine later, and a Doppler measurement is added only when it passes checks of Section~\ref{sec:arv}.

\vspace*{-3mm}
\subsection{BS Angular Rate Velocity Estimation}\label{sec:arv}

\begin{figure}[!t]
\centering
\begin{adjustbox}{max width=\columnwidth}\begin{tikzpicture}[font=\scriptsize,line cap=round,line join=round,
  x={(0.4675cm,-0.102cm)},y={(0.255cm,0.442cm)},z={(0cm,0.357cm)},
  >={Latex[length=1.6mm,width=1.3mm]},
  tag/.style={fill=white,fill opacity=0.55,text opacity=1,inner sep=1.4pt,
    rounded corners=1pt,align=center}]
\definecolor{ffOrange}{RGB}{197,90,17}
\definecolor{ffPeach}{RGB}{250,222,205}
\definecolor{ffTop}{RGB}{236,242,249}
\definecolor{ffFront}{RGB}{214,226,239}
\definecolor{ffSide}{RGB}{190,207,226}
\definecolor{ffEdge}{RGB}{128,152,180}
\definecolor{ffGround}{RGB}{244,247,251}
\definecolor{ffStreet}{RGB}{226,232,240}
\definecolor{ffLabel}{RGB}{31,78,121}
\newcommand{\building}[6]{%
  \fill[#6,draw=ffEdge,line width=0.35pt]
    (#1,#3,0) -- (#2,#3,0) -- (#2,#3,#5) -- (#1,#3,#5) -- cycle;
  \fill[ffSide,draw=ffEdge,line width=0.35pt]
    (#2,#3,0) -- (#2,#4,0) -- (#2,#4,#5) -- (#2,#3,#5) -- cycle;
  \fill[ffTop,draw=ffEdge,line width=0.35pt]
    (#1,#3,#5) -- (#2,#3,#5) -- (#2,#4,#5) -- (#1,#4,#5) -- cycle;}
\newcommand{\windows}[4]{%
  \pgfmathtruncatemacro{\nz}{floor((#4-0.85)/0.7)}
  \foreach \zz in {0,...,\nz}{
    \pgfmathsetmacro{\zb}{0.45+\zz*0.7}
    \foreach \xx in {#1,...,#2}{
      \fill[white,opacity=0.75]
        (\xx,#3,\zb) -- (\xx+0.3,#3,\zb) -- (\xx+0.3,#3,\zb+0.34) -- (\xx,#3,\zb+0.34) -- cycle;}}}
\newcommand{\swindows}[4]{%
  \pgfmathtruncatemacro{\nz}{floor((#4-0.85)/0.7)}
  \foreach \zz in {0,...,\nz}{
    \pgfmathsetmacro{\zb}{0.45+\zz*0.7}
    \foreach \yy in {#2,...,#3}{
      \fill[white,opacity=0.55]
        (#1,\yy,\zb) -- (#1,\yy+0.3,\zb) -- (#1,\yy+0.3,\zb+0.34) -- (#1,\yy,\zb+0.34) -- cycle;}}}
\fill[ffGround] (-0.2,-0.2,0) -- (11.4,-0.2,0) -- (11.4,6.6,0) -- (-0.2,6.6,0) -- cycle;
\fill[ffStreet] (-0.2,2.6,0) -- (11.4,2.6,0) -- (11.4,5.2,0) -- (-0.2,5.2,0) -- cycle;
\draw[white,line width=0.6pt,dash pattern=on 3pt off 2.5pt] (-0.2,3.9,0) -- (11.4,3.9,0);
\building{3.0}{9.8}{5.2}{6.4}{3.6}{ffPeach}
\windows{3}{9}{5.2}{3.6}
\building{0.0}{2.2}{4.0}{6.4}{2.4}{ffFront}
\windows{0}{1}{4.0}{2.4}
\swindows{2.2}{4}{5}{2.4}
\coordinate (BS) at (1.1,4.5,3.3);
\draw[plotInk,line width=1.2pt] (1.1,4.5,2.4) -- (1.1,4.5,3.05);
\fill[plotInk] ($(BS)+(-0.16cm,-0.16cm)$) rectangle ($(BS)+(0.16cm,0.16cm)$);
\foreach \i in {-0.09,-0.03,0.03,0.09}
  \foreach \j in {-0.09,-0.03,0.03,0.09}
    \fill[white] ($(BS)+(\i cm,\j cm)$) circle (0.014cm);
\node[anchor=east,text=plotInk,font=\footnotesize] at ($(BS)+(-0.2cm,0.02cm)$) {BS};
\coordinate (UAV) at (5.5,4.4,3.0);
\coordinate (UAVn) at (3.7,3.14,3.0);
\coordinate (UE) at (9.8,0.3,0);
\coordinate (P) at (6.10,5.2,2.58);
\coordinate (H) at (7.5,2.49,1.60);
\fill[ffEdge,opacity=0.35] (5.5,4.4,0) circle [x radius=0.18cm,y radius=0.07cm];
\draw[ffEdge,line width=0.4pt,dash pattern=on 1pt off 1.2pt] (5.5,4.4,0) -- (UAV);
\draw[plotGray,line width=0.75pt,dash pattern=on 2.4pt off 1.8pt] (UE) -- (UAV);
\building{3.5}{7.5}{0.0}{2.6}{1.8}{ffFront}
\windows{4}{7}{0.0}{1.8}
\swindows{7.5}{0}{2}{1.8}
\node[text=plotRed,font=\small,inner sep=0pt] at (H) {$\times$};
\node[tag,text=plotRed,anchor=east] at ($(H)+(-0.16cm,0.0cm)$)
  {first-order\\[-1pt]path blocked};
\fill[plotGreen!80!black] (UE) circle (2.2pt);
\node[anchor=north,text=plotGreen!80!black,font=\footnotesize,inner sep=1.5pt] at (UE) {UE};
\draw[ffOrange,line width=1.0pt,
  decoration={markings,mark=at position 0.5 with {\arrow{Latex[length=1.6mm,width=1.3mm]}}},
  postaction={decorate}] (UE) -- (P);
\draw[ffOrange,line width=1.0pt,
  decoration={markings,mark=at position 0.62 with {\arrow{Latex[length=1.6mm,width=1.3mm]}}},
  postaction={decorate}] (P) -- (UAV);
\fill[ffOrange] (P) circle (1.6pt);
\fill[white] (P) circle (0.7pt);
\draw[ffOrange,line width=0.4pt] (P) -- ($(P)+(0.0,0,1.0)$);
\node[tag,text=ffOrange,anchor=south] at ($(P)+(0.0,0,1.0)$)
  {wall reflection\\[-1pt]{\tiny small excess delay}};
\draw[ffOrange,line width=0.7pt,<->,>={Latex[length=1.2mm,width=1.0mm]}]
  ($(UAV)!0.45cm!(P)$) to[bend right=50] ($(UAV)!0.45cm!(UE)$);
\node[tag,text=ffOrange,anchor=west,align=left] at ($(UAV)+(0.98cm,-0.30cm)$)
  {arrival direction\\[-1pt]differs};
\draw[plotBlue,line width=1.2pt] (BS) -- (UAV);
\draw[plotBlue,line width=1.2pt,opacity=0.35] (BS) -- (UAVn);
\draw[plotBlue,line width=0.8pt,->] ($(BS)!0.80cm!(UAV)$) to[bend left=16] ($(BS)!0.80cm!(UAVn)$);
\node[text=plotBlue,anchor=north,inner sep=1pt] at ($(BS)!0.98cm!(UAV)+(0.02cm,-0.12cm)$) {$\Delta\phi$};
\path (BS) -- (UAV) node[pos=0.47,above=1pt,sloped,font=\tiny,text=plotBlue,inner sep=0pt]
  {shared last hop};
\newcommand{\uav}[2]{%
  \begin{scope}[opacity=#2]
  \draw[plotInk,line width=0.9pt] ($(#1)+(-0.17cm,-0.11cm)$) -- ($(#1)+(0.17cm,0.11cm)$);
  \draw[plotInk,line width=0.9pt] ($(#1)+(-0.17cm,0.11cm)$) -- ($(#1)+(0.17cm,-0.11cm)$);
  \fill[plotInk] (#1) circle (0.05cm);
  \foreach \dx/\dy in {-0.17/-0.11,0.17/0.11,-0.17/0.11,0.17/-0.11}
    \draw[plotInk,line width=0.55pt] ($(#1)+(\dx cm,\dy cm)$) circle (0.08cm);
  \end{scope}}
\uav{UAVn}{0.28}
\uav{UAV}{1.0}
\node[anchor=south,text=plotInk,font=\footnotesize,inner sep=1pt] at ($(UAV)+(0.02cm,0.19cm)$) {UAV};
\draw[->,plotGreen!75!black,line width=1.1pt] ($(UAV)+(-0.35,-0.245,0)$) -- ($(UAV)+(-1.15,-0.805,0)$);
\node[anchor=north,text=plotGreen!75!black,inner sep=1.5pt] at ($(UAV)+(-0.75,-0.525,0)$) {$\mathbf v$};
\end{tikzpicture}\end{adjustbox}
\caption{Angular rate velocity geometry in an urban street.}
\label{S-fig:arvgeo}
\end{figure}
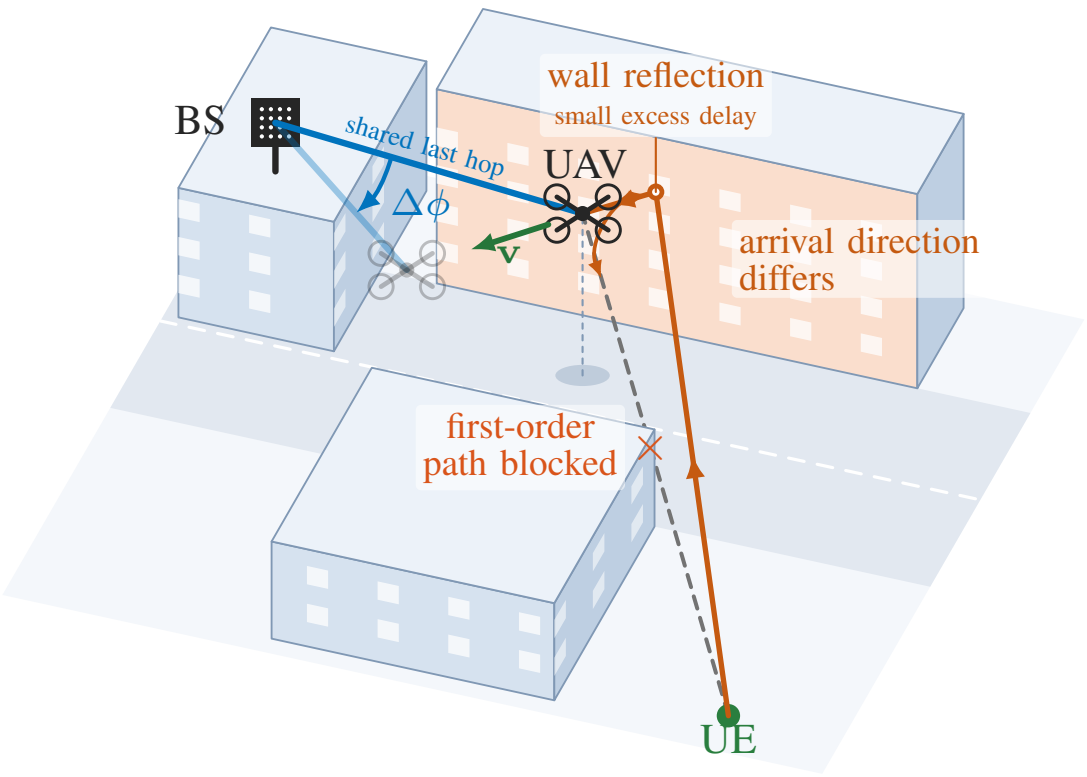

For both a direct UE-target-BS path and a UE-wall-target-BS path (Fig.~\ref{S-fig:arvgeo}), the signal arrives from the target direction when the target is the last reflection before the BS. The change in this direction is unaffected by the reflection before the target and by Doppler wrapping, so it gives the transverse velocity. For a fixed angle accuracy, the transverse velocity error grows linearly with range.

At each SRS occasion, the BS beamforms the delay-gated array snapshot near the detected direction and estimates the target azimuth $\hat\phi[s]$ and elevation $\hat\theta[s]$.
The BS then estimates the rates of change of these angles over the CPI, $\boldsymbol\omega=[\dot\phi,\dot\theta]^T$.

Let $\mathbf J(\hat{\mathbf q})\in\mathbb R^{2\times3}$ be the Jacobian of the BS azimuth and elevation with respect to target position. It follows in closed form by differentiating the azimuth and elevation of $\hat{\mathbf q}-\mathbf p_\bs$. The angular rate satisfies
\begin{equation}
\boldsymbol\omega=\mathbf J(\hat{\mathbf q})\mathbf v,
\qquad
\mathbf J=\frac{\partial(\phi,\theta)}{\partial\mathbf q}\bigg|_{\hat{\mathbf q}}.
\label{eq:anglerate}
\end{equation}

\vspace*{-6mm}
\subsection{Radial Component and Reliability}

Eq.~\eqref{eq:anglerate} provides two constraints and therefore estimates only the transverse velocity $\mathbf v_\perp$. It does not observe motion along the BS-target line, denoted by $v_r$. To recover this radial component, we use an unwrapped Doppler measurement only when a reliable direct UE-target-BS path is available. Let $\mathcal D$ denote the accepted direct-path set, let $\nu_k$ and $\nu_k^{\mathrm{unw}}$ be the wrapped and unwrapped Doppler measurements of UE~$k$, and define $\mathbf a_k^T=(f_c/c)(\hat{\mathbf u}_{\mathrm{tgt}\to\bs}-\hat{\mathbf u}_{\ue_k\to\mathrm{tgt}})^T$. The unit vectors point from the target to the BS and from UE~$k$ to the target. The product $\mathbf a_k^T\mathbf v$ is the Doppler of the direct bistatic path.

Because the synchronized Doppler is referenced to the direct UE-BS path, UE motion does not cancel completely. Its residual contribution is $\nu_k^{\ue}=(f_c/c)(\hat{\mathbf u}_{\ue_k\to\mathrm{tgt}}-\hat{\mathbf u}_{\ue_k\to\bs})^T\mathbf v_{\ue,k}$. Here, $\hat{\mathbf u}_{\ue_k\to\bs}$ is the unit direction from UE~$k$ to the BS, and $\mathbf v_{\ue,k}$ is the UE velocity. The BS does not know the UE velocity, but the speed bound $v_{\ue,\max}$ gives $|\nu_k^{\ue}|\leq b_k$, where $b_k=(f_c/c)\|\hat{\mathbf u}_{\ue_k\to\mathrm{tgt}}-\hat{\mathbf u}_{\ue_k\to\bs}\|_2v_{\ue,\max}$.

We scale the angle equations to Doppler units using
$\mathbf A_\omega=(f_c/c)\hat\rho\mathbf J$ and
$\mathbf y_\omega=(f_c/c)\hat\rho\boldsymbol\omega$, where
$\hat\rho=\|\hat{\mathbf q}-\mathbf p_\bs\|_2$. We then estimate
\begin{equation}
\begin{aligned}
\hat{\mathbf v}=\arg\min_{\mathbf v}\;&
\left\|\mathbf A_\omega\mathbf v-\mathbf y_\omega\right\|_2^2
+\sum_{k\in\mathcal D}
\left[\left|\mathbf a_k^T\mathbf v-\nu_k^{\mathrm{unw}}\right|-b_k\right]_+^2 \\
&+\lambda_v\left\|\frac{\mathbf v}{v_{\mathrm{ref}}}\right\|_2^2
+\lambda_z\left(\frac{v_z}{v_{\mathrm{ref}}}\right)^2,
\end{aligned}
\label{eq:vel_solve}
\end{equation}
where $[x]_+=\max(x,0)$ and $v_{\mathrm{ref}}$ sets the velocity scale. The weight $\lambda_v$ limits an unsupported large speed. Over one short CPI, we assume that vertical motion is smaller than horizontal motion. The weak term with $\lambda_z$ prevents the unobserved vertical component from taking an arbitrary value. The first term uses angular rate, and the second uses accepted Doppler and allows for the unknown UE walking speed.

The angular rate estimate also resolves the Doppler wrap. Let $\hat{\mathbf v}_{\mathrm{ARV}}$ be the solution of Eq.~\eqref{eq:vel_solve} with $\mathcal D=\emptyset$. The receiver chooses $m_k\in\mathbb Z$ so that $\nu_k^{\mathrm{unw}}=\nu_k+m_k/T_{\mathrm{srs}}$ is closest to $\mathbf a_k^T\hat{\mathbf v}_{\mathrm{ARV}}$. A UE measurement enters $\mathcal D$ only when its delay is close to the target delay and $|\nu_k^{\mathrm{unw}}-\mathbf a_k^T\hat{\mathbf v}_{\mathrm{ARV}}|\leq W_\nu$. This check rejects reflected paths whose Doppler is incompatible with the target direction. Because of the horizontal flight prior, $\hat{\mathbf v}_{\mathrm{ARV}}$ contains a radial component set by the prior. Minimizing Eq.~\eqref{eq:vel_solve} with $\mathcal D=\emptyset$ over the unobserved radial coordinate gives $v_r=-\lambda_z u_z v_{\perp,z}/(\lambda_v+\lambda_z u_z^2)$, where $\hat{\mathbf u}=(u_x,u_y,u_z)$ is the BS-target direction and $v_{\perp,z}$ is the vertical part of the transverse velocity. This wrap choice assumes that the remaining radial Doppler stays within $W_\nu$, which corresponds to about $1.1$\,m/s of radial motion for $W_\nu=25$\,Hz.
A faster radial motion can select a wrong wrap, which raises the ARV error for random headings in Section~\ref{sec:wi_vel}. If $\mathcal D$ is empty, the receiver reports the ARV estimate and marks its radial component as uncertain.
Our routes are mostly transverse to the BS line of sight, which favors ARV. For flight toward the BS, the radial component comes from the prior or from accepted Doppler measurements.
\vspace*{-4mm}\section{Simulation Results}
\label{sec:evaluation}\label{sec:method}\label{sec:results}
\subsection{Evaluation Scenarios}\label{sec:scenarios}
We evaluate FUSE in two settings, a Wireless InSite digital twin of the Kalasatama district in Helsinki, and a statistical channel for repeated trials. Both use $f_c=3.5$\,GHz, $\Delta f=30$\,kHz, and $N=3264$ active subcarriers with $B\approx98$\,MHz. Each CPI has $S=50$ SRS occasions spaced by $T_{\mathrm{srs}}=10$\,ms, giving $T_{\mathrm{obs}}=0.5$\,s, and the BS uses an $8\times8$ UPA unless noted otherwise. The statistical channel searches the front half space of the array%
, whereas the digital twin searches only the field of view of the installed array.

\begin{table}[!t]
\centering
\caption{Target Model and Receiver Residuals Used in the Simulations}
\label{tab:receiver_parameters}
\footnotesize
\setlength{\tabcolsep}{3pt}
\renewcommand{\arraystretch}{1.05}
\begin{tabular}{@{}ll@{}}
\toprule
\multicolumn{2}{@{}l}{\textit{UAV model}}\\
$(P,N_b,r_b,\rho_{\mathrm U})$ & $4$, $2$, $0.12$\,m, $0.91$ \\
rotor rates $f_{\mathrm{rot},p}$ & $78$, $83$, $91$, $97$\,Hz \\
vibration $(D_v,f_v)$ & $1$\,mm, $\mathcal U(92,108)$\,Hz \\[1.5pt]
\multicolumn{2}{@{}l}{\textit{Receiver residuals}}\\
timing bias $b_{k,t}$ & $\mathcal U(-130,130)$\,ns \\
timing jitter $\epsilon_{k,t}[s]$ & $\mathcal N(0,15^2)$\,ns$^2$ \\
Doppler reference $\nu_{\mathrm{ref},k}$ & $\mathcal U(-30,30)$\,Hz \\
LOS delay prediction error (window center) & $\mathcal U(-50,50)$\,ns \\
$G_k[s]$ phase, gain bias, gain variation & $\mathcal N(0,(3^\circ)^2)$, $1$\,dB, $0.3$\,dB \\
AGC probability, step std.%
, clipping & $0.06$, $2$\,dB, $\pm4$ and $\pm8$\,dB \\
\bottomrule
\end{tabular}
\vspace{-2mm}
\end{table}
Table~\ref{tab:receiver_parameters} lists the target model and the receiver residuals, and Table~\ref{S-tab:receiver_constants}{} lists the receiver constants. The jitter, phase, and AGC values depend on the operator and are assumed, so we also test a stress case. Its timing steps between occasions reach $\pm260$\,ns, and the common phase is uniform in $[-\pi,\pi)$ at each occasion, as in commercial transceivers~\cite{ratnam2024}.
The target power follows the bistatic Friis radar equation
\begin{equation}
|\alpha^{\mathrm{tgt}}_k|=\sqrt{\frac{\lambda^2\sigma_{\mathrm{tgt}}}{(4\pi)^3
\|\mathbf{p}_{\ue,k}-\mathbf{q}\|^2\|\mathbf{q}-\mathbf{p}_{\bs}\|^2}}.
\label{eq:bistatic_friis}
\end{equation}
Following~\cite{tr38901}, we set $\sigma_{\mathrm{tgt}}=-13$\,dBsm for a small UAV in both environments and report $0$\,dBsm as a favorable case.
{All UEs use the same noise power, set to give an average LOS SNR of $25+10\log_{10}K_{\mathrm{TC}}$\,dB on each occupied resource element and antenna before integration, so the UE power does not depend on the comb. With comb $4$ this gives the $31$\,dB in Table~\ref{S-tab:link_budget}. Table~\ref{S-tab:link_budget} gives the link budget of the statistical scene.}
\begin{table}[!t]
\centering
\caption{%
Link Budget of the Statistical Scene (UE~$1$, Comb~$4$, $-13$\,dBsm)%
}
\label{S-tab:link_budget}
\scriptsize
\setlength{\tabcolsep}{3pt}
\renewcommand{\arraystretch}{1.05}
\begin{tabular}{@{}lr@{}}
\toprule
Quantity & Value \\
\midrule
UE power, total and on each occupied element ($816$) & $23$, $-6.1$\,dBm \\
LOS path loss ($97$\,m) & $83.1$\,dB \\
Target path loss ($86.7$\,m and $53.2$\,m), Eq.~\eqref{eq:bistatic_friis} & $140.6$\,dB \\
LOS SNR at full power ($3$\,dB noise figure), simulated & $37$, $31$\,dB \\
Target SNR before integration & $-26.5$\,dB \\
Coherent gain of array, subcarriers, slow time & $18$, $29$, $17$\,dB \\
Target SNR after array and subcarriers, after slow time & $20.7$, $37.7$\,dB \\
\bottomrule
\end{tabular}
\end{table}

\begin{figure}[!t]
\centering
\def\sceneBuildings#1{\begin{scope}[#1]
\filldraw (64.0,81.8)--(66.0,74.2)--(66.0,84.2)--cycle;
\filldraw (66.0,74.2)--(74.0,73.2)--(66.0,84.2)--cycle;
\filldraw (74.0,73.2)--(66.0,88.2)--(66.0,84.2)--cycle;
\filldraw (66.0,84.2)--(66.0,88.2)--(64.0,84.2)--cycle;
\filldraw (98.0,68.2)--(120.0,62.8)--(74.0,73.2)--cycle;
\filldraw (74.0,73.2)--(120.0,62.8)--(66.0,88.2)--cycle;
\filldraw (66.0,88.2)--(120.0,62.8)--(66.0,90.8)--cycle;
\filldraw (120.0,62.8)--(120.0,69.2)--(66.0,90.8)--cycle;
\filldraw (120.0,69.2)--(120.0,71.8)--(66.0,90.8)--cycle;
\filldraw (66.0,90.8)--(120.0,71.8)--(120.0,77.8)--cycle;
\filldraw (76.0,60.8)--(66.0,74.2)--(68.0,54.8)--cycle;
\filldraw (76.0,60.8)--(68.0,54.8)--(74.0,58.2)--cycle;
\filldraw (76.0,60.8)--(74.0,58.2)--(76.0,59.2)--cycle;
\filldraw (66.0,74.2)--(76.0,60.8)--(74.0,73.2)--cycle;
\filldraw (16.0,73.8)--(18.0,80.8)--(14.0,81.2)--cycle;
\filldraw (16.0,73.8)--(14.0,81.2)--(14.0,74.8)--cycle;
\filldraw (42.0,75.8)--(28.0,74.2)--(30.0,54.2)--cycle;
\filldraw (42.0,75.8)--(30.0,54.2)--(38.0,54.8)--cycle;
\filldraw (42.0,75.8)--(38.0,54.8)--(38.0,52.8)--cycle;
\filldraw (42.0,75.8)--(38.0,52.8)--(44.0,53.8)--cycle;
\filldraw (8.0,91.2)--(-10.0,95.2)--(-2.0,61.8)--cycle;
\filldraw (8.0,91.2)--(-2.0,61.8)--(-2.0,60.8)--cycle;
\filldraw (0.0,61.2)--(2.0,60.8)--(8.0,91.2)--cycle;
\filldraw (0.0,61.2)--(8.0,91.2)--(-2.0,60.8)--cycle;
\filldraw (0.0,61.2)--(-2.0,60.8)--(0.0,60.2)--cycle;
\filldraw (40.0,96.2)--(26.0,86.8)--(28.0,74.2)--cycle;
\filldraw (40.0,96.2)--(28.0,74.2)--(42.0,75.8)--cycle;
\filldraw (18.0,22.2)--(10.0,27.8)--(16.0,24.2)--cycle;
\filldraw (4.0,29.8)--(2.0,27.2)--(8.0,24.2)--cycle;
\filldraw (4.0,29.8)--(8.0,24.2)--(8.0,25.8)--cycle;
\filldraw (4.0,29.8)--(8.0,25.8)--(10.0,27.8)--cycle;
\filldraw (4.0,29.8)--(10.0,27.8)--(4.0,30.8)--cycle;
\filldraw (-12.0,35.2)--(-8.0,27.8)--(0.0,23.2)--cycle;
\filldraw (-12.0,39.2)--(-12.0,35.2)--(0.0,23.2)--cycle;
\filldraw (2.0,27.2)--(-6.0,31.2)--(0.0,23.2)--cycle;
\filldraw (8.0,24.2)--(2.0,27.2)--(0.0,23.2)--cycle;
\filldraw (8.0,24.2)--(0.0,23.2)--(-2.0,20.8)--cycle;
\filldraw (8.0,24.2)--(-2.0,20.8)--(0.0,19.8)--cycle;
\filldraw (8.0,24.2)--(0.0,19.8)--(0.0,17.8)--cycle;
\filldraw (8.0,24.2)--(0.0,17.8)--(2.0,15.8)--cycle;
\filldraw (6.0,20.2)--(2.0,15.8)--(10.0,12.2)--cycle;
\filldraw (6.0,20.2)--(10.0,12.2)--(20.0,6.2)--cycle;
\filldraw (6.0,20.2)--(20.0,6.2)--(22.0,10.2)--cycle;
\filldraw (6.0,20.2)--(22.0,10.2)--(22.0,10.8)--cycle;
\filldraw (12.0,16.8)--(6.0,20.2)--(22.0,10.8)--cycle;
\filldraw (12.0,16.8)--(22.0,10.8)--(22.0,16.2)--cycle;
\filldraw (12.0,16.8)--(22.0,16.2)--(20.0,18.2)--cycle;
\filldraw (12.0,16.8)--(20.0,18.2)--(18.0,20.2)--cycle;
\filldraw (12.0,16.8)--(18.0,20.2)--(18.0,22.2)--cycle;
\filldraw (14.0,20.2)--(12.0,16.8)--(18.0,22.2)--cycle;
\filldraw (14.0,20.2)--(18.0,22.2)--(16.0,24.2)--cycle;
\filldraw (14.0,20.2)--(16.0,24.2)--(10.0,27.8)--cycle;
\filldraw (14.0,20.2)--(10.0,27.8)--(8.0,25.8)--cycle;
\filldraw (14.0,20.2)--(8.0,25.8)--(8.0,24.2)--cycle;
\filldraw (-4.0,33.8)--(-4.0,33.2)--(2.0,30.2)--cycle;
\filldraw (-4.0,33.8)--(2.0,30.2)--(4.0,30.8)--cycle;
\filldraw (-4.0,33.8)--(4.0,30.8)--(-4.0,34.8)--cycle;
\filldraw (4.0,30.8)--(2.0,30.2)--(2.0,27.2)--cycle;
\filldraw (4.0,30.8)--(2.0,27.2)--(4.0,29.8)--cycle;
\filldraw (-4.0,32.8)--(-6.0,31.2)--(2.0,27.2)--cycle;
\filldraw (-4.0,32.8)--(2.0,27.2)--(2.0,30.2)--cycle;
\filldraw (-4.0,32.8)--(2.0,30.2)--(-4.0,33.2)--cycle;
\filldraw (12.0,16.8)--(14.0,20.2)--(8.0,24.2)--cycle;
\filldraw (12.0,16.8)--(8.0,24.2)--(6.0,20.2)--cycle;
\filldraw (-14.0,2.8)--(-8.0,-13.8)--(6.0,-20.0)--cycle;
\filldraw (-14.0,2.8)--(6.0,-20.0)--(22.0,-20.0)--cycle;
\filldraw (-14.0,2.8)--(22.0,-20.0)--(26.0,-20.0)--cycle;
\filldraw (14.0,-15.8)--(14.0,-14.2)--(-14.0,2.8)--cycle;
\filldraw (14.0,-15.8)--(-14.0,2.8)--(26.0,-20.0)--cycle;
\filldraw (14.0,63.2)--(16.0,68.8)--(12.0,69.2)--cycle;
\filldraw (14.0,63.2)--(12.0,69.2)--(10.0,64.2)--cycle;
\filldraw (90.0,-2.2)--(90.0,2.2)--(86.0,1.8)--cycle;
\filldraw (90.0,-6.8)--(90.0,-2.2)--(86.0,1.8)--cycle;
\filldraw (90.0,-11.2)--(90.0,-6.8)--(86.0,1.8)--cycle;
\filldraw (88.0,-11.8)--(90.0,-11.2)--(86.0,1.8)--cycle;
\filldraw (72.0,10.8)--(88.0,-11.8)--(86.0,1.8)--cycle;
\filldraw (72.0,10.8)--(86.0,1.8)--(86.0,12.2)--cycle;
\filldraw (72.0,10.8)--(74.0,-7.2)--(88.0,-15.2)--cycle;
\filldraw (72.0,10.8)--(88.0,-15.2)--(88.0,-11.8)--cycle;
\filldraw (12.0,56.2)--(12.0,58.2)--(10.0,58.8)--cycle;
\filldraw (12.0,56.2)--(10.0,58.8)--(10.0,56.8)--cycle;
\filldraw (36.0,13.2)--(38.0,10.8)--(38.0,13.8)--cycle;
\filldraw (36.0,10.2)--(36.0,-0.8)--(38.0,10.8)--cycle;
\filldraw (38.0,10.8)--(36.0,-0.8)--(38.0,13.8)--cycle;
\filldraw (36.0,-0.8)--(40.0,11.8)--(38.0,13.8)--cycle;
\filldraw (38.0,13.8)--(40.0,11.8)--(38.0,22.2)--cycle;
\filldraw (40.0,11.8)--(50.0,6.8)--(38.0,22.2)--cycle;
\filldraw (50.0,6.8)--(46.0,39.8)--(38.0,22.2)--cycle;
\filldraw (38.0,22.2)--(46.0,39.8)--(36.0,21.8)--cycle;
\filldraw (36.0,21.8)--(46.0,39.8)--(36.0,24.8)--cycle;
\filldraw (36.0,24.8)--(46.0,39.8)--(34.0,24.2)--cycle;
\filldraw (46.0,39.8)--(44.0,39.2)--(34.0,24.2)--cycle;
\filldraw (34.0,24.2)--(44.0,39.2)--(32.0,41.8)--cycle;
\filldraw (32.0,41.8)--(44.0,39.2)--(36.0,42.2)--cycle;
\filldraw (36.0,42.2)--(44.0,39.2)--(36.0,43.2)--cycle;
\filldraw (36.0,43.2)--(44.0,39.2)--(44.0,41.8)--cycle;
\filldraw (38.0,-4.8)--(40.0,-5.2)--(38.0,-0.8)--cycle;
\filldraw (40.0,-5.2)--(46.0,-4.8)--(38.0,-0.8)--cycle;
\filldraw (52.0,-8.8)--(50.0,6.8)--(46.0,-4.8)--cycle;
\filldraw (46.0,-4.8)--(50.0,6.8)--(38.0,-0.8)--cycle;
\filldraw (38.0,-0.8)--(50.0,6.8)--(36.0,-0.8)--cycle;
\filldraw (36.0,-0.8)--(50.0,6.8)--(40.0,11.8)--cycle;
\filldraw (96.0,50.8)--(92.0,51.8)--(78.0,54.8)--cycle;
\filldraw (96.0,50.8)--(78.0,54.8)--(70.0,48.2)--cycle;
\filldraw (96.0,50.8)--(70.0,48.2)--(74.0,47.8)--cycle;
\filldraw (96.0,50.8)--(74.0,47.8)--(72.0,45.2)--cycle;
\filldraw (96.0,50.8)--(72.0,45.2)--(80.0,43.8)--cycle;
\filldraw (96.0,50.8)--(80.0,43.8)--(96.0,40.2)--cycle;
\filldraw (80.0,43.8)--(80.0,43.2)--(90.0,13.2)--cycle;
\filldraw (92.0,21.8)--(96.0,40.2)--(80.0,43.8)--cycle;
\filldraw (90.0,17.2)--(92.0,21.8)--(80.0,43.8)--cycle;
\filldraw (90.0,17.2)--(80.0,43.8)--(90.0,13.2)--cycle;
\filldraw (86.0,13.8)--(90.0,13.2)--(80.0,43.2)--cycle;
\filldraw (86.0,13.8)--(80.0,43.2)--(72.0,10.8)--cycle;
\filldraw (86.0,13.8)--(72.0,10.8)--(86.0,12.2)--cycle;
\filldraw (96.0,50.8)--(96.0,53.2)--(92.0,54.2)--cycle;
\filldraw (96.0,50.8)--(92.0,54.2)--(92.0,51.8)--cycle;
\end{scope}}
\begin{tikzpicture}[font=\fontsize{5.5}{6.5}\selectfont,
  rt/.style={line width=0.9pt,line cap=round,line join=round},
  rarr/.style={rt,-{Stealth[length=3.2pt,width=3.4pt]}},
  wp/.style={circle,fill=#1,inner sep=0pt,minimum size=1.7pt},
  wpb/.style={circle,fill=#1,inner sep=0pt,minimum size=1.5pt},
  rlab/.style={font=\fontsize{6}{7}\selectfont\bfseries,inner sep=1pt},
  halo/.style={fill=white,fill opacity=0.72,text opacity=1,rounded corners=0.6pt,inner sep=0.8pt},
  frame/.style={draw=plotInk!55,line width=0.4pt},
  ptitle/.style={font=\scriptsize,text=plotInk,inner sep=0pt}]
\definecolor{bldFill}{RGB}{228,232,239}
\colorlet{rOne}{plotBlue}\colorlet{rFour}{plotGreen!80!black}\colorlet{rFar}{plotRed}\colorlet{rHigh}{plotViolet}
\begin{scope}[x=0.0462cm,y=0.0462cm]
\begin{scope}
\clip (0,0) rectangle (94,83);
\sceneBuildings{bldFill,line width=0.2pt,line join=round}
\draw[rt,rOne!55,line width=0.6pt,dash pattern=on 1.6pt off 1.2pt] (72.9,24.0) -- (73.7,59.5);
\draw[rarr,rOne] (74.7,24.0) -- (75.5,59.5) -- (75.6,64.5);
\node[wp=rOne] at (74.7,24.0) {};
\node[wp=rOne] at (74.8,28.4) {};
\node[wp=rOne] at (74.9,32.9) {};
\node[wp=rOne] at (75.0,37.3) {};
\node[wp=rOne] at (75.1,41.8) {};
\node[wp=rOne] at (75.2,46.2) {};
\node[wp=rOne] at (75.3,50.6) {};
\node[wp=rOne] at (75.4,55.1) {};
\node[wp=rOne] at (75.5,59.5) {};
\draw[rarr,rFour] (16.0,68.0) -- (72.0,68.0) -- (77.0,68.0);
\node[wp=rFour] at (16.0,68.0) {};
\node[wp=rFour] at (20.0,68.0) {};
\node[wp=rFour] at (24.0,68.0) {};
\node[wp=rFour] at (28.0,68.0) {};
\node[wp=rFour] at (32.0,68.0) {};
\node[wp=rFour] at (36.0,68.0) {};
\node[wp=rFour] at (40.0,68.0) {};
\node[wp=rFour] at (44.0,68.0) {};
\node[wp=rFour] at (48.0,68.0) {};
\node[wp=rFour] at (52.0,68.0) {};
\node[wp=rFour] at (56.0,68.0) {};
\node[wp=rFour] at (60.0,68.0) {};
\node[wp=rFour] at (64.0,68.0) {};
\node[wp=rFour] at (68.0,68.0) {};
\node[wp=rFour] at (72.0,68.0) {};
\node[rlab,text=rFour,anchor=south east] at (25.0,69.2) {R4};
\node[rlab,text=rOne,anchor=west] at (76.5,32.9) {R1};
\node[rlab,text=rOne!70,anchor=east,font=\fontsize{5.5}{6.5}\selectfont] at (71.8,28.3) {R8};
\fill[plotInk] ($ (42.6,39.7) + (0,2.8pt) $) -- ++(-2.5pt,-4.6pt) -- ++(5pt,0) -- cycle;
\node[anchor=north,font=\fontsize{5.5}{6.5}\selectfont\bfseries,text=plotInk,inner sep=0pt] at ($ (42.6,39.7) + (0,-3.0pt) $) {BS};
\fill[plotInk!88] (31.5,50.7) circle (1.6pt);
\node[anchor=east,text=plotInk,inner sep=0.4pt] at ($ (31.5,50.7) + (-3.4pt,0.0pt) $) {UE1};
\filldraw[fill=white,draw=plotInk!70,line width=0.5pt] (50.1,61.0) circle (1.4pt);
\draw[rFour,line width=0.6pt] (50.1,61.0) circle (3.3pt);
\node[anchor=east,text=plotInk,inner sep=0.4pt] at ($ (50.1,61.0) + (-4.2pt,0.0pt) $) {UE2};
\filldraw[fill=white,draw=plotInk!70,line width=0.5pt] (59.9,29.0) circle (1.4pt);
\node[anchor=north,text=plotInk,inner sep=0.4pt] at ($ (59.9,29.0) + (0.0pt,-2.4pt) $) {UE3};
\filldraw[fill=white,draw=plotInk!70,line width=0.5pt] (64.2,51.6) circle (1.4pt);
\draw[rFour,line width=0.6pt] (64.2,51.6) circle (3.3pt);
\node[anchor=north,text=plotInk,inner sep=0.4pt] at ($ (64.2,51.6) + (0.0pt,-3.8pt) $) {UE4};
\fill[plotInk!88] (53.0,51.0) circle (1.6pt);
\node[anchor=north,text=plotInk,inner sep=0.4pt] at ($ (53.0,51.0) + (0.0pt,-3.0pt) $) {N1};
\fill[plotInk!88] (71.0,53.0) circle (1.6pt);
\node[anchor=south,text=plotInk,inner sep=0.4pt] at ($ (71.0,53.0) + (0.5pt,3.0pt) $) {N2};
\filldraw[fill=white,draw=plotInk!70,line width=0.5pt] (63.0,58.0) circle (1.4pt);
\draw[rFour,line width=0.6pt] (63.0,58.0) circle (3.3pt);
\node[anchor=east,text=plotInk,inner sep=0.4pt] at ($ (63.0,58.0) + (-4.2pt,0.5pt) $) {N3};
\filldraw[fill=white,draw=plotInk!70,line width=0.5pt] (60.0,65.0) circle (1.4pt);
\node[anchor=west,text=plotInk,inner sep=0.4pt] at ($ (60.0,65.0) + (2.4pt,-0.4pt) $) {N4};
\filldraw[fill=white,draw=plotInk!70,line width=0.5pt] (6.0,46.0) circle (1.4pt);
\node[anchor=south,text=plotInk,inner sep=0.4pt] at ($ (6.0,46.0) + (0.0pt,2.4pt) $) {W1};
\fill[plotInk!88] (45.0,72.0) circle (1.6pt);
\draw[rFour,line width=0.6pt] (45.0,72.0) circle (3.3pt);
\node[anchor=south,text=plotInk,inner sep=0.4pt] at ($ (45.0,72.0) + (0.0pt,4.0pt) $) {W2};
\filldraw[fill=white,draw=plotInk!70,line width=0.5pt] (84.0,68.0) circle (1.4pt);
\node[anchor=south,text=plotInk,inner sep=0.4pt] at ($ (84.0,68.0) + (0.0pt,2.4pt) $) {W3};
\fill[plotInk!88] (58.0,6.0) circle (1.6pt);
\node[anchor=west,text=plotInk,inner sep=0.4pt] at ($ (58.0,6.0) + (3.4pt,0.0pt) $) {W4};
\draw[plotInk!60,line width=0.7pt] ($ (26.0,14.0) + (-1.6pt,-1.6pt) $) -- ++(3.2pt,3.2pt) ($ (26.0,14.0) + (-1.6pt,1.6pt) $) -- ++(3.2pt,-3.2pt);
\node[anchor=south,text=plotInk,inner sep=0.4pt] at ($ (26.0,14.0) + (0.0pt,2.6pt) $) {X1};
\draw[plotInk,line width=0.7pt] (4,5) -- (24,5) (4,4) -- (4,6) (24,4) -- (24,6);
\node[anchor=south,text=plotInk,inner sep=1.2pt] at (14,5) {$20$\,m};
\end{scope}
\draw[frame] (0,0) rectangle (94,83);
\node[ptitle,anchor=south] at (47,85.5) {(a) UEs and routes near the BS};
\end{scope}
\node[inner sep=0pt,anchor=south west] at (4.563,0) {\includegraphics[width=4.250cm,height=3.8346cm]{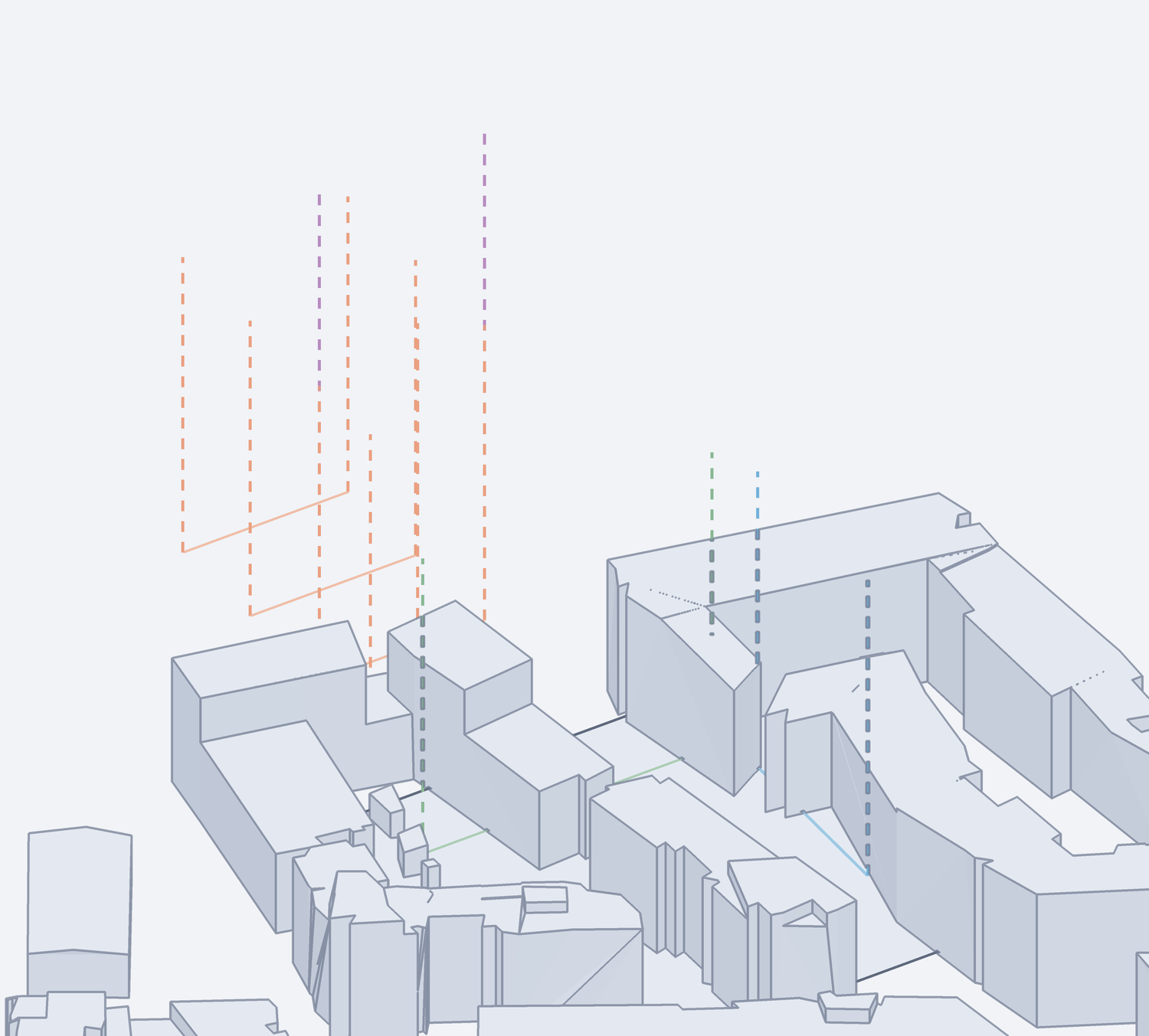}};
\begin{scope}
\clip (4.563,0) rectangle (8.813,3.8346);
\draw[rarr,rOne] (7.774,1.685) -- (7.297,2.158);
\node[wpb=rOne] at (7.774,1.685) {};
\node[wpb=rOne] at (7.723,1.736) {};
\node[wpb=rOne] at (7.672,1.786) {};
\node[wpb=rOne] at (7.621,1.837) {};
\node[wpb=rOne] at (7.570,1.887) {};
\node[wpb=rOne] at (7.519,1.938) {};
\node[wpb=rOne] at (7.468,1.988) {};
\node[wpb=rOne] at (7.417,2.039) {};
\node[wpb=rOne] at (7.366,2.089) {};
\draw[rarr,rFour] (6.127,1.767) -- (7.312,2.202);
\node[wpb=rFour] at (6.127,1.767) {};
\node[wpb=rFour] at (6.204,1.795) {};
\node[wpb=rFour] at (6.280,1.823) {};
\node[wpb=rFour] at (6.357,1.851) {};
\node[wpb=rFour] at (6.433,1.880) {};
\node[wpb=rFour] at (6.509,1.908) {};
\node[wpb=rFour] at (6.586,1.936) {};
\node[wpb=rFour] at (6.662,1.964) {};
\node[wpb=rFour] at (6.739,1.992) {};
\node[wpb=rFour] at (6.815,2.020) {};
\node[wpb=rFour] at (6.892,2.048) {};
\node[wpb=rFour] at (6.968,2.076) {};
\node[wpb=rFour] at (7.045,2.104) {};
\node[wpb=rFour] at (7.121,2.132) {};
\node[wpb=rFour] at (7.197,2.160) {};
\draw[rarr,rFar] (5.744,2.407) -- (6.470,2.674);
\node[wpb=rFar] at (5.744,2.407) {};
\node[wpb=rFar] at (5.821,2.436) {};
\node[wpb=rFar] at (5.897,2.464) {};
\node[wpb=rFar] at (5.974,2.492) {};
\node[wpb=rFar] at (6.050,2.520) {};
\node[wpb=rFar] at (6.126,2.548) {};
\node[wpb=rFar] at (6.203,2.576) {};
\node[wpb=rFar] at (6.279,2.604) {};
\node[wpb=rFar] at (6.356,2.632) {};
\draw[rarr,rFar] (5.489,2.648) -- (6.215,2.915);
\node[wpb=rFar] at (5.489,2.648) {};
\node[wpb=rFar] at (5.565,2.676) {};
\node[wpb=rFar] at (5.642,2.704) {};
\node[wpb=rFar] at (5.718,2.732) {};
\node[wpb=rFar] at (5.794,2.760) {};
\node[wpb=rFar] at (5.871,2.788) {};
\node[wpb=rFar] at (5.947,2.816) {};
\node[wpb=rFar] at (6.024,2.844) {};
\node[wpb=rFar] at (6.100,2.872) {};
\draw[rarr,rFar] (5.239,2.883) -- (5.965,3.149);
\node[wpb=rFar] at (5.239,2.883) {};
\node[wpb=rFar] at (5.315,2.911) {};
\node[wpb=rFar] at (5.392,2.939) {};
\node[wpb=rFar] at (5.468,2.967) {};
\node[wpb=rFar] at (5.545,2.995) {};
\node[wpb=rFar] at (5.621,3.023) {};
\node[wpb=rFar] at (5.698,3.051) {};
\node[wpb=rFar] at (5.774,3.079) {};
\node[wpb=rFar] at (5.851,3.107) {};
\draw[rarr,rFar] (5.933,2.227) -- (6.141,2.715);
\node[wpb=rFar] at (5.933,2.227) {};
\node[wpb=rFar] at (5.955,2.278) {};
\node[wpb=rFar] at (5.977,2.330) {};
\node[wpb=rFar] at (5.999,2.381) {};
\node[wpb=rFar] at (6.021,2.432) {};
\node[wpb=rFar] at (6.042,2.484) {};
\node[wpb=rFar] at (6.064,2.535) {};
\node[wpb=rFar] at (6.086,2.587) {};
\node[wpb=rFar] at (6.108,2.638) {};
\draw[rarr,rHigh] (5.744,3.137) -- (6.470,3.403);
\node[wpb=rHigh] at (5.744,3.137) {};
\node[wpb=rHigh] at (5.821,3.165) {};
\node[wpb=rHigh] at (5.897,3.193) {};
\node[wpb=rHigh] at (5.974,3.221) {};
\node[wpb=rHigh] at (6.050,3.249) {};
\node[wpb=rHigh] at (6.126,3.277) {};
\node[wpb=rHigh] at (6.203,3.305) {};
\node[wpb=rHigh] at (6.279,3.333) {};
\node[wpb=rHigh] at (6.356,3.361) {};
\fill[plotInk] ($ (6.973,1.035) + (0,2.4pt) $) -- ++(-2.2pt,-4.0pt) -- ++(4.4pt,0) -- cycle;
\node[halo,anchor=west,font=\fontsize{5.5}{6.5}\selectfont\bfseries,text=plotInk] at ($ (6.973,1.035) + (2.6pt,0.2pt) $) {BS};
\node[rlab,halo,text=rFour,anchor=east] at ($ (6.127,1.767) + (-2.5pt,0) $) {R4};
\node[rlab,halo,text=rOne,anchor=west] at ($ (7.774,1.685) + (3pt,-1pt) $) {R1, R8};
\node[rlab,text=rFar,anchor=west] at ($ (6.356,2.632) + (5.5pt,1.4pt) $) {85\,m};
\node[rlab,text=rFar,anchor=west] at ($ (6.100,2.872) + (5.5pt,1.4pt) $) {105\,m};
\node[rlab,text=rFar,anchor=west] at ($ (5.851,3.107) + (5.5pt,1.4pt) $) {125\,m};
\node[rlab,text=rHigh,anchor=west] at ($ (6.356,3.361) + (5.5pt,1.4pt) $) {108\,m};
\node[rlab,text=rFar,anchor=east] at ($ (5.933,2.227) + (-2.5pt,-1pt) $) {72 to 91\,m};
\draw[plotInk!70,line width=0.45pt,decorate,decoration={brace,amplitude=2.6pt}] (7.10,3.56) -- (7.10,2.34);
\node[anchor=west,align=left,text=plotInk,font=\fontsize{6}{7}\selectfont\bfseries,inner sep=1pt] at (7.20,2.95) {five far\\routes};
\draw[plotInk!80,line width=0.45pt,dash pattern=on 1.8pt off 1.2pt,line join=round] (6.634,-0.203) -- (8.430,0.457) -- (7.439,1.389) -- (5.642,0.730) -- cycle;
\node[halo,anchor=south east,font=\fontsize{5.5}{6.5}\selectfont\itshape,text=plotInk] at ($ (5.642,0.730) + (-1.0pt,1.5pt) $) {area of (a)};
\draw[plotInk,line width=0.5pt,-{Stealth[length=2.6pt,width=2.6pt]}] (4.833,3.249) -- ++(-0.263,0.247);
\node[anchor=west,text=plotInk,inner sep=1.5pt] at (4.833,3.339) {N};
\end{scope}
\draw[frame] (4.563,0) rectangle (8.813,3.8346);
\node[ptitle,anchor=south] at (6.688,3.9501) {(b) all routes and their BS range};
\node[anchor=north,inner sep=0pt,align=center,font=\fontsize{6}{7.6}\selectfont,text=plotInk] at (2.17cm,-0.10cm) {%
  \tikz[baseline=-0.6ex]\fill[plotInk!88] (0,0) circle (1.6pt);\,UE, strong echo\enspace
  \tikz[baseline=-0.6ex]\filldraw[fill=white,draw=plotInk!70,line width=0.5pt] (0,0) circle (1.4pt);\,UE, weak echo\enspace
  \tikz[baseline=-0.6ex]\draw[plotInk!60,line width=0.7pt] (-1.6pt,-1.6pt) -- (1.6pt,1.6pt) (-1.6pt,1.6pt) -- (1.6pt,-1.6pt);\,UE, no path\\
  \tikz[baseline=-0.6ex]\draw[rFour,line width=0.6pt] (0,0) circle (3.0pt);\,UE used on R4\quad
  \tikz[baseline=-0.6ex]\node[wp=plotInk!70] at (0,0) {};\,waypoint, one CPI};
\node[anchor=north,inner sep=0pt,align=center,font=\fontsize{6}{7.6}\selectfont,text=plotInk] at (6.688cm,-0.10cm) {%
  \tikz[baseline=-0.6ex]\draw[rt,rOne] (0,0) -- (0.2,0);\,\tikz[baseline=-0.6ex]\draw[rt,rFour] (0,0) -- (0.2,0);\,R1, R8, R4, $44$ to $53$\,m from the BS\\
  \tikz[baseline=-0.6ex]\draw[rt,rFar] (0,0) -- (0.2,0);\,far, $72$ to $125$\,m\quad
  \tikz[baseline=-0.6ex]\draw[rt,rHigh] (0,0) -- (0.2,0);\,far, at $100$\,m altitude};
\end{tikzpicture}%

\caption{UEs and routes of the Wireless InSite digital twin. (a) UEs and routes near the BS. (b) All routes, the far ones labeled with their BS range.}
\label{fig:wi_geo}
\vspace{-2mm}
\end{figure}
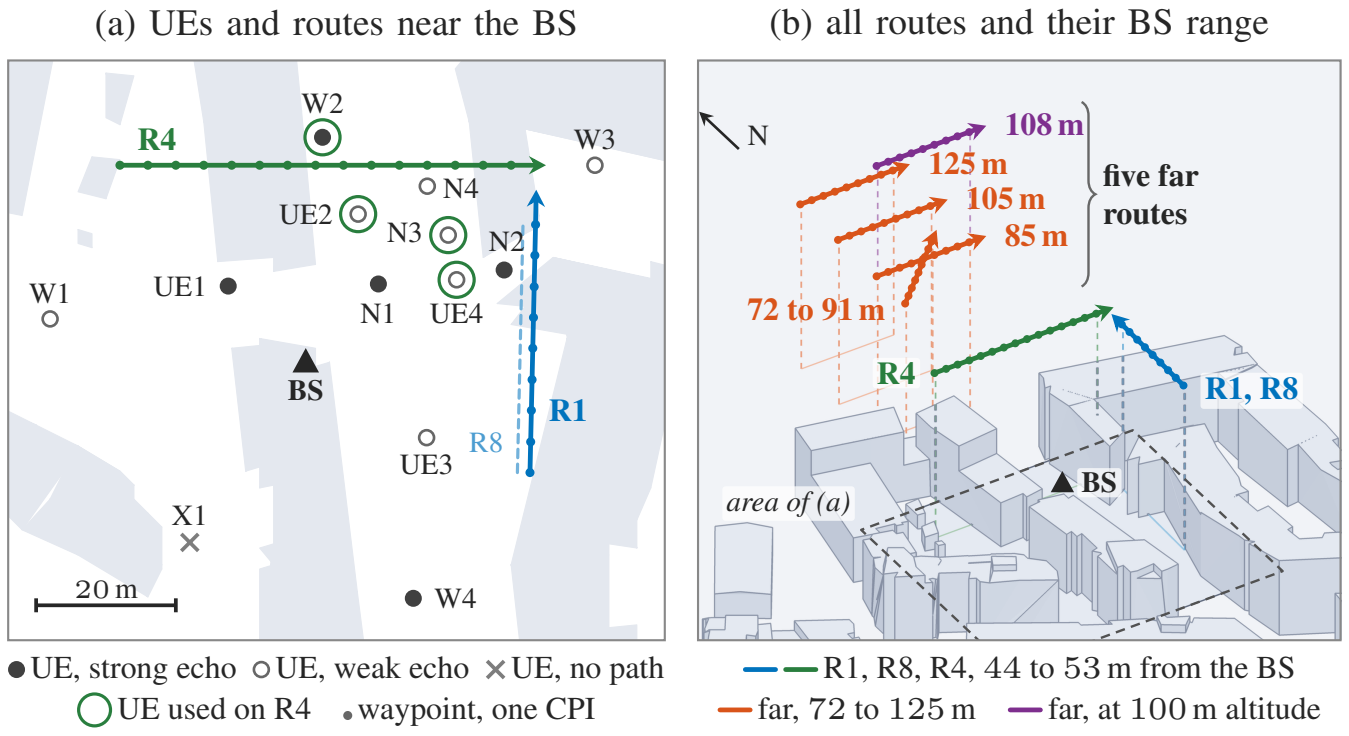

In the digital twin, four ground UEs transmit at $23$\,dBm to a BS $27$\,m above the ground, and the target flies at about $60$\,m altitude and $8$\,m/s with one $0.5$\,s CPI at each waypoint. In Fig.~\ref{fig:wi_geo}, R1 lies within the field of view of the original array, R4 passes about $28$\,m north of the BS with the array rotated by $90^\circ$ to face it, and R8 samples R1 more densely. R1, R4, and R8 contain $9$, $15$, and $18$ CPIs. Five far routes north of R4 lie $72$ to $125$\,m from the BS, farther than R1, R4, and R8. They use the array of R4 and contain $9$ CPIs each, and one flies at $100$\,m altitude. A strong echo means a target echo within $15$\,dB of the strongest UE. R1 and R8 use the four UEs of the original layout. On R4 we chose the four UEs with the strongest target echo. A BS does not know them in advance, so we also report a subset the BS can choose, the four UEs nearest to it with a direct path. The far routes also use this subset. R1, R4, and R8 pass $44$ to $53$\,m from the BS. Since R8 resamples R1, the $42$ CPIs are not independent.
For each UE and waypoint, Wireless InSite provides the power, phase, delay, arrival direction, and interaction points of every path. We retain the scene geometry and relative path gains and scale the target power with Eq.~\eqref{eq:bistatic_friis}. Each waypoint is static, so at every occasion of a CPI we move the scattering point of each target path with the true velocity. This updates the path delay, phase, and BS arrival direction, and the micro motion modulates its gain. Environment paths keep their geometry and receive the Doppler of the UE motion. No angular rate from the trajectory enters the receiver. With a rooftop BS and the UAV above it, we assume a direct UAV-BS path, as the ray tracer does for the target paths.
True positions only build the channel and compute errors, and path labels only for Fig.~\ref{fig:velocity_results}(a).

The statistical channel places the BS at $[0,0,25]^T$\,m and four UEs at $1.5$\,m height about $100$\,m away, one in each quadrant. The target starts at $[40,0,60]^T$\,m and moves at $[0,8,0]^T$\,m/s. A second set of trials draws a random start position, $50$ to $90$\,m from the BS, and a random heading in every trial. Static clutter consists of $30$ urban scatterers and $4$ reflections from high buildings, and dynamic clutter consists of $3$ ground vehicles at $5$ to $14$\,m/s. The UEs walk at up to $1$\,m/s, which is the only speed the estimator knows. The constants of Table~\ref{S-tab:receiver_constants}{} were set on $100$ calibration trials of this scene, with clutter seeds $40$ to $49$ and the transverse trajectory. In the digital twin $D_{\min}$ was set on $126$ calibration CPIs without a target. These lie on the test routes but use separate random draws. Every configuration has its own $D_{\min}$, listed in Table~\ref{S-tab:dmin}. All results use new clutter, offset, and trajectory seeds. R1, R4, and R8 were used during development and keep the other constants, while the far routes were added after the receiver was frozen.

\subsection{Compared Methods}\label{sec:baselines}
\begin{figure*}[!tb]
\centering
\begin{tikzpicture}[font=\footnotesize]
\begin{groupplot}[group style={group size=3 by 1,horizontal sep=1.3cm},
  panel axis,scale only axis=true,width=0.225\textwidth,height=2.5cm,
  clip mode=individual,axis on top=false,
  title style={font=\scriptsize}]
\nextgroupplot[xlabel={detection threshold at each UE [dB]},ylabel={correct [\%]},
  xmin=-3,xmax=9,ymin=0,ymax=100,enlargelimits=false,
  xtick={-3,0,3,6,9},xticklabels={no gate,0,3,6,9},
  ytick={0,25,50,75,100},
  title={(a) fuse first vs.\ detect first}]
  \addplot[draw=none,fill=plotBlue!15,forget plot] coordinates {(-3,90.2) (9,90.2) (9,98.4) (-3,98.4)} \closedcycle;
  \addplot[plotBlue,line width=1.5pt,forget plot] coordinates {(-3,96) (9,96)};
  \node[font=\scriptsize,text=plotBlue,anchor=north west,inner sep=1pt,fill=white,fill opacity=0.8,text opacity=1] at (axis cs:-2.8,88) {FUSE: 96\%};
  \addplot[plotOrange,line width=1.1pt,mark=square*,mark size=1.6pt,
    mark options={solid,fill=plotOrange,draw=plotOrange},forget plot,
    error bars/.cd,y dir=both,y explicit,error bar style={plotOrange!70,line width=0.5pt},error mark options={plotOrange!70,rotate=90,mark size=1.2pt}]
    table[x=thr,y=corr,y error plus=eplus,y error minus=eminus]{figure/dtf_sweep.dat};
  \node[font=\scriptsize,text=plotOrange,anchor=south,inner sep=1pt] at (axis cs:4.2,2) {detect-then-fuse};
  \node[font=\scriptsize,anchor=north west,align=left,inner sep=1pt,fill=white,fill opacity=0.8,text opacity=1] at (axis cs:-2.8,75) {\textcolor{black!60}{CFAR+clustering~\cite{tnse2026}: 75\%}\\\textcolor{plotCyan}{neural EKF~\cite{he2026uplink}: 0\%}};
\nextgroupplot[xlabel={3D position error [m]},ylabel={CDF},
  xmin=0,xmax=90,xtick={0,30,60,90},ymin=0,ymax=1,ytick={0,0.5,1},title={(b) localization},
  legend style={at={(0.99,0.03)},anchor=south east,fill opacity=0.75,draw opacity=1,text opacity=1,font=\tiny,
    row sep=-3.5pt,inner sep=1.2pt,legend image post style={xscale=0.5,mark size=1.2pt}}]
  \addplot[proposed line] table[x=x,y=y]{figure/cdf_pos_wi_fuse_m13.dat};
  \addlegendentry{FUSE, $-13$\,dBsm}
  \addplot[plotBlue,line width=0.9pt,dash pattern=on 3pt off 2pt] table[x=x,y=y]{figure/cdf_pos_wi_fuse_0.dat};
  \addlegendentry{FUSE, $0$\,dBsm}
  \addplot[secondary line] table[x=x,y=y]{figure/cdf_pos_wi_hybrid_m13.dat};
  \addlegendentry{AoA + TDOA}
  \addplot[baseline line,clip marker paths=true] table[x=x,y=y]{figure/cdf_pos_wi_tdoa_m13_mid.dat};
  \addlegendentry{TDOA}
  \addplot[black!55,line width=1.1pt,dash pattern=on 4pt off 1.5pt on 1pt off 1.5pt,mark=pentagon*,mark size=2.0pt,mark options={solid,fill=white,draw=black!55},clip marker paths=true,mark repeat=4] table[x=x,y=y]{figure/cdf_pos_wi_liang_m13.dat};
  \addlegendentry{CFAR+clustering~\cite{tnse2026}}
  \addplot[plotCyan,line width=1.1pt,dash pattern=on 1pt off 1.2pt,mark=triangle*,mark size=2.0pt,mark options={solid,fill=plotCyan,draw=plotCyan},clip marker paths=true,mark repeat=4] table[x=x,y=y]{figure/cdf_pos_wi_he_pap_m13.dat};
  \addlegendentry{neural EKF~\cite{he2026uplink}}
  \draw[reference line] (axis cs:10,0)--(axis cs:10,1);
\nextgroupplot[xmode=log,log basis x=10,unbounded coords=discard,
  xlabel={velocity error [m/s]},ylabel={CDF},
  enlargelimits=false,
  xmin=0.2,xmax=3000,ymin=0,ymax=1,xtick={1,10,100,1000},
  xticklabels={1,10,100,1000},ytick={0,0.5,1},title={(c) velocity},
  legend style={at={(0.99,0.03)},anchor=south east,fill opacity=0.75,draw opacity=1,text opacity=1,font=\tiny,
    row sep=-3.5pt,inner sep=1.2pt,legend image post style={xscale=0.5,mark size=1.2pt}}]
  \addplot[proposed line,mark repeat=6] table[x=x,y=y]{figure/cdf_vel_wi_arv_m13_24cpi.dat};
  \addlegendentry{ARV, $-13$\,dBsm}
  \addplot[plotBlue,line width=0.9pt,dash pattern=on 3pt off 2pt] table[x=x,y=y]{figure/cdf_vel_wi_arv_0_24cpi.dat};
  \addlegendentry{ARV, $0$\,dBsm}
  \addplot[plotOrange,line width=1.2pt,dash pattern=on 2pt off 2pt,mark=diamond*,
    mark size=2.2pt,mark options={solid,fill=plotOrange,draw=plotOrange},
    mark repeat=6] table[x=x,y=y]{figure/cdf_vel_wi_musicekf_m13_24cpi.dat};
  \addlegendentry{MUSIC+EKF}
  \addplot[baseline line,mark repeat=6] table[x=x,y=y]{figure/cdf_vel_wi_dopsearch_m13_24cpi.dat};
  \addlegendentry{Doppler wrap search}
  \addplot[black!55,line width=1.1pt,dash pattern=on 4pt off 1.5pt on 1pt off 1.5pt,mark=pentagon*,mark size=2.0pt,mark options={solid,fill=white,draw=black!55},mark repeat=6] table[x=x,y=y]{figure/cdf_vel_wi_yan_m13_24cpi.dat};
  \addlegendentry{LS+CS~\cite{yan2026asynchronous}}
  \addplot[plotCyan,line width=1.1pt,dash pattern=on 1pt off 1.2pt,mark=triangle*,mark size=2.0pt,mark options={solid,fill=plotCyan,draw=plotCyan},mark repeat=6] table[x=x,y=y]{figure/cdf_vel_wi_he_m13_24cpi.dat};
  \addlegendentry{neural EKF~\cite{he2026uplink}}
\end{groupplot}
\end{tikzpicture}
\caption{Detection and estimation results. (a) Correct trials in the statistical channel. (b) Position error and (c) velocity error in the digital twin.}
\label{fig:core_results}
\end{figure*}
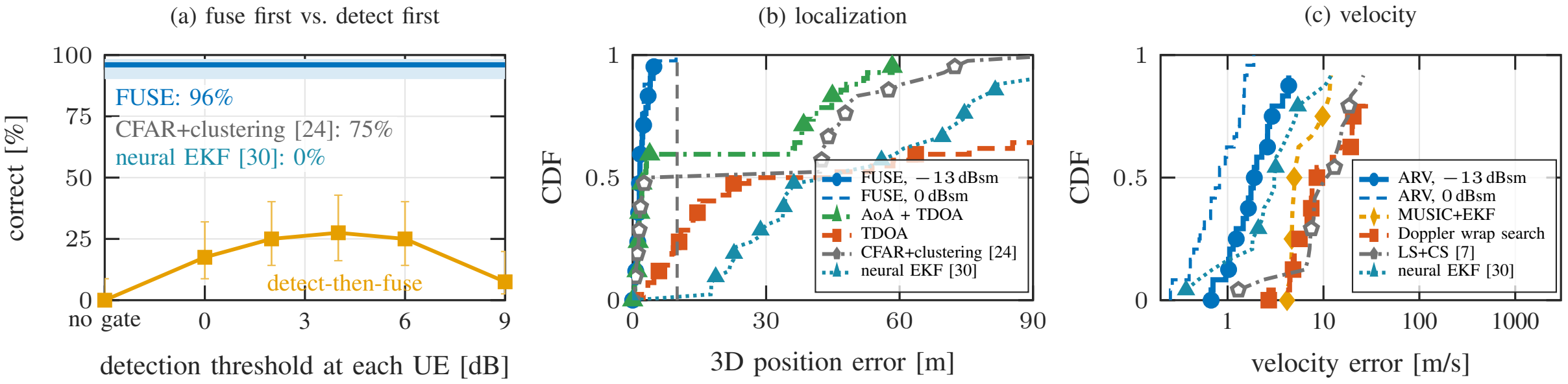

\begin{table}[!t]
\centering
\caption{Compared Methods and Their Changes for Our Data}
\label{tab:baselines}
\scriptsize
\setlength{\tabcolsep}{2.5pt}
\renewcommand{\arraystretch}{1.05}
\begin{tabular}{@{}>{\raggedright\arraybackslash}p{0.30\columnwidth}>{\raggedright\arraybackslash}p{0.66\columnwidth}@{}}
\toprule
Method & Change on our data \\
\midrule
\multicolumn{2}{@{}l}{\textit{Synchronization, Table~\ref{tab:sync_cmp}}}\\
TVOE~\cite{wang2025clock} & each SRS occasion as one frame, best of two EKF noise levels (+) \\
Anchor points~\cite{hu2025anchor} & true scatterer positions as anchors%
, LOS suppressed before searching the anchor echoes (+) \\
\addlinespace[1.5pt]
\multicolumn{2}{@{}l}{\textit{Detection and localization, Fig.~\ref{fig:core_results}(a),(b)}}\\
Detect-then-fuse & FUSE after fusion, threshold swept \\
CFAR+clustering~\cite{tnse2026} & UE links as stations, synchronized input and FUSE search window (+) \\
TDOA, AoA+TDOA~\cite{kang2023} & FUSE delays and BS angle as input \\
\addlinespace[1.5pt]
\multicolumn{2}{@{}l}{\textit{Velocity and tracking, Figs.~\ref{fig:core_results}(c), \ref{fig:velocity_results}, \ref{fig:trackcmp}}}\\
Doppler wrap search%
~\cite{yang2019} & Doppler wraps searched \\
MUSIC+EKF~\cite{zhao2025} & FUSE positions as input%
, ideal Doppler of the strongest target path with noise at $20$\,dB (+) \\
LS+CS~\cite{yan2026asynchronous} & synchronized input, wrap search added (+) \\
Neural EKF~\cite{he2026uplink} & own front end on our synchronized input (+), tracker fed with FUSE measurements (+) \\
\bottomrule
\multicolumn{2}{@{}l}{(+) favors the compared method, ($-$) is unfavorable to it.}
\end{tabular}
\vspace{-2mm}
\end{table}

Table~\ref{tab:baselines} lists recent methods and classical benchmarks for each task of FUSE. None was designed for the channel estimates exported by an uplink receiver, and none models the residuals of Section~\ref{sec:impairments}. We therefore give each method the output of the preceding FUSE stages and replace only the stage it addresses. For the neural extended Kalman filter (EKF) of~\cite{he2026uplink}, the closest to our setting, we evaluate both its front end and its tracker.
\vspace*{-4mm}
\subsection{Synchronization Performance}\label{sec:sync_results}

Every later stage relies on coherent slow time. Without correction, the timing offset between occasions reaches $12.9$\,ns, about $3.9$\,m of bistatic range, and the phase is nearly uniform, so the samples cannot add coherently. The LOS reference lowers the median timing residual to $0.002$\,ns at the projected LOS SNR of $49$\,dB in our scenarios, and to $0.004$\,ns at the lowest SNR we simulate.
\begin{table}[!t]
\centering
\caption{Median Synchronization Error Over $160$ UE Links of $40$ Trials}
\label{tab:sync_cmp}
\footnotesize
\setlength{\tabcolsep}{1.5pt}
\begin{tabular}{@{}lccc@{}}
\toprule
 & Ours & TVOE~\cite{wang2025clock} & Anchor points~\cite{hu2025anchor} \\
\midrule
timing error [ns] & $0.002$ & $8.0$ & $0.007$ \\
phase error [deg] & $0.17$ & $100$ & $0.023$ \\
LOS delay offset $|b_{k,\tau}|$ [ns] & $1.3$ & $7.9$ & $13$ \\
LOS Doppler offset $|b_{k,\nu}|$ [Hz] & $0.002$ & $0.66$ & $0.0001$ \\
\bottomrule
\end{tabular}
\vspace{-2mm}
\end{table}
Table~\ref{tab:sync_cmp} compares the LOS reference with two recent schemes on the statistical channel with clutter. TVOE tracks the offsets as a random walk, but the residuals here change independently between occasions and in-beam paths bias its LOS delay, so its timing error stays far above ours. The anchor point scheme, given the true anchor positions, matches our timing with a lower phase error%
, but it corrects only the clock offsets of one UE and leaves a delay offset about ten times ours%
. Section~\ref{sec:sync_step4} removes this offset before fusion. Without a direct path, the strongest reflection becomes the reference. The stress case keeps $39$ of $40$ trials within $10$\,m.

\begin{figure}[!tb]
\centering
\begin{tikzpicture}[font=\footnotesize]
\begin{groupplot}[group style={group size=2 by 1,horizontal sep=1.05cm},
  panel axis,width=0.53\columnwidth,height=3.75cm]
\nextgroupplot[ybar,bar width=1.6pt,xmin=-128,xmax=128,ymin=0,ymax=185,
  xtick={-100,0,100},ytick={0,50,100,150},
  xlabel={path Doppler offset [Hz]},ylabel={resolved target paths},
  title={(a) target-path Doppler}]
  \addplot[draw=plotBlue!70,fill=plotBlue!28,line width=0.3pt]
    table[x=x,y=c]{figure/simtwin_doppler.dat};
  \draw[plotRed,line width=1.2pt,dash pattern=on 3pt off 2pt]
    (axis cs:0,0)--(axis cs:0,185);
  \node[anchor=north west,font=\scriptsize,text=plotRed,align=left,inner sep=1pt]
    at (axis cs:24,174) {single\\scatterer};
\nextgroupplot[x dir=reverse,xmin=15,xmax=30,ymin=0,ymax=3,clip=false,
  xtick={15,20,25,30},ytick={0,1,2,3},
  xlabel={LOS SNR [dB]},ylabel={median velocity error [m/s]},
  title={(b) velocity accuracy},
  legend style={at={(0.03,0.97)},anchor=north west,font=\tiny,
    row sep=-2pt,inner sep=1pt,legend image post style={xscale=0.5}}]
  \addplot[proposed mark] table[x=snr,y=arv_med]{figure/velsnr_stat_final.dat};
  \addlegendentry{ARV}
  \addplot[baseline mark] table[x=snr,y=dop_med]{figure/velsnr_stat_final.dat};
  \addlegendentry{Doppler wrap search}
\end{groupplot}
\end{tikzpicture}
\caption{(a) Target path Doppler spread on R1 in the digital twin. (b) Velocity error versus LOS SNR in the statistical channel.}
\label{fig:velocity_results}
\vspace{-2mm}
\end{figure}
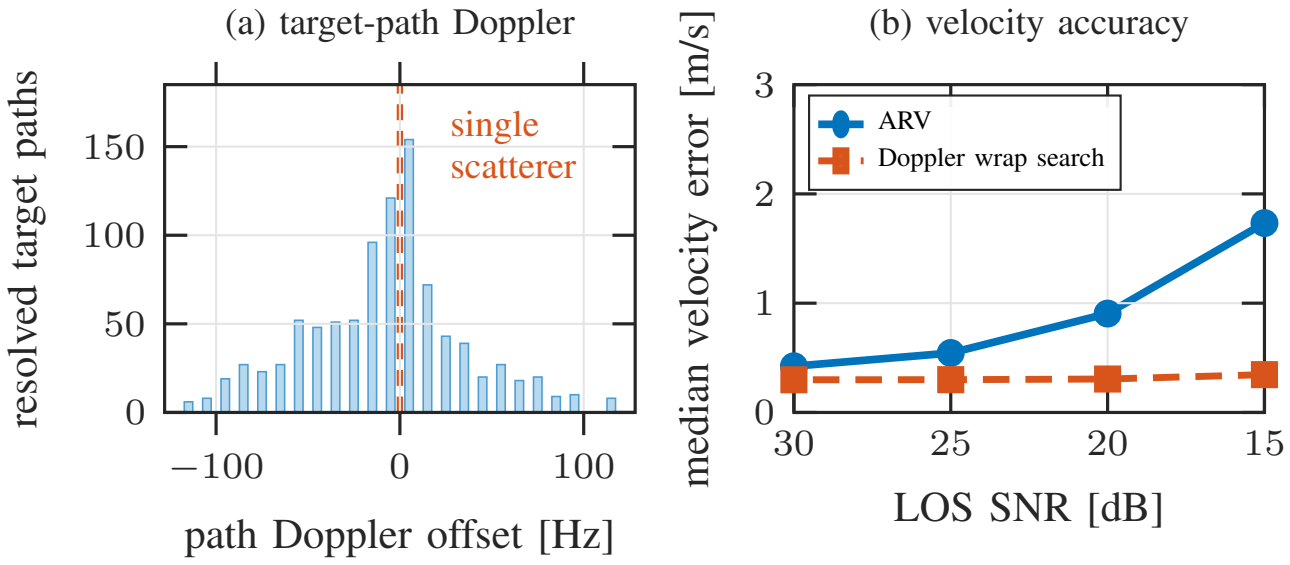
\vspace*{-4mm}
\subsection{Detection and Localization Performance}
\label{sec:wi}

In the statistical channel, the target echo lies $57$ to $62$\,dB below the LOS, and a detector on a single UE cannot separate it from clutter, yet FUSE localizes $98$ of $100$ trials within $10$\,m and declares once in $100$ target-free scenes. The $10$\,m and $5$\,m/s limits follow the UAV detection category of 3GPP~\cite{ts22137}. For random headings, $78$ of $100$ trials are within $10$\,m, and at $125$\,m from the BS only $8$ of $40$, near the detection limit. In both cases many scores lie just below $D_{\min}$.
Fig.~\ref{fig:core_results}(a) isolates the gain of the processing order with all later stages fixed. A trial is correct when it meets both limits. The two baselines give positions only, so they need only the position limit. FUSE is correct in $96\%$ of the $100$ trials, and the detect-then-fuse receiver in at most $27.5\%$ of the first $40$ at any threshold, because a low threshold admits clutter and a high one removes the weak target before other UEs can support it. The shaded band and the error bars show $95\%$ confidence intervals, and the two do not overlap. Without a threshold on each UE, the many peaks of all UEs form clusters that all fail the declaration checks, so nothing is declared. The CFAR clustering framework of~\cite{tnse2026} is within $10$\,m in $30$ of the first $40$ trials, because clutter peaks also pass CFAR and the strongest cluster often falls on a ghost. The front end of the neural EKF of~\cite{he2026uplink} takes the strongest angle and peak of each link without a detection test. It localizes no trial within $10$\,m with its own clutter notch and $1$ of $40$ with ours, because the strongest remaining peak of a link is rarely the target. All three methods decide on each link before fusion and discard the soft evidence with which FUSE ranks the target first.

Fig.~\ref{fig:core_results}(b) shows that the gain holds in the digital twin. FUSE declares $40$ of the $42$ CPIs at $-13$\,dBsm, all within $10$\,m with a median error of $1.6$\,m, and all $42$ at $0$\,dBsm. Without a target, FUSE declares in $2$ of $66$ CPIs. The subset of UEs that the BS can choose gives a similar result. On the far routes, range removes declarations but not accuracy, because the echo power sets the limit. Appendix~\ref{S-sec:supp_final} gives these results. Range only time difference of arrival (TDOA), which intersects the delay ellipsoids without the BS angle, fails because ground UEs barely constrain the height. The AoA plus TDOA solver of~\cite{kang2023} uses the same delays and angle, but a reflected delay enters its solution directly and causes a long error tail. The gain of FUSE thus lies in rejecting outliers. A delay or angle enters only through the fused map, where a value no other UE supports counts little.
\vspace*{-4mm}
\subsection{Velocity Performance in Urban Multipath}
\label{sec:wi_vel}

Reflections that barely change the delay can change the Doppler a lot. On R1, the target paths spread over about $\pm100$\,Hz around the direct path Doppler (Fig.~\ref{fig:velocity_results}(a)), which multistatic Doppler inversion%
~\cite{yang2019} cannot represent.

Fig.~\ref{fig:core_results}(c) shows the velocity error on R1 and R4. ARV keeps every declared CPI within $5$\,m/s, with a median of $1.8$\,m/s, while the Doppler based estimators reach about $5$\,m/s or more, since they invert the biased path Doppler. The learned tracker of~\cite{he2026uplink}, trained on our data with a split by route, does well on R1 but not on R4, so what it learns on one route does not carry over to another. ARV uses the angle by design, from one CPI and without training.

Fig.~\ref{fig:velocity_results}(b) uses the transverse trajectory of the statistical channel. The ARV error follows the angle accuracy and falls with SNR. The Doppler search is more accurate here, since the direct target path dominates and the flight is transverse. For random headings the order reverses, $3.5$\,m/s for ARV against $8.1$\,m/s for the Doppler search.

The transverse part of ARV comes from the angular rate, with a median error of $1.4$\,m/s in the digital twin and $1.3$\,m/s for random headings. The radial part comes from the accepted Doppler measurements or the horizontal flight prior, with $0.4$\,m/s in the digital twin but $3.0$\,m/s for random headings, where large radial speeds cause wrong wraps. The transverse part thus holds for any heading, the radial part only for transverse flight. On the far routes the ARV error grows with range, because a given angular rate error gives a larger velocity error, each angle is noisier, and the angular rate itself is smaller.

\vspace*{-4mm}
\subsection{Tracking Performance} \label{sec:tracking_results}
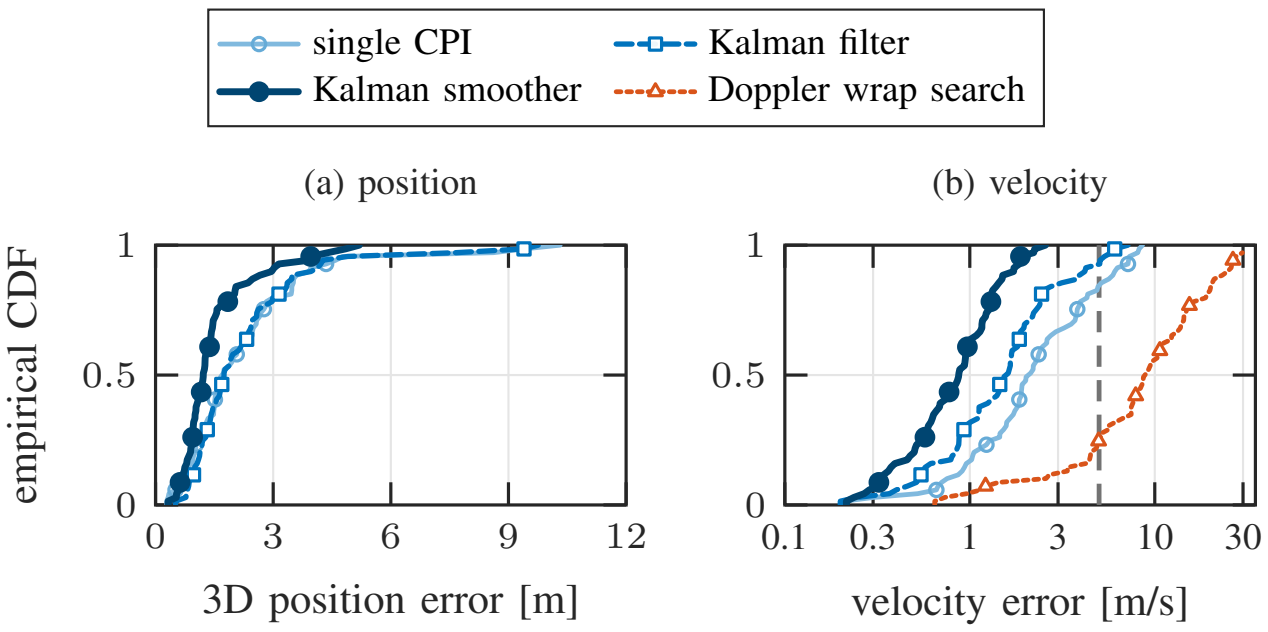
\begin{figure}[!tb]
\centering
\begin{tikzpicture}[font=\footnotesize,
  trk all/.style={line join=round,line cap=round,mark repeat=12},
  trk raw/.style={trk all,plotBlue!50!white,line width=0.9pt,
    mark=o,mark size=1.25pt,mark phase=5,mark options={solid,fill=white,draw=plotBlue!60!white,line width=0.6pt}},
  trk kf/.style={trk all,plotBlue,line width=1.0pt,dash pattern=on 3pt off 1.4pt,
    mark=square*,mark size=1.15pt,mark phase=9,mark options={solid,fill=white,draw=plotBlue,line width=0.6pt}},
  trk rts/.style={trk all,plotBlue!60!black,line width=1.3pt,
    mark=*,mark size=1.3pt,mark phase=7,mark options={solid,fill=plotBlue!60!black,draw=plotBlue!60!black}},
  trk dop/.style={trk all,plotRed,line width=0.9pt,dash pattern=on 0.9pt off 1.1pt,
    mark=triangle*,mark size=1.5pt,mark phase=6,mark options={solid,fill=white,draw=plotRed,line width=0.6pt}}]
\begin{groupplot}[group style={group size=2 by 1,horizontal sep=1.05cm},
  panel axis,clip mode=individual,width=0.53\columnwidth,height=3.3cm,axis on top=false]
\nextgroupplot[xmin=0,xmax=12,ymin=0,ymax=1,
  xtick={0,3,6,9,12},ytick={0,0.5,1},
  xlabel={3D position error [m]},ylabel={empirical CDF},
  title={(a) position},
  legend style={draw=plotInk,legend columns=2,font=\scriptsize,inner sep=1.5pt,row sep=-1pt,
    legend image post style={mark repeat=1,mark phase=1,mark indices={2}},
    /tikz/every even column/.append style={column sep=4pt}},
  legend image code/.code={\draw[#1] plot coordinates {(0cm,0cm) (0.26cm,0cm) (0.52cm,0cm)};},
  legend to name=trkleg]
  \addplot[trk raw] table[x=x,y=y]{figure/track_cdf_pos_raw_twin.dat};
  \addlegendentry{single CPI}
  \addplot[trk kf] table[x=x,y=y]{figure/track_cdf_pos_kf_twin.dat};
  \addlegendentry{Kalman filter}
  \addplot[trk rts] table[x=x,y=y]{figure/track_cdf_pos_rts_twin.dat};
  \addlegendentry{Kalman smoother}
  \addlegendimage{trk dop}
  \addlegendentry{Doppler wrap search}
\nextgroupplot[xmode=log,log basis x=10,xmin=0.1,xmax=35,ymin=0,ymax=1,
  xtick={0.1,0.3,1,3,10,30},xticklabels={0.1,0.3,1,3,10,30},
  ytick={0,0.5,1},
  xlabel={velocity error [m/s]},
  title={(b) velocity}]
  \draw[reference line] (axis cs:5,0)--(axis cs:5,1);
  \addplot[trk dop] table[x=x,y=y]{figure/track_cdf_vel_raw_twin.dat};
  \addplot[trk raw] table[x=x,y=y]{figure/track_cdf_vel_arv_twin.dat};
  \addplot[trk kf] table[x=x,y=y]{figure/track_cdf_vel_kf_twin.dat};
  \addplot[trk rts] table[x=x,y=y]{figure/track_cdf_vel_rts_twin.dat};
\end{groupplot}
\node[anchor=south,yshift=1pt] at (current bounding box.north -| group c1r1.east)
  {\pgfplotslegendfromname{trkleg}};
\end{tikzpicture}%

\caption{Tracking in the digital twin. (a) Position and (b) velocity error.}
\label{fig:trackcmp}
\vspace{-2mm}
\end{figure}

We apply temporal filtering. A causal gate removes unreliable positions. A constant velocity Kalman filter then processes the rest in time order, and a smoother also uses later CPIs.
The filter starts each track from the first FUSE position and its ARV and then updates with the positions only, because ARV underestimates the speed in $52$ of the $69$ CPIs and this bias would make the filtered position lag behind the target. We run the tracker on R1, R8, the two far routes within $91$\,m, and R4 with each of its two sets of four UEs, which give $69$ declared CPIs. In Fig.~\ref{fig:trackcmp}, the filter lowers the velocity RMSE from $3.5$\,m/s for single CPI ARV to $2.4$\,m/s, and the smoother reaches $1.1$\,m/s. The position RMSE is $3.0$\,m for single CPIs, $2.9$\,m after the filter, and $1.8$\,m after the smoother. Tracking thus helps the velocity most, because the filter infers it from the motion over several CPIs instead of one CPI of $0.5$\,s. The filter gains little in position because the largest errors come in the first CPIs of most tracks, where it has no history yet. One R4 run also starts with two positions about $9$\,m too far from the BS, on a later copy of the echo, before the gate is active. Over the second half of each track, the filter gives $1.7$\,m against $2.1$\,m for single CPIs. The coarse position of~\cite{yan2026asynchronous}, computed from the FUSE measurements on R1 and R4, has no accurate velocity, so the filter uses its positions only and gives $3.0$\,m and $2.6$\,m/s, against $3.4$\,m and $1.8$\,m/s for FUSE on the same CPIs. The two give similar positions, and FUSE gains in velocity because its first ARV starts the filter near the true speed. Fed with FUSE measurements, the neural EKF is less accurate than single CPI positions.

\begin{figure}[!t]
\centering
\begin{tikzpicture}[font=\footnotesize]
\pgfplotsset{
  rcsm/.style={proposed mark},
  rcsz/.style={plotOrange,line width=1.2pt,dash pattern=on 4pt off 2pt,mark=square*,mark size=1.7pt,
    mark options={solid,fill=white,draw=plotOrange}},
  tdz/.style={plotRed,line width=1.0pt,dash pattern=on 1.5pt off 1.5pt,mark=triangle*,mark size=1.9pt,
    mark options={solid,fill=plotRed,draw=plotRed}},
  declrow/.style={draw=none,mark=none,forget plot,point meta=explicit,
    visualization depends on={\thisrow{n} \as \ncpi},
    nodes near coords={\pgfmathprintnumber[precision=0]{\pgfplotspointmeta}/\pgfmathprintnumber[precision=0]{\ncpi}},
    every node near coord/.append style={font=\tiny,text=plotBlue,anchor=center,inner sep=1.2pt}},
  dz/.style={every node near coord/.append style={text=plotOrange}},
  dl/.style={every node near coord/.append style={anchor=west}},
  dr/.style={every node near coord/.append style={anchor=east}}}
\begin{groupplot}[group style={group size=2 by 2,horizontal sep=0.6cm,vertical sep=1.42cm,
    y descriptions at=edge left},
  panel axis,scale only axis,width=0.5\columnwidth-1.05cm,height=2.1cm,
  ymode=log,ymin=0.17,ymax=80,enlargelimits=false,
  ytick={1,3,10,30},yticklabels={1,3,10,30},axis on top=false,clip=false,
  ylabel={median position error [m]}]
\nextgroupplot[xmode=log,log basis x=10,xmin=8,xmax=256,
  xtick={8,16,64,256},xticklabels={8,16,64,256},
  xlabel={BS array elements},title={(a) array},
  legend style={draw=plotInk,legend columns=3,
    /tikz/every even column/.append style={column sep=4pt}},legend to name=paramlegend]
  \addplot[rcsm] table[x=x,y=fuse]{figure/param_loc_array_m13.dat};
  \addlegendentry{FUSE, $-13$\,dBsm}
  \addplot[rcsz] table[x=x,y=fuse]{figure/param_loc_array_0.dat};
  \addlegendentry{FUSE, $0$\,dBsm}
  \addplot[tdz] table[x=x,y=tdoa]{figure/param_loc_array_0.dat};
  \addlegendentry{TDOA, $0$\,dBsm}
    \addplot[declrow,dl,skip coords between index={2}{99}] table[x=x,y expr=0.26,meta=decl]{figure/param_loc_array_m13.dat};
  \addplot[declrow,skip coords between index={0}{2},skip coords between index={3}{99}] table[x=x,y expr=0.26,meta=decl]{figure/param_loc_array_m13.dat};
  \addplot[declrow,dr,skip coords between index={0}{3}] table[x=x,y expr=0.26,meta=decl]{figure/param_loc_array_m13.dat};
  \addplot[declrow,dz,dl,skip coords between index={2}{99}] table[x=x,y expr=0.5,meta=decl]{figure/param_loc_array_0.dat};
  \addplot[declrow,dz,skip coords between index={0}{2},skip coords between index={3}{99}] table[x=x,y expr=0.5,meta=decl]{figure/param_loc_array_0.dat};
  \addplot[declrow,dz,dr,skip coords between index={0}{3}] table[x=x,y expr=0.5,meta=decl]{figure/param_loc_array_0.dat};
\nextgroupplot[xmin=20,xmax=100,xtick={20,50,100},xlabel={bandwidth [MHz]},title={(b) bandwidth}]
  \addplot[rcsm] table[x=x,y=fuse]{figure/param_loc_bw_m13.dat};
  \addplot[rcsz] table[x=x,y=fuse]{figure/param_loc_bw_0.dat};
  \addplot[tdz] table[x=x,y=tdoa]{figure/param_loc_bw_0.dat};
    \addplot[declrow,dl,skip coords between index={1}{99}] table[x=x,y expr=0.26,meta=decl]{figure/param_loc_bw_m13.dat};
  \addplot[declrow,skip coords between index={0}{1},skip coords between index={2}{99}] table[x=x,y expr=0.26,meta=decl]{figure/param_loc_bw_m13.dat};
  \addplot[declrow,dr,skip coords between index={0}{2}] table[x=x,y expr=0.26,meta=decl]{figure/param_loc_bw_m13.dat};
  \addplot[declrow,dz,dl,skip coords between index={1}{99}] table[x=x,y expr=0.5,meta=decl]{figure/param_loc_bw_0.dat};
  \addplot[declrow,dz,skip coords between index={0}{1},skip coords between index={2}{99}] table[x=x,y expr=0.5,meta=decl]{figure/param_loc_bw_0.dat};
  \addplot[declrow,dz,dr,skip coords between index={0}{2}] table[x=x,y expr=0.5,meta=decl]{figure/param_loc_bw_0.dat};
\nextgroupplot[xmin=4,xmax=8,xtick={4,5,6,7,8},xlabel={number of UEs $K$},
  title={(c) UE number}]
  \addplot[rcsm] table[x=k,y=naive]{figure/param_loc_ue8_m13.dat};
  \addplot[rcsz] table[x=k,y=naive]{figure/param_loc_ue8_0.dat};
  \addplot[tdz] table[x=k,y=tdoa_naive]{figure/param_loc_ue8_0.dat};
    \addplot[declrow,dl,skip coords between index={1}{99}] table[x=k,y expr=0.26,meta=decl_naive]{figure/param_loc_ue8_m13.dat};
  \addplot[declrow,skip coords between index={0}{1},skip coords between index={4}{99}] table[x=k,y expr=0.26,meta=decl_naive]{figure/param_loc_ue8_m13.dat};
  \addplot[declrow,dr,skip coords between index={0}{4}] table[x=k,y expr=0.26,meta=decl_naive]{figure/param_loc_ue8_m13.dat};
  \addplot[declrow,dz,dl,skip coords between index={1}{99}] table[x=k,y expr=0.5,meta=decl_naive]{figure/param_loc_ue8_0.dat};
  \addplot[declrow,dz,skip coords between index={0}{1},skip coords between index={4}{99}] table[x=k,y expr=0.5,meta=decl_naive]{figure/param_loc_ue8_0.dat};
  \addplot[declrow,dz,dr,skip coords between index={0}{4}] table[x=k,y expr=0.5,meta=decl_naive]{figure/param_loc_ue8_0.dat};
\nextgroupplot[xmin=40,xmax=100,xtick={40,60,80,100},
  xlabel={target altitude [m]},title={(d) altitude}]
  \addplot[rcsm] table[x=alt,y=fuse]{figure/param_loc_alt_m13.dat};
  \addplot[rcsz] table[x=alt,y=fuse]{figure/param_loc_alt_0.dat};
  \addplot[tdz] table[x=alt,y=tdoa]{figure/param_loc_alt_0.dat};
    \addplot[declrow,dl,skip coords between index={1}{99}] table[x=alt,y expr=0.26,meta=decl]{figure/param_loc_alt_m13.dat};
  \addplot[declrow,skip coords between index={0}{1},skip coords between index={3}{99}] table[x=alt,y expr=0.26,meta=decl]{figure/param_loc_alt_m13.dat};
  \addplot[declrow,dr,skip coords between index={0}{3}] table[x=alt,y expr=0.26,meta=decl]{figure/param_loc_alt_m13.dat};
  \addplot[declrow,dz,dl,skip coords between index={1}{99}] table[x=alt,y expr=0.5,meta=decl]{figure/param_loc_alt_0.dat};
  \addplot[declrow,dz,skip coords between index={0}{1},skip coords between index={3}{99}] table[x=alt,y expr=0.5,meta=decl]{figure/param_loc_alt_0.dat};
  \addplot[declrow,dz,dr,skip coords between index={0}{3}] table[x=alt,y expr=0.5,meta=decl]{figure/param_loc_alt_0.dat};
\end{groupplot}
\node[anchor=south,yshift=2pt] at (current bounding box.north)
  {\pgfplotslegendfromname{paramlegend}};
\end{tikzpicture}
\caption{Localization sensitivity in the digital twin to (a) array size, (b) bandwidth, (c) number of UEs, and (d) target altitude.}
\label{fig:param}
\end{figure}
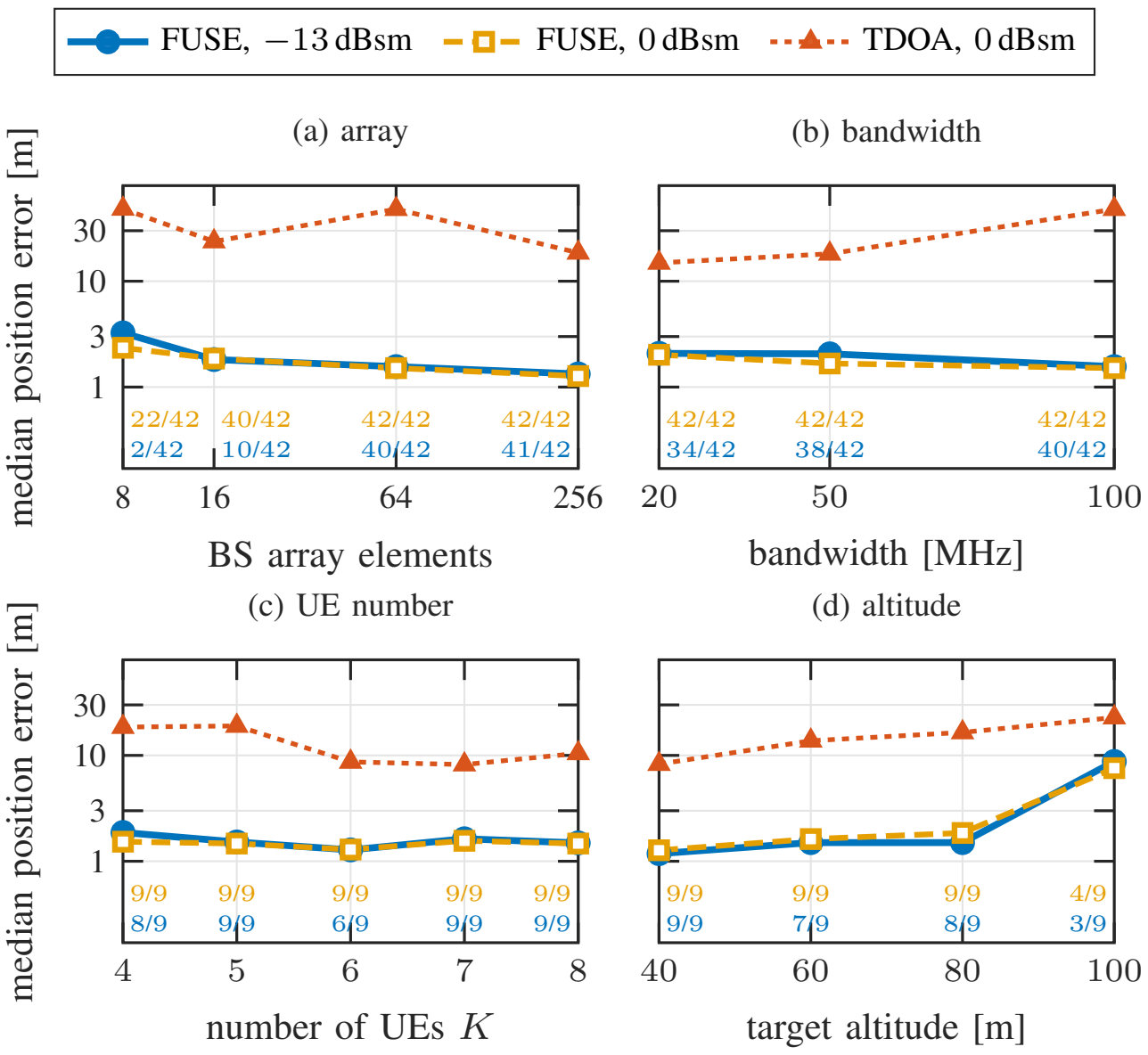

\vspace*{-4mm}
\subsection{Parameter Sensitivity Analysis}
\label{sec:param}
Fig.~\ref{fig:param}(a) and (b) vary one deployment parameter at a time in the digital twin. Fig.~\ref{fig:param} shows the small UAV at $-13$\,dBsm and a larger one at $0$\,dBsm, and its labels give the declared CPIs out of the total. A small array widens the beam, loses declarations, and raises the error, but beyond $64$ elements the error no longer drops. The larger errors lie along the beam, so they come from the range and not the angle, whose error stays below two degrees. ARV also improves with a larger array, while the Doppler baselines do not (Fig.~\ref{S-fig:paramvel_supp}). A wider band narrows the delay cell and lowers the error. At $-13$\,dBsm the narrow band also loses declarations, since fewer subcarriers give less coherent gain.

Fig.~\ref{fig:param}(c) adds UEs from the weakest, with several blocked or seeing the route only through long reflections. The error of FUSE stays below $2$\,m at both RCS values for $4$ to $8$ UEs%
, because the BS angle and the fused range largely fix the position%
, and whole-ray normalization and trimmed fusion keep a poor UE from pulling the estimate%
. Fusion needs a few UEs with a direct path to the UAV and tolerates the others. Each point uses only $9$ CPIs, so small differences are not significant.%

Fig.~\ref{fig:param}(d) shows the limits at high altitude. Up to $80$\,m both UAVs are declared in most CPIs. At $100$\,m the target lies above the $60^\circ$ elevation limit of the angle refinement, and few CPIs are declared. The default array and CPI fall within these limits.%

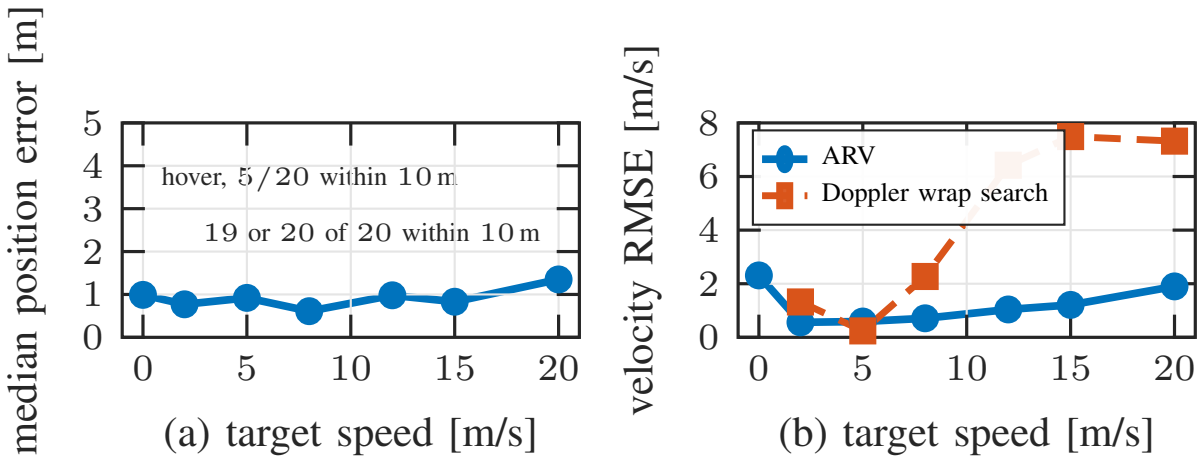
\begin{figure}[!t]
\centering
\begin{tikzpicture}[font=\footnotesize]
\begin{groupplot}[group style={group size=2 by 1,horizontal sep=1.05cm},
  panel axis,width=0.52\columnwidth,height=3.0cm,clip=false,
  ymin=0,ymax=25,ytick={0,5,10,15,20,25}]
\nextgroupplot[xmin=-1,xmax=21,ymin=0,ymax=5,xtick={0,5,10,15,20},
  ytick={0,1,2,3,4,5},xlabel={(a) target speed [m/s]},
  ylabel={median position error [m]}]
  \addplot[proposed mark] table[x=v,y=pos]{figure/paramvel_speed_final.dat};
  \node[font=\tiny,text=plotInk,anchor=west,inner sep=1pt] at (axis cs:0.6,3.7) {hover, $5/20$ within $10$\,m};
  \node[font=\tiny,text=plotInk,anchor=south,inner sep=1pt] at (axis cs:11,2.1) {$19$ or $20$ of $20$ within $10$\,m};
\nextgroupplot[xmin=-1,xmax=21,ymin=0,ymax=8,xtick={0,5,10,15,20},
  ytick={0,2,4,6,8},unbounded coords=jump,xlabel={(b) target speed [m/s]},
  ylabel={velocity RMSE [m/s]},
  legend style={at={(0.03,0.97)},anchor=north west,font=\tiny,row sep=-2pt,inner sep=1pt,legend image post style={xscale=0.5}}]
  \addplot[proposed mark] table[x=v,y=vel]{figure/paramvel_speed_final.dat};
  \addlegendentry{ARV}
  \addplot[baseline mark,restrict y to domain=0:8] table[x=v,y=veldop]{figure/paramvel_speed_final.dat};
  \addlegendentry{Doppler wrap search}
\end{groupplot}
\end{tikzpicture}
\caption{(a) Position and (b) velocity versus speed in the statistical channel.}
\label{fig:paramvel}
\vspace{-2mm}
\end{figure}

Fig.~\ref{fig:paramvel} varies the target speed in the statistical channel. The labels in (a) count the trials within $10$\,m out of $20$, and the Doppler search error at hover lies above the plotted range. From $2$ to $20$\,m/s, nearly all trials stay within $10$\,m, so neither the zero Doppler notch of Eq.~\eqref{eq:static_subtract} nor the range walk of a fast target limits localization. A hovering target loses its body echo in the notch but keeps its rotor sidebands, and a quarter of the trials remain within $10$\,m. In Fig.~\ref{fig:paramvel}(b), the ARV RMSE grows slowly with speed and stays below $2$\,m/s up to $20$\,m/s. The default speed of $8$\,m/s lies next to the Doppler ambiguity $\lambda/T_{\mathrm{srs}}=8.57$\,m/s.
From $12$\,m/s the search picks a wrong wrap, and its error jumps above $6$\,m/s. ARV avoids this, since the angle does not wrap.
Appendix~\ref{S-sec:supp_robust} tests the robustness of FUSE to imperfect inputs.

\vspace*{-3mm}\section{Conclusion}

This paper presented FUSE, an uplink ISAC receiver that passively senses UAVs from the standard SRS channel estimates of several UEs at their serving BS. It references each UE to its own LOS path, fuses the UE evidence before detection, checks the slow time envelope of the candidate%
, and estimates position and velocity with measurements chosen for urban multipath, without changing the SRS waveform or UE operation.

The results point to three observations. First, fusing before any decision recovered the target in $96$ of $100$ trials, against at most $27.5\%$ for the same receiver when each link detects before fusion%
. Second, the LOS path in each channel estimate was a sufficient reference for the residuals of a standard receiver. Third, in the urban digital twin, reflected paths biased the Doppler more than the delay, so the transverse velocity was taken from the BS angle. %

\balance

\appendices

\section{Receiver Details}\label{S-sec:supp_receiver}
This section complements Sections~\ref{sec:overview} to~\ref{sec:velocity}.

\subsection{Complete Receiver Algorithm}\label{S-sec:supp_alg}
Algorithm~\ref{S-alg:pipeline} lists the complete FUSE receiver of Section~\ref{sec:overview}, with the equations used at each step. The fixed set $\Theta$ contains the search grid and the constants in Table~\ref{S-tab:receiver_constants}. After synchronization and clutter suppression, the receiver forms the fused score $\mathcal S$ over the coarse grid $\mathcal Q_{\mathrm{coarse}}$ and collects its peaks in descending order in the candidate list $\mathcal C$. Among the candidates that pass the geometric checks and satisfy $D_c\geq D_{\min}$, the one with the largest $D_c$ is denoted by $c_{\mathrm{acc}}$. If none passes, the receiver reports no detection. Otherwise, it estimates the position, the velocity, and the velocity reliability $r_v$.

\begin{algorithm}[!t]
\caption{Proposed FUSE receiver}
\label{S-alg:pipeline}
\DontPrintSemicolon
\SetAlgoLined
\SetKwInOut{Input}{Input}
\SetKwInOut{Output}{Output}
\SetKw{KwBreak}{break}
\SetKw{KwContinue}{continue}
\SetKwFor{ForEach}{for each}{do}{end}
\footnotesize
\Input{$\Hhat$, $\mathbf p_\bs$, $\mathbf p_{\ue,k}[s]$, $T_{\mathrm{TA},k}$, $v_{\ue,\max}$, fixed parameters $\Theta$}
\Output{No detection, or position $\hat{\mathbf q}$, velocity $\hat{\mathbf v}$, and reliability $r_v$}
\BlankLine
\tcp{\textbf{1. Reference correction and clutter suppression}}
\For{$k\gets1$ \KwTo $K$}{
  Locate the direct UE-BS reference from $T_{\mathrm{TA},k}$ and shift the LOS to zero delay\;
  Estimate its SRS to SRS delay, phase, and gain changes\;
  Form $\Hsync_k$ and suppress clutter to obtain $\Hres_k$ using \Eqref{eq:sync_channel} and \Eqsref{eq:static_subtract}{eq:elevation_filter}\;
}
\tcp{\textbf{2. Coarse search and evidence fusion}}
\ForEach{candidate state $\bm\theta \in \mathcal Q_{\mathrm{coarse}}$}{
  Predict the UE delays and form the gated delay and Doppler maps using \Eqref{eq:pred_delay} and \Eqsref{eq:beamform}{eq:gate}\;
  Compute $\mathcal L_k(\bm\theta)$ and $\chi_k(\bm\theta)$ using \Eqsref{eq:log_contrast}{eq:chi}\;
  Fuse $\{\mathcal L_k(\bm\theta)\}_{k=1}^{K}$ into $\mathcal S(\bm\theta)$ and count the UEs with $\chi_k\geq\chi_{\min}$ using \Eqref{eq:fused_score}\;
}
$\mathcal C\gets$ candidate peaks of $\mathcal S$ in descending score\;
$c_{\mathrm{acc}}\gets\varnothing$\;
\tcp{\textbf{3. Candidate refinement and envelope score%
}}
\ForEach{candidate $c \in \mathcal C$}{
  Refine the angle and range of $c$ and identify its supporting UEs\;
  \If{any check in \Eqref{eq:declgate} fails}{\KwContinue\;}
  Extract the supporting UE envelopes and compute $\zeta$ using \Eqref{eq:cvconf}\;
  Form $D_c$ using \Eqref{eq:declscore}\;
  \If{$D_c\geq D_{\min}$ and ($c_{\mathrm{acc}}=\varnothing$ or $D_c>D_{c_{\mathrm{acc}}}$)}{
    $c_{\mathrm{acc}}\gets c$\;
  }
}
\If{$c_{\mathrm{acc}}=\varnothing$}{
  \Return no detection\;
}
\tcp{\textbf{4. Position estimation}}
Initialize $\hat{\mathbf q}_0$ from the accepted fused angle and range using \Eqref{eq:position_fused}\;
Reject inconsistent UE delays using \Eqref{eq:rho_closed} and apply the bounded refinement, which needs four UEs, to obtain $\hat{\mathbf q}$, treating flagged UEs as in the fusion\;
\tcp{\textbf{5. Velocity estimation}}
Estimate the BS angular rate using \Eqref{eq:anglerate} \;
Solve \Eqref{eq:vel_solve} with $\mathcal D=\varnothing$ for $\hat{\mathbf v}_{\mathrm{ARV}}$ (angular rate and the two priors)\;
Use $\hat{\mathbf v}_{\mathrm{ARV}}$ to resolve the Doppler wraps and keep the measurements within $W_\nu$ of their prediction%
\;
$\mathcal D\gets$ accepted unwrapped Doppler measurements\;
\eIf{$|\mathcal D|>0$}{
  Solve \Eqref{eq:vel_solve} for the full velocity $\hat{\mathbf v}$ using $\mathcal D$\;
  $r_v\gets%
\mathrm{full\ velocity}$\;
}{
  $\hat{\mathbf v}\gets%
\hat{\mathbf v}_{\mathrm{ARV}}$\;
  $r_v\gets%
\mathrm{radial\ part\ from\ priors}$\;
}
\Return $(\hat{\mathbf q},\hat{\mathbf v},r_v)$\;
\end{algorithm}

\subsection{Cross-UE Evidence Fusion}\label{S-sec:supp_fusion}
This appendix gives the full fused score of Section~\ref{sec:fusion}. Let $\bar{\mathcal L}$ be the mean of the $K-1$ largest $\mathcal L_k$ minus $\lambda_{\mathrm b}$ times their standard deviation. The fused score is
\begin{equation}
\mathcal S=\Big[\tfrac{\bar{\mathcal L}-\operatorname{med}_\rho\bar{\mathcal L}}{\kappa_{\mathrm M}\operatorname{MAD}_\rho\bar{\mathcal L}}\Big]_{-4}^{c}
+\alpha\big(\bar{\mathcal L}-\operatorname{med}_\rho\bar{\mathcal L}\big)-\gamma\,[K_{\min}-N_{\mathrm{sup}}]_+,
\label{S-eq:supp_fused}
\end{equation}
where $[x]_a^b$ clips $x$ to $[a,b]$ and $N_{\mathrm{sup}}$ counts the UEs with $\chi_k\geq\chi_{\min}$. The factor $\kappa_{\mathrm M}=1.4826$ makes the MAD equal to the standard deviation for Gaussian noise, and the MAD in $\chi_k$ carries the same factor. We use $\lambda_{\mathrm b}=0.5$, $\alpha=0.15$, $\gamma=2$, and $c=6$ on the coarse grid and $8$ after refinement.

\subsection{Declaration Score}\label{S-sec:supp_score_sub}\label{S-sec:supp_score}
Section~\ref{sec:cv} builds the geometric score $G_c$ of Eq.~(\ref{eq:gc}) from three checks. This section gives the residuals behind its two Doppler checks. The velocity check asks whether one horizontal velocity explains the Doppler of all UEs. It fits a least squares horizontal $\mathbf v$ with the best wrap $m_k$ of each UE and uses the residual
\begin{equation}
C=\min_{\mathbf m}\frac{1}{K}\sum_k\big[\,|\nu_k+m_k/T_{\mathrm{srs}}-\mathbf a_k^T\mathbf v|-b_k\big]_+^2,
\label{S-eq:supp_velres}
\end{equation}
where $\mathbf a_k$ maps the velocity to the bistatic Doppler of UE~$k$ and $b_k$ is the margin set by the UE speed bound. A candidate that implies almost no horizontal motion or Doppler also receives a lower velocity check, since it behaves like static clutter.
The coupling check asks whether each delay changes at the rate that its Doppler implies, $\nu_k\approx-f_c\,\dot{\hat\tau}_k$. A body echo satisfies this relation, while a ghost assembled from unrelated peaks usually does not. The measured Doppler is wrapped to $\pm1/(2T_{\mathrm{srs}})$, so the check uses the circular distance
\begin{equation}
r_{\tau\nu,k}=\min_{m\in\mathbb Z}\big|\nu_k+m/T_{\mathrm{srs}}+f_c\dot{\hat\tau}_k\big|,
\label{S-eq:supp_coupres}
\end{equation}
which does not penalize a true target whose Doppler wraps. Table~\ref{S-tab:receiver_constants} lists how the residuals map to $[0,1]$ and the weights of the three checks.

The envelope score $w_\zeta\zeta$ of Eq.~(\ref{eq:cvconf}) lifts weak echoes. Without it, $12$ of the $99$ transverse declarations and $41$ of the $78$ with random headings would miss $D_{\min}$. The same excess $[\,\overline{\cv}-\cv_0(\eta_{\mathrm{med}})]_+$ sets the rotor flag of a declaration when it exceeds $0.05$ at an envelope SNR $\eta_{\mathrm{med}}$ of at least $5$\,dB. The flag does not change $D_c$.

\subsection{Radial Speed Error and Doppler Unwrapping}\label{S-sec:supp_arv}
The angular rate gives only the transverse velocity $\mathbf v_\perp$. Without Doppler rows, the radial part of $\hat{\mathbf v}_{\mathrm{ARV}}$ comes from the two priors of Eq.~(\ref{eq:vel_solve}). The speed prior pulls the radial speed toward zero, while the horizontal flight prior adds the radial speed that keeps the flight nearly horizontal. In level flight the two priors recover the fraction $\lambda_zu_z^2/(\lambda_v+\lambda_zu_z^2)$ of the true radial speed, which is $54$ to $63\%$ at the BS elevations of the R1, R4, and R8 waypoints, $39$ to $50^\circ$.

The rest of the radial speed must come from the Doppler rows, and $\hat{\mathbf v}_{\mathrm{ARV}}$ decides which rows are kept. Each Doppler is unwrapped to the value closest to the prediction of $\hat{\mathbf v}_{\mathrm{ARV}}$ and kept only if it lies within $W_\nu=25$\,Hz of it. A radial error of $1$\,m/s changes the bistatic Doppler by up to $2f_c/c\approx23$\,Hz. A prediction error below about $1.1$\,m/s therefore keeps the correct wrap. An error of $1.1$ to $3.2$\,m/s rejects the row, and an error of $3.2$ to $5.4$\,m/s accepts a wrong wrap. When all rows are rejected, $\mathcal D$ is empty and the radial part comes from the priors alone. The transverse part is thus measured for every heading, but the radial part is reliable only for nearly transverse flight. Appendix~\ref{S-sec:supp_final} reports how often $\mathcal D$ is empty and how often a wrong wrap is accepted.

\subsection{Receiver Constants and Calibration}\label{S-sec:supp_constants}
Table~\ref{S-tab:receiver_constants} lists the receiver constants used in all experiments, including the search grid, the synchronization and clutter suppression settings, the gates, weights, and threshold of the declaration, and the limits of the position and velocity refinement. They are selected on calibration data and stay fixed during evaluation.
We set all constants on $100$ calibration trials of the statistical channel with the fixed transverse trajectory. These trials combine ten clutter seeds, $40$ to $49$, with ten impairment seeds each, and the test seeds are disjoint from them. For each configuration, $D_{\min}$ is the largest score in its target-free calibration CPIs plus $0.01$, so no calibration CPI gives a false declaration. Each configuration needs its own value, because the clutter scores change with the SNR, the array, and the bandwidth. Table~\ref{S-tab:dmin} lists all values. The stress case has no calibration set and uses the main value of its scene. With the stricter threshold of the $\pm260$\,ns timing bias case, it still declares $36$ of $40$ trials.

\begin{table*}[!t]
\centering
\caption{Receiver Constants Used in All Experiments}
\label{S-tab:receiver_constants}
\footnotesize
\renewcommand{\arraystretch}{1.1}
\setlength{\tabcolsep}{3pt}
\newcommand{\cgroup}[1]{\multicolumn{2}{@{}l}{\textit{#1}}}
\begin{tabular}{@{}ll@{\hspace{1em}}ll@{}}
\toprule
Parameter & Value & Parameter & Value \\
\midrule
\cgroup{Search} & \cgroup{Declaration} \\
coarse steps $(\Delta\phi_{\mathrm c},\Delta\theta_{\mathrm c},\Delta\rho_{\mathrm c})$ & $6^\circ$, $4^\circ$, $5$\,m & coarse gate $(W_\tau,p_0,\chi_{\min})$ & $45$\,ns, $75\%$, $1.8$ \\
azimuth bounds & front half-space & refined gate $(W_\tau,p_0,\chi_{\min})$, $K_{\min}$ & $35$\,ns, $60\%$, $2.5$, $3$ \\
elevation bounds & $[-15^\circ,75^\circ]$, candidates $[-30^\circ,60^\circ]$ & envelope score $(\eta_0,s_\eta,\delta_\zeta,c_0,c_1)$ & $7$\,dB, $1$\,dB, $0.15$, $0.141$, $0.204$ \\
range bounds & coarse $[45,200]$\,m, refined $[25,200]$\,m & $G_c$ fused score check, weight & $\sigma(\mathcal S_c/4)$, $0.40$ \\
refinement $(\Delta\rho_{\mathrm f},R_{\mathrm f})$ & $1$\,m, $8$\,m, background on $5$\,m grid & $G_c$ velocity check, weight & $e^{-r/650\,\mathrm{Hz}^2}$, $0.35$ \\
\addlinespace[3pt]
\cgroup{Synchronization and clutter suppression} & velocity check at low speed & $\times0.45$ below $1.5$\,m/s or $8$\,Hz \\
LOS occasions $S_0$, window $\mathcal W$, grid $\Delta_{\mathrm{LOS}}$ & $1$, $\pm$$24$ bins, $5^\circ$ & $G_c$ coupling check, weight & $e^{-(r/12\,\mathrm{Hz})^2}$, $0.25$ \\
elevation filter $(\theta_{\mathrm{low}},\theta_{\mathrm{high}},\xi,\epsilon_{\mathrm{el}})$ & $-45^\circ$, $-12^\circ$, $0.7$, $10^{-3}$ & hard gates $(z_{\min},\theta_{\min},G_{\min})$ & $20$\,m, $15^\circ$, $0.42$ \\
filter grid steps $(\Delta\theta_{\mathrm{el}},\Delta\phi_{\mathrm{el}})$ & $3^\circ$, $15^\circ$ & weight and threshold $(w_\zeta,D_{\min})$ & $0.20$, Table~\ref{S-tab:dmin} \\
\addlinespace[3pt]
\cgroup{Position and velocity} & & \\
refinement limits, delay gain, shift, direction & $\geq0.12$\,m, $\leq8$\,m, $\leq5^\circ$ & & \\
$(\lambda_v,\lambda_z,v_{\mathrm{ref}})$, Doppler window $W_\nu$ & $0.05$, $0.15$, $10$\,m/s, $25$\,Hz & & \\
\bottomrule
\end{tabular}
\end{table*}

\begin{table*}[!t]
\centering
\caption{Declaration Threshold of Each Configuration}
\label{S-tab:dmin}
\footnotesize
\setlength{\tabcolsep}{3pt}
\begin{tabular}{@{}lcc@{}}
\toprule
Configuration & Calibration CPIs & $D_{\min}$ \\
\midrule
statistical channel, main and stress residuals & $100$ & $0.8538$ \\
statistical channel, LOS SNR $10$/$15$/$20$/$30$\,dB & $100$ each & $0.7964$/$0.7983$/$0.8331$/$0.9410$ \\
statistical channel, timing bias $\pm260$\,ns & $100$ & $0.9209$ \\
digital twin, main, $64$ elements, $100$\,MHz & $126$ & $0.7525$ \\
digital twin, rule-based subset & $24$ & $0.7540$ \\
digital twin, $8$/$16$/$256$ elements & $42$ each & $0.8159$/$0.7627$/$0.7337$ \\
digital twin, $20$/$50$\,MHz & $42$ each & $0.7251$/$0.7808$ \\
digital twin, number of UEs, pooled & $90$ & $0.7877$ \\
digital twin, CPI length, pooled & $27$ & $0.7412$ \\
\bottomrule
\end{tabular}
\end{table*}

\section{Additional Results}\label{S-sec:supp_results}
This section complements Section~\ref{sec:evaluation} with the same scenarios and settings.

\subsection{Target Paths in the Digital Twin}\label{S-sec:supp_paths}
\begin{figure}[!b]
\centering\setlength{\suppfigw}{1.05\columnwidth}
\includegraphics[width=\columnwidth]{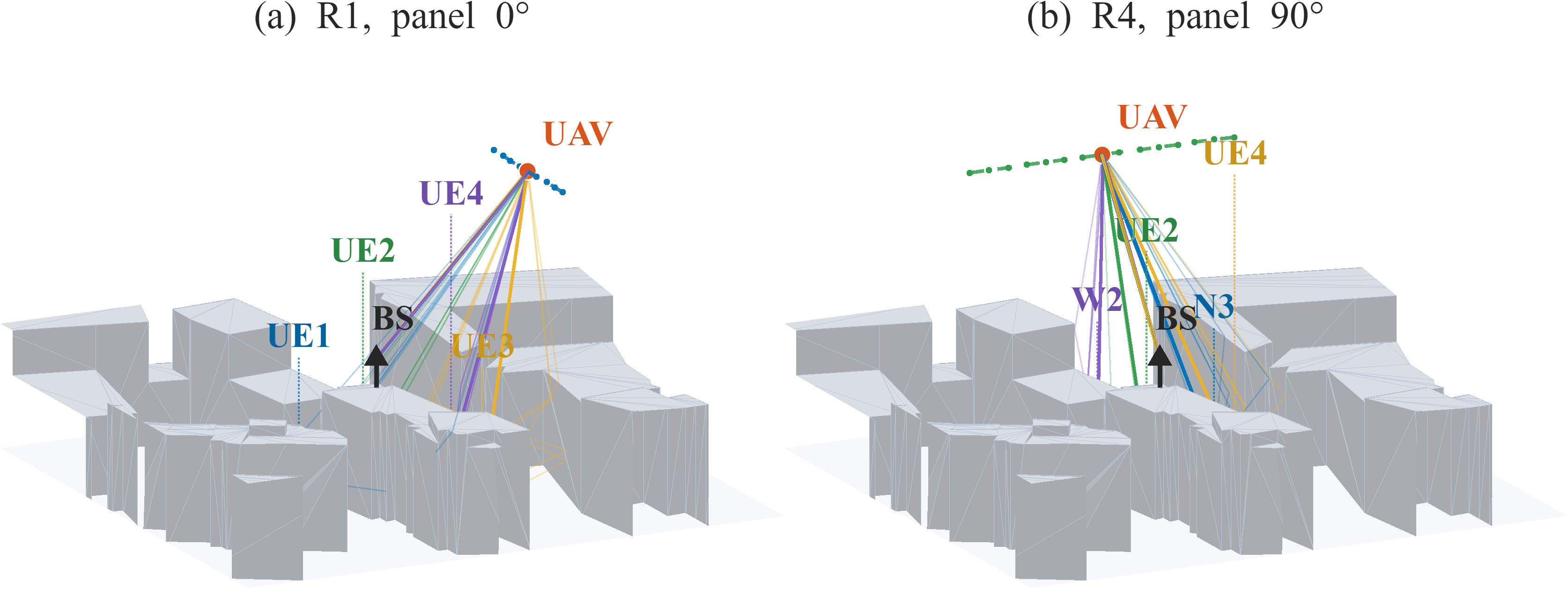}
\caption{Target paths at one waypoint of R1 and R4 in the digital twin.}
\label{S-fig:raytrace_supp}
\end{figure}

Fig.~\ref{S-fig:raytrace_supp} shows the target paths at one waypoint of R1 and R4 in the digital twin. Each color marks one UE, dark lines are direct target paths, and light lines are the seven strongest building reflections. On R4, most target paths reflect off a building before they reach the target. The reflection adds little length, so the delay stays close to that of the direct path. The reflection still changes the direction from which the target is illuminated, so the Doppler no longer matches the direct bistatic model. The BS angle is not affected, which motivates the ARV estimator.

\subsection{Detailed Results}\label{S-sec:supp_final}
Table~\ref{S-tab:supp_final} lists the results behind Section~\ref{sec:evaluation}, with errors given as medians over the trials within $10$\,m. Unless stated otherwise, the UAV has $-13$\,dBsm with blades $10$\,dB below the body.
\begin{table*}[!t]
\centering
\caption{Detailed Results on the Test Seeds}
\label{S-tab:supp_final}
\scriptsize
\setlength{\tabcolsep}{3pt}
\begin{adjustbox}{max width=\textwidth}\begin{tabular}{@{}llcccccc@{}}
\toprule
Environment & Case & Trials & Declared & Within $10$\,m & Position [m] & ARV [m/s] & ARV $\leq5$\,m/s \\
\midrule
Statistical channel & transverse flight & $100$ & $99$ & $98$ & $0.69$ & $0.54$ & $96$ \\
 & random start and heading & $100$ & $78$ & $78$ & $1.42$ & $3.48$ & $63$ \\
 & no UAV, LOS SNR $25$/$30$\,dB & $100$/$40$ & $1$/$0$ & -- & -- & -- & -- \\
 & without rotors & $40$ & $38$ & $38$ & $0.70$ & $0.54$ & $37$ \\
 & without rotors, random heading & $40$ & $25$ & $24$ & $1.30$ & $4.33$ & $17$ \\
 & blades $20$\,dB below the body & $40$ & $37$ & $36$ & $0.60$ & $0.59$ & $36$ \\
 & $0$\,dBsm & $40$ & $39$ & $39$ & $0.53$ & $0.22$ & $39$ \\
 & random heading at $75$/$100$/$125$/$150$\,m & $40$ each & $34$/$26$/$8$/$1$ & $34$/$25$/$8$/$0$ & $1.6$/$2.1$/$1.8$/-- & $4.1$/$4.4$/$4.6$/-- & $26$/$17$/$5$/$0$ \\
 & LOS SNR $10$/$15$/$20$/$30$\,dB & $40$ each & $11$/$37$/$38$/$38$ & $11$/$37$/$38$/$38$ & $1.29$/$0.83$/$0.75$/$0.65$ & $7.36$/$1.73$/$0.90$/$0.42$ & $4$/$33$/$38$/$37$ \\
 & timing bias $\pm260$\,ns, window $35$ bins & $40$ & $35$ & $35$ & $0.57$ & $0.54$ & $34$ \\
 & stress residuals, window $35$ bins & $40$ & $40$ & $39$ & $0.68$ & $0.55$ & $39$ \\
 & speed $2$/$5$/$12$/$15$/$20$\,m/s & $20$ each & $98$ & $98$ of $100$ & $0.8$/$0.9$/$1.0$/$0.8$/$1.4$ & $0.5$/$0.5$/$1.0$/$1.1$/$1.4$ & $98$ \\
 & hover & $20$ & $5$ & $5$ & $0.99$ & $0.85$ & $5$ \\
\midrule
Digital twin & main subsets, $42$ CPIs, $-13$/$0$\,dBsm & $42$ & $40$/$42$ & $40$/$42$ & $1.56$/$1.51$ & $1.58$/$0.52$ & $40$/$42$ \\
 & main subsets, R1 / R4 / R8 at $-13$\,dBsm & $9$/$15$/$18$ & $7$/$15$/$18$ & $7$/$15$/$18$ & $1.5$/$2.2$/$1.6$ & $1.9$/$1.6$/$1.4$ & $7$/$15$/$18$ \\
 & rule-based subset, $24$ CPIs, $-13$/$0$\,dBsm & $24$ & $23$/$24$ & $23$/$24$ & $2.10$/$1.83$ & $2.50$/$0.80$ & $19$/$24$ \\
 & main subsets on the same $24$ CPIs, $-13$\,dBsm & $24$ & $22$ & $22$ & $1.63$ & $1.80$ & $22$ \\
 & far routes up to $91$\,m, $-13$/$0$\,dBsm & $18$ & $14$/$18$ & $13$/$17$ & $2.49$/$2.42$ & $5.64$/$2.25$ & $5$/$17$ \\
 & far routes near $105$\,m, $-13$/$0$\,dBsm & $18$ & $6$/$16$ & $6$/$16$ & $2.70$/$2.57$ & $8.52$/$1.23$ & $2$/$16$ \\
 & far route at $125$\,m, $-13$/$0$\,dBsm & $9$ & $1$/$6$ & $1$/$5$ & $6.71$/$2.79$ & $5.44$/$2.00$ & $0$/$5$ \\
 & three further routes at $81$ to $101$\,m, three seeds, $-13$/$0$\,dBsm & $81$ & $59$/$81$ & $59$/$79$ & $2.49$/$2.14$ & $5.02$/$1.76$ & $29$/$77$ \\
 & no UAV, main / rule-based subsets & $42$/$24$ & $1$/$1$ & -- & -- & -- & -- \\
\bottomrule
\end{tabular}
\end{adjustbox}
\end{table*}

Which UEs are fused matters less than whether they see the UAV and the BS directly. A UE with a direct path to the UAV gives an echo whose delay matches Eq.~(\ref{eq:rho_closed}). A blocked UE gives a weak echo or none, and a UE that sees the UAV or the BS only through a reflection gives a biased delay. Fusion needs a few UEs of the first kind and tolerates the others. The digital twin places more UEs than the four that FUSE fuses, so the table uses two subsets of them. The main subsets take the four UEs of the original layout on R1 and R8 and the four UEs with the strongest target echo on R4, and Section~\ref{sec:evaluation} reports these results. A BS cannot know the strongest echoes in advance, so the rule-based subset instead takes the four UEs nearest to the BS with a direct path. We run it on R1 and R4, which give $24$ CPIs, and compare it with the main subsets on the same CPIs. The rule-based subset declares $23$ of them against $22$, with a median error of $2.1$\,m against $1.6$\,m. A few UEs with a direct path are thus enough to detect the target, and stronger echoes only refine its position. Without a UAV, each subset gives one false declaration, in $42$ and $24$ CPIs, which are the $2$ of $66$ in Section~\ref{sec:evaluation}. The baselines ran on the main subsets.

The five far routes use the rule-based subset and the array of R4, with $9$ CPIs each, and the receiver was not changed. They were traced with a ray spacing of $0.05^\circ$ instead of $0.1^\circ$, because the coarser spacing returned too few target paths at these ranges. The finer spacing does not favor them. R1 traced again at $0.05^\circ$ with the rule-based subset gives $9$ of $9$ declared CPIs at $-13$\,dBsm against $8$ of $9$ at $0.1^\circ$, so the spacing matters little where target paths are dense.

Range removes declarations but not accuracy. At $-13$\,dBsm the declared CPIs fall from $14$ of $18$ up to $91$\,m to $6$ of $18$ near $105$\,m, while the median error of the declared ones stays at $2.5$ to $2.7$\,m. In $12$ of the $16$ missed CPIs up to $108$\,m no candidate lies within $10$\,m of the target, so the echo is too weak to form one and a lower threshold would not recover them. Up to $108$\,m the limit is thus the echo power, and at $0$\,dBsm $34$ of these $36$ CPIs are declared. At $125$\,m the geometry adds a second limit. The route lies at the end of the delay window and at the elevation limit of $15^\circ$, and even at $0$\,dBsm only $6$ of its $9$ CPIs are declared. ARV degrades faster than position, to $5.6$ and $8.5$\,m/s at $-13$\,dBsm, for the reasons given in Section~\ref{sec:wi_vel}.

Three further routes at $81$ to $101$\,m fly east, west, and northwest, and each of their $27$ CPIs is run with three noise seeds. They declare $59$ of $81$ at $-13$\,dBsm, between the rows up to $91$\,m and near $105$\,m, with the same median error of $2.5$\,m. The range trend therefore depends neither on the heading nor on one noise draw. No far route gives a declaration without a target.

The blades change the envelope of the echo but not its delay or angle, so they mainly affect the rotor flag. With blades $10$ or $20$\,dB below the body, $98$ of $100$ and $36$ of $40$ trials are within $10$\,m, and a target without rotors gives $38$ of $40$. The rotor flag, in contrast, needs a visible blade return. It is set in $69$ of $98$ trials with blades $10$\,dB below the body, never with blades $20$\,dB below, and in $2$ of the $38$ trials without rotors. With weak blades a UAV thus looks like a target without rotors. Motion alone also makes the envelope of a target without rotors vary, and at moderate SNR its CV of $0.46$ is close to the $0.52$ of the UAV. The flag is therefore reported with the declaration as an indication of rotors.

The radial speed decides whether the Doppler rows help ARV. In transverse flight it is small, so the prediction of $\hat{\mathbf v}_{\mathrm{ARV}}$ almost always picks the correct wrap. Of the $392$ Doppler rows, $383$ are accepted, and only one trial has a wrong wrap. With random headings, the target often has a large radial speed. In $58$ of the $78$ trials within $10$\,m it exceeds about $3$\,m/s, and the prediction can then miss by more than the wrap limit. All $34$ wrong wraps occur in these trials and raise their median ARV error to $4.5$\,m/s, against $1.3$\,m/s in the other $20$. In $15$ of the $78$ trials every row is rejected, so $\mathcal D$ is empty and the radial part comes from the priors alone. In the digital twin, $\mathcal D$ is empty in $4$ of the $40$ declared CPIs and two CPIs have a wrong wrap.

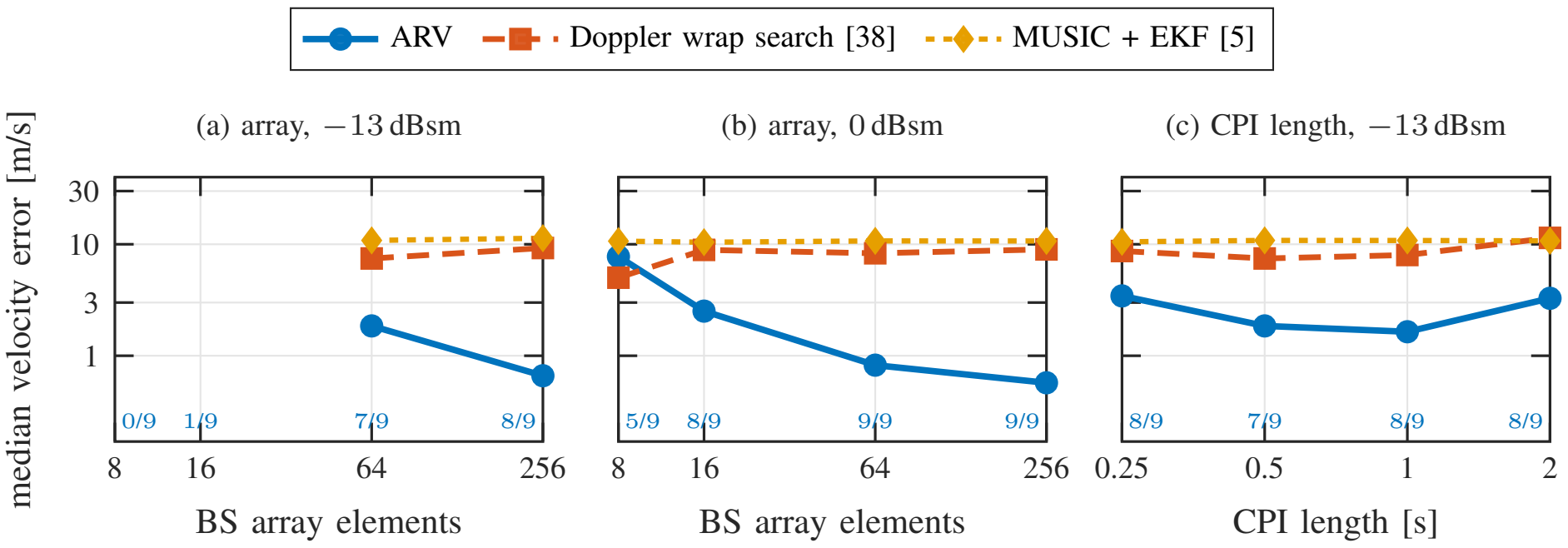
\begin{figure*}[!t]
\centering
\begin{tikzpicture}[font=\footnotesize]
\pgfplotsset{
  musicekf mark/.style={plotOrange,line width=1.2pt,dash pattern=on 2pt off 2pt,mark=diamond*,
    mark size=2.2pt,mark options={solid,fill=plotOrange,draw=plotOrange}},
  declrow/.style={draw=none,mark=none,forget plot,point meta=explicit,
    visualization depends on={\thisrow{ntot} \as \ncpi},
    nodes near coords={\pgfmathprintnumber[precision=0]{\pgfplotspointmeta}/\pgfmathprintnumber[precision=0]{\ncpi}},
    every node near coord/.append style={font=\tiny,text=plotBlue,anchor=center,inner sep=1.2pt}},
  dl/.style={every node near coord/.append style={anchor=west}},
  dr/.style={every node near coord/.append style={anchor=east}}}
\begin{groupplot}[group style={group size=3 by 1,horizontal sep=0.6cm,y descriptions at=edge left},
  panel axis,scale only axis,width=3.4cm,height=2.1cm,
  ymode=log,ymin=0.17,ymax=40,enlargelimits=false,
  ytick={1,3,10,30},yticklabels={1,3,10,30},axis on top=false,clip=false,
  ylabel={median velocity error [m/s]}]
\nextgroupplot[xmode=log,log basis x=10,xmin=8,xmax=256,
  xtick={8,16,64,256},xticklabels={8,16,64,256},
  xlabel={BS array elements},title={(a) array, $-13$\,dBsm},
  legend style={draw=plotInk,legend columns=3,
    /tikz/every even column/.append style={column sep=4pt}},legend to name=paramvellegend]
  \addplot[proposed mark,skip coords between index={1}{2}] table[x=x,y=arv]{figure/paramvel_antenna_r1re_m13.dat};
  \addlegendentry{ARV}
  \addplot[baseline mark,skip coords between index={1}{2}] table[x=x,y=mdi]{figure/paramvel_antenna_r1re_m13.dat};
  \addlegendentry{Doppler wrap search~\cite{yang2019}}
  \addplot[musicekf mark,skip coords between index={1}{2}] table[x=x,y=music_ekf]{figure/paramvel_antenna_r1re_m13.dat};
  \addlegendentry{MUSIC + EKF~\cite{zhao2025}}
    \addplot[declrow,dl,skip coords between index={1}{99}] table[x=x,y expr=0.26,meta=ndecl]{figure/paramvel_antenna_r1re_m13.dat};
  \addplot[declrow,skip coords between index={0}{1},skip coords between index={3}{99}] table[x=x,y expr=0.26,meta=ndecl]{figure/paramvel_antenna_r1re_m13.dat};
  \addplot[declrow,dr,skip coords between index={0}{3}] table[x=x,y expr=0.26,meta=ndecl]{figure/paramvel_antenna_r1re_m13.dat};
\nextgroupplot[xmode=log,log basis x=10,xmin=8,xmax=256,
  xtick={8,16,64,256},xticklabels={8,16,64,256},
  xlabel={BS array elements},title={(b) array, $0$\,dBsm}]
  \addplot[proposed mark] table[x=x,y=arv]{figure/paramvel_antenna_r1re_0.dat};
  \addplot[baseline mark] table[x=x,y=mdi]{figure/paramvel_antenna_r1re_0.dat};
  \addplot[musicekf mark] table[x=x,y=music_ekf]{figure/paramvel_antenna_r1re_0.dat};
    \addplot[declrow,dl,skip coords between index={1}{99}] table[x=x,y expr=0.26,meta=ndecl]{figure/paramvel_antenna_r1re_0.dat};
  \addplot[declrow,skip coords between index={0}{1},skip coords between index={3}{99}] table[x=x,y expr=0.26,meta=ndecl]{figure/paramvel_antenna_r1re_0.dat};
  \addplot[declrow,dr,skip coords between index={0}{3}] table[x=x,y expr=0.26,meta=ndecl]{figure/paramvel_antenna_r1re_0.dat};
\nextgroupplot[xmode=log,log basis x=10,xmin=0.25,xmax=2,
  xtick={0.25,0.5,1,2},xticklabels={0.25,0.5,1,2},
  xlabel={CPI length [s]},title={(c) CPI length, $-13$\,dBsm}]
  \addplot[proposed mark] table[x=x,y=arv]{figure/paramvel_cpi_r1re_m13.dat};
  \addplot[baseline mark] table[x=x,y=mdi]{figure/paramvel_cpi_r1re_m13.dat};
  \addplot[musicekf mark] table[x=x,y=music_ekf]{figure/paramvel_cpi_r1re_m13.dat};
    \addplot[declrow,dl,skip coords between index={1}{99}] table[x=x,y expr=0.26,meta=ndecl]{figure/paramvel_cpi_r1re_m13.dat};
  \addplot[declrow,skip coords between index={0}{1},skip coords between index={3}{99}] table[x=x,y expr=0.26,meta=ndecl]{figure/paramvel_cpi_r1re_m13.dat};
  \addplot[declrow,dr,skip coords between index={0}{3}] table[x=x,y expr=0.26,meta=ndecl]{figure/paramvel_cpi_r1re_m13.dat};
\end{groupplot}
\node[anchor=south,yshift=2pt] at (current bounding box.north)
  {\pgfplotslegendfromname{paramvellegend}};
\end{tikzpicture}
\caption{Velocity sensitivity in the digital twin to array size at (a) $-13$\,dBsm and (b) $0$\,dBsm and to (c) CPI length.}
\label{S-fig:paramvel_supp}
\end{figure*}
\subsection{Velocity Sensitivity to Array Size and CPI Length}\label{S-sec:supp_vel}
Fig.~\ref{S-fig:paramvel_supp} shows that the ARV error depends mainly on how accurately the BS measures the target angle. A larger array narrows the beam, so the angle track becomes smoother and the velocity error falls. At $0$\,dBsm the median error falls from $7.8$\,m/s with $8$ elements to $0.6$\,m/s with $256$. At $-13$\,dBsm it falls from $1.9$\,m/s with $64$ elements to $0.7$\,m/s with $256$. Smaller arrays fail earlier, in detection, and the one CPI declared with $16$ elements is wrong and is not plotted. The CPI length has an optimum near $0.5$ to $1$\,s. A shorter CPI leaves little angular motion to measure, and over a longer one the angular rate itself changes. The numbers above the axis count the declared CPIs out of $9$, and each point is the median over them. Neither baseline improves with a larger array or a longer CPI, since the Doppler wrap search ignores the angle and averaging cannot remove a Doppler bias. The MUSIC+EKF input does not change with the array.

\subsection{Robustness to Imperfect Inputs}\label{S-sec:supp_robust_sub}\label{S-sec:supp_robust}
FUSE assumes known UE positions, a detectable echo, and a direct path from every UE to the BS. We relax each in turn.

\subsubsection{UE Position Error and a Weaker Echo}\label{S-sec:supp_robust_pos}
Synchronization uses TA and the measured LOS, so the UE positions enter the detection through the predicted delay of Eq.~(\ref{eq:pred_delay}). To first order, a UE position error $\bm\delta$ changes this delay by $(\hat{\mathbf u}_{\ue\to\mathbf q}-\hat{\mathbf u}_{\ue\to\bs})^T\bm\delta/c$, about $11$ to $29$\,ns rms for a $10$\,m error in our geometry, mostly within the gate.
On R1, Fig.~\ref{S-fig:robust_supp}(a) adds a position error to every UE, and every step of the receiver, including ARV, uses these positions. Its labels count the declared CPIs. Since the delay changes stay mostly within the gate, the error moves the estimate but does not hide the target. Up to $10$\,m in standard deviation, every declared CPI stays within $10$\,m, while the median rises from $1.5$ to $3.0$\,m. A weaker echo mainly hurts the velocity, because ARV relies on the angle track. With a $13$\,dB weaker echo, Fig.~\ref{S-fig:robust_supp}(b) keeps $7$ of the $9$ CPIs declared, all within $10$\,m, but the noisier angle track raises the median ARV error from $0.8$ to $1.9$\,m/s. Both impairments thus cost mainly accuracy.%

\begin{figure}[!t]
\centering\setlength{\suppfigw}{1.05\columnwidth}
\begin{adjustbox}{max width=\columnwidth}\begin{tikzpicture}[font=\footnotesize]
\begin{groupplot}[group style={group size=2 by 1,horizontal sep=1.55cm},
  panel axis,clip mode=individual,width=0.5\suppfigw,height=3.7cm,
  title style={yshift=-1pt}]
\nextgroupplot[ymin=0,ymax=12.5,ytick={0,4,8,12},
  xmin=0.45,xmax=4.55,xtick={1,2,3,4},xticklabels={$0$,$1$,$3$,$10$},
  xlabel={UE position error std $\sigma_{\ue}$ [m]},
  ylabel={3D position error [m]},
  title={(a) UE position error},
  legend style={at={(0.5,0.98)},anchor=north,font=\tiny,legend columns=2,
    /tikz/every even column/.append style={column sep=3pt},
    row sep=-2pt,inner sep=1pt,
    legend image code/.code={\draw[mark repeat=2,mark phase=2,#1]
      plot coordinates {(0cm,0cm) (0.15cm,0cm) (0.30cm,0cm)};}}]
  \addplot[reference line,forget plot] coordinates {(0.45,1.502) (4.55,1.502)};
  \addplot[only marks,forget plot,
    error bars/.cd,y dir=both,y explicit,
    error bar style={plotBlue!30,line width=5pt,line cap=round},
    error mark=none]
    table[x=x,y=med,y error minus expr=\thisrow{med}-\thisrow{lo},
      y error plus expr=\thisrow{hi}-\thisrow{med}]{figure/uep_box_m13.dat};
  \addplot[only marks,mark=*,mark size=1.2pt,draw=plotBlue!60!white,
    fill=white,line width=0.5pt] table[x=x,y=y]{figure/uep_dots_m13.dat};
  \addlegendentry{declared CPIs}
  \addplot[proposed line,mark repeat=1] table[x=x,y=med]{figure/uep_box_m13.dat};
  \addlegendentry{median}
  \node[font=\scriptsize,text=plotInk,anchor=south,inner sep=1pt,fill=white] at (axis cs:1,8.35) {7/9};
  \node[font=\scriptsize,text=plotInk,anchor=south,inner sep=1pt,fill=white] at (axis cs:2,8.35) {9/9};
  \node[font=\scriptsize,text=plotInk,anchor=south,inner sep=1pt,fill=white] at (axis cs:3,8.35) {9/9};
  \node[font=\scriptsize,text=plotInk,anchor=south,inner sep=1pt,fill=white] at (axis cs:4,8.35) {9/9};
\nextgroupplot[xmin=0,xmax=14,ymin=0,ymax=1.03,
  xtick={0,5,10},ytick={0,0.25,0.5,0.75,1},
  yticklabels={0,0.25,0.5,0.75,1},
  xlabel={3D position error [m]},ylabel={empirical CDF},
  title={(b) target RCS},
  legend style={at={(0.97,0.5)},anchor=east,font=\scriptsize,
    row sep=-2pt,inner sep=1.5pt}]
  \addplot[proposed line,const plot,mark repeat=1,mark size=1.3pt]
    table[x=x,y=y]{figure/rcsfig_cdf_0.dat};
  \addlegendentry{$0$\,dBsm}
  \addplot[baseline line,const plot,mark repeat=1,mark size=1.3pt]
    table[x=x,y=y]{figure/rcsfig_cdf_m13.dat};
  \addlegendentry{$-13$\,dBsm}
  \draw[reference line] (axis cs:10,0)--(axis cs:10,1.03);
  \node[font=\scriptsize,text=plotInk,anchor=south west,inner sep=1pt]
    at (axis cs:10.3,0.02) {$10$\,m};
\end{groupplot}
\end{tikzpicture}\end{adjustbox}
\caption{Robustness to (a) UE position error and (b) a $13$\,dB weaker echo on R1 in the digital twin.}
\label{S-fig:robust_supp}
\vspace{3mm}
\begin{adjustbox}{max width=\columnwidth}\begin{tikzpicture}[font=\footnotesize]
\begin{groupplot}[group style={group size=2 by 1,horizontal sep=1.55cm},
  panel axis,clip mode=individual,width=0.5\suppfigw,height=3.7cm,
  title style={yshift=-1pt}]
\nextgroupplot[xmin=0,xmax=3,ymin=0,ymax=40,xtick={0,1,2,3},ytick={0,10,20,30,40},
  axis on top=false,
  xlabel={number of NLOS UEs},ylabel={correct trials},
  title={(a) NLOS, statistical channel},
  legend style={at={(0.03,0.03)},anchor=south west,font=\tiny,
    row sep=-2.5pt,inner sep=1pt,legend image post style={xscale=0.6}}]
  \addplot[plotGray,line width=1.1pt,dash pattern=on 3pt off 2pt,mark=square*,mark size=1.7pt,
    mark options={solid,fill=plotGray}] table[x=n,y=off]{figure/robust_nlos_stat_m13.dat};
  \addlegendentry{no repair}
  \addplot[proposed mark] table[x=n,y=one]{figure/robust_nlos_stat_m13.dat};
  \addlegendentry{one-sided gate}
  \addplot[baseline mark] table[x=n,y=drop]{figure/robust_nlos_stat_m13.dat};
  \addlegendentry{UEs removed}
\nextgroupplot[xmin=0,xmax=4,ymin=0,ymax=10,xtick={0,1,2,3,4},
  ytick={0,2,4,6,8},axis on top=false,
  xlabel={number of NLOS UEs},ylabel={3D position error [m]},
  title={(b) NLOS, digital twin},
  legend style={at={(0.03,0.97)},anchor=north west,font=\tiny,
    row sep=-2.5pt,inner sep=1pt,legend image post style={xscale=0.6}}]
  \addplot[proposed mark] table[x=n,y=ta_first]{figure/robust_nlos_wi_m13.dat};
  \addlegendentry{TA from the UE distance}
  \addplot[baseline mark] table[x=n,y=ta_strong]{figure/robust_nlos_wi_m13.dat};
  \addlegendentry{TA on strongest path}
\end{groupplot}
\end{tikzpicture}\end{adjustbox}
\caption{Robustness to UEs without a direct path in (a) the statistical channel and (b) the digital twin.}
\label{S-fig:robust}
\end{figure}

\subsubsection{UEs Without a Direct Path}\label{S-sec:supp_nlos}

FUSE relies most on a direct path for each UE, and Fig.~\ref{S-fig:robust} removes it. A UE without it references a reflection, which shortens all its target delays and shifts the Doppler of all its paths. The BS can flag such a UE, because its TA exceeds the distance given by its reported position. FUSE flags a UE when $c$ times its TA differs from this distance by more than $13.5$\,m. Removing flagged UEs can leave too few for fusion, so FUSE keeps them and uses the fact that their delays can only be too short. A one-sided gate keeps the upper edge of their delay gate and moves the lower edge $60$\,m earlier, the largest reference excess in the statistical channel. The fusion trims flagged UEs first, and the refinement ignores their residual within this excess.

The statistical channel in Fig.~\ref{S-fig:robust}(a) tests the repair with references up to $60$\,m longer than the LOS. A trial is correct when its position error is within $10$\,m and its ARV error within $5$\,m/s. Without the repair, one NLOS UE does not hurt, since the fusion drops the weakest UE anyway. Two or three NLOS UEs cannot all be dropped, and their shortened delays can fall outside the gate, so only $31$ and $16$ of the $40$ trials are correct. The one-sided gate keeps $38$, $35$, and $37$ trials with one, two, and three NLOS UEs. Removing the flagged UEs keeps only $14$ and $2$ with two and three, because too few UEs remain. A UE whose bias stays below the flag threshold is not flagged and can still shift the position by about $2$\,m.

In the digital twin in Fig.~\ref{S-fig:robust}(b), the NLOS UEs have no direct ray in the ray tracing, and they run without the repair. Their TA either equals the UE distance or follows the strongest path. The TA only centers the search window of the LOS reference, and the receiver takes the strongest arrival inside it in either case, so both settings give similar errors. With up to four NLOS UEs, $7$ to $9$ of the $9$ CPIs are still declared within $10$\,m, while the median error grows from $2.1$\,m without NLOS UEs to about $5.5$\,m. NLOS UEs thus bias the position but do not prevent detection.

\FloatBarrier
\color{black}
\bibliographystyle{IEEEtran}
\bibliography{bib/references}

\begin{thebibliography}{10}
\providecommand{\url}[1]{#1}
\csname url@samestyle\endcsname
\providecommand{\newblock}{\relax}
\providecommand{\bibinfo}[2]{#2}
\providecommand{\BIBentrySTDinterwordspacing}{\spaceskip=0pt\relax}
\providecommand{\BIBentryALTinterwordstretchfactor}{4}
\providecommand{\BIBentryALTinterwordspacing}{\spaceskip=\fontdimen2\font plus
\BIBentryALTinterwordstretchfactor\fontdimen3\font minus \fontdimen4\font\relax}
\providecommand{\BIBforeignlanguage}[2]{{%
\expandafter\ifx\csname l@#1\endcsname\relax
\typeout{** WARNING: IEEEtran.bst: No hyphenation pattern has been}%
\typeout{** loaded for the language `#1'. Using the pattern for}%
\typeout{** the default language instead.}%
\else
\language=\csname l@#1\endcsname
\fi
#2}}
\providecommand{\BIBdecl}{\relax}
\BIBdecl

\bibitem{laeisac}
Y.~Jiang \emph{et~al.}, ``Integrated sensing and communication for low altitude economy: Opportunities and challenges,'' \emph{IEEE Commun. Mag.}, vol.~63, no.~12, pp. 72--78, Dec. 2025.

\bibitem{mimoofdmradar}
B.~Nuss \emph{et~al.}, ``{MIMO-OFDM} radar system for drone detection,'' in \emph{Proc. 18th Int. Radar Symp. (IRS)}, Jun. 2017, pp. 1--9.

\bibitem{isac6g}
N.~Gonz{\'a}lez-Prelcic \emph{et~al.}, ``The integrated sensing and communication revolution for {6G}: Vision, techniques, and applications,'' \emph{Proc. IEEE}, vol. 112, no.~7, pp. 676--723, Jul. 2024.

\bibitem{rel19isac}
Y.~Liu \emph{et~al.}, ``A comprehensive survey of {3GPP} {Release 19} {ISAC} channel modeling: From empirical features to unified methodology and standardized simulator,'' \emph{arXiv:2512.03506}, Dec. 2025.

\bibitem{zhao2025}
C.~Zhao \emph{et~al.}, ``Networked {ISAC}-based {UAV} tracking and handover toward low-altitude economy,'' \emph{IEEE Trans. Wireless Commun.}, vol.~24, no.~9, pp. 7670--7685, Sep. 2025.

\bibitem{tang2025}
J.~Tang \emph{et~al.}, ``Cooperative {ISAC}-empowered low-altitude economy,'' \emph{IEEE Trans. Wireless Commun.}, vol.~24, no.~5, pp. 3837--3853, May 2025.

\bibitem{yan2026asynchronous}
S.~Yan \emph{et~al.}, ``Asynchronous {UAV} trajectory monitoring with multi-{BS} feature fusion in cellular {ISAC},'' \emph{IEEE Trans. Wireless Commun.}, vol.~25, pp. 14\,009--14\,022, 2026.

\bibitem{coopdetect}
X.~Lu \emph{et~al.}, ``Integrated sensing and communication enabled multiple base stations cooperative {UAV} detection,'' in \emph{Proc. IEEE Int. Conf. Commun. Workshops (ICC Workshops)}, Jun. 2024, pp. 1882--1887.

\bibitem{li2025tvt}
R.~Li \emph{et~al.}, ``Joint target assignment and resource allocation for multi-base station cooperative {ISAC} in {AAV} detection,'' \emph{IEEE Trans. Veh. Technol.}, vol.~74, no.~5, pp. 7700--7714, May 2025.

\bibitem{coopbf}
Y.~Zhang \emph{et~al.}, ``Cooperative beamforming design for anti-{UAV} {ISAC} systems,'' \emph{IEEE Trans. Wireless Commun.}, vol.~24, no.~3, pp. 2249--2264, Mar. 2025.

\bibitem{jopanya2025ssb}
P.~Jopanya and D.~P.~M. Osorio, ``Utilizing {5G NR} {SSB} blocks for passive detection and localization of low-altitude drones,'' in \emph{Proc. IEEE 26th Int. Workshop Signal Process. Artif. Intell. Wireless Commun. (SPAWC)}, Jul. 2025, pp. 1--5.

\bibitem{khawaja2026twostage}
W.~Khawaja, A.~M. Alam, and A.~C. Gurbuz, ``A two-stage {5G NR} {ISAC} framework for coarse-to-fine {UAV} detection and tracking,'' in \emph{Proc. IEEE Int. Symp. Spectrum Innov. (DySPAN)}, May 2026, pp. 1--8.

\bibitem{zhou2025}
Z.~Zhou \emph{et~al.}, ``Multi-user {MIMO-OFDM} {ISAC} for low-altitude {UAV} with zero sensing resource allocation,'' \emph{IEEE Trans. Veh. Technol.}, 2026, early access.

\bibitem{bayraktar2026fd}
M.~Bayraktar \emph{et~al.}, ``Integrated monostatic sensing and full-duplex multiuser communication for {mmWave} systems,'' \emph{IEEE Trans. Wireless Commun.}, vol.~25, pp. 10\,904--10\,920, 2026.

\bibitem{behdad2024multistatic}
Z.~Behdad \emph{et~al.}, ``Multi-static target detection and power allocation for integrated sensing and communication in cell-free massive {MIMO},'' \emph{IEEE Trans. Wireless Commun.}, vol.~23, no.~9, pp. 11\,580--11\,596, Sep. 2024.

\bibitem{weiss2004dpd}
A.~J. Weiss, ``Direct position determination of narrowband radio frequency transmitters,'' \emph{IEEE Signal Process. Lett.}, vol.~11, no.~5, pp. 513--516, May 2004.

\bibitem{barshalom2011direct}
O.~Bar-Shalom and A.~J. Weiss, ``Direct positioning of stationary targets using {MIMO} radar,'' \emph{Signal Process.}, vol.~91, no.~10, pp. 2345--2358, Oct. 2011.

\bibitem{haimovich2008mimo}
A.~M. Haimovich, R.~S. Blum, and L.~J. Cimini, ``{MIMO} radar with widely separated antennas,'' \emph{IEEE Signal Process. Mag.}, vol.~25, no.~1, pp. 116--129, Jan. 2008.

\bibitem{gsmpcl}
B.~Knoedler, R.~Zemmari, and W.~Koch, ``On the detection of small {UAV} using a {GSM} passive coherent location system,'' in \emph{Proc. 17th Int. Radar Symp. (IRS)}, May 2016, pp. 1--4.

\bibitem{lte4g}
A.~Taylor and D.~Poullin, ``Drone detection using {4G-LTE}-based passive radar,'' \emph{IEEE Trans. Aerosp. Electron. Syst.}, vol.~61, no.~4, pp. 8804--8820, Aug. 2025.

\bibitem{dlarray}
Y.~Sun \emph{et~al.}, ``An experimental study of passive {UAV} tracking with digital arrays and cellular downlink signals,'' \emph{IEEE Open J. Commun. Soc.}, vol.~6, pp. 3779--3794, 2025.

\bibitem{dopplermultistatic}
C.~Ji \emph{et~al.}, ``{Doppler}-based multistatic drone tracking via cellular downlink signals,'' in \emph{Proc. IEEE Globecom Workshops (GC Wkshps)}, Dec. 2025, pp. 1723--1728.

\bibitem{g5pr}
R.~Maksymiuk \emph{et~al.}, ``{5G} network-based passive radar for drone detection,'' in \emph{Proc. 24th Int. Radar Symp. (IRS)}, May 2023, pp. 1--10.

\bibitem{tnse2026}
T.~Liang \emph{et~al.}, ``{UAV} detection and localization: A {RF}-based framework via multiple stations collaboration,'' \emph{IEEE Trans. Netw. Sci. Eng.}, vol.~13, pp. 5736--5751, 2026.

\bibitem{gsmtbd}
B.~Knoedler, C.~Steffes, and W.~Koch, ``Detecting and tracking a small {UAV} in {GSM} passive radar using track-before-detect,'' in \emph{Proc. IEEE Radar Conf. (RadarConf)}, Sep. 2020, pp. 1--6.

\bibitem{ni2021uplink}
Z.~Ni \emph{et~al.}, ``Uplink sensing in perceptive mobile networks with asynchronous transceivers,'' \emph{IEEE Trans. Signal Process.}, vol.~69, pp. 1287--1300, 2021.

\bibitem{hu2025anchor}
Y.~Hu \emph{et~al.}, ``Anchor points assisted uplink sensing in perceptive mobile networks,'' \emph{IEEE Trans. Commun.}, vol.~73, no.~2, pp. 904--920, Feb. 2025.

\bibitem{li2026uplinkasync}
H.~Li \emph{et~al.}, ``Efficient asynchronous uplink sensing in perceptive mobile networks via accurate delay estimation,'' \emph{IEEE Trans. Cogn. Commun. Netw.}, vol.~12, pp. 454--463, 2026.

\bibitem{bao2026uplink}
J.~Bao \emph{et~al.}, ``Uplink networked sensing via multiuser correlation exploitation,'' \emph{arXiv:2603.16442}, Mar. 2026.

\bibitem{he2026uplink}
R.~He, M.~Tao, and J.~Mo, ``Deep learning-based maneuvering {UAV} tracking in multi-user uplink {ISAC} systems,'' in \emph{Proc. IEEE Int. Conf. Commun. (ICC)}, May 2026, pp. 1--6.

\bibitem{gurung2026srs}
A.~K. Gurung, S.~K. Sathananthan, and S.~R. Pokhrel, ``{5G} {ISAC}-based {UAV} detection and {3-D} tracking using uplink sounding reference signals on an end-to-end {O-RAN} simulation testbed,'' \emph{arXiv:2608.05826}, Aug. 2026.

\bibitem{bistaticasync}
K.~Wu \emph{et~al.}, ``Sensing in bistatic {ISAC} systems with clock asynchronism: A signal processing perspective,'' \emph{IEEE Signal Process. Mag.}, vol.~41, no.~5, pp. 31--43, Sep. 2024.

\bibitem{ratnam2024}
V.~V. Ratnam \emph{et~al.}, ``Optimal preprocessing of {WiFi} {CSI} for sensing applications,'' \emph{IEEE Trans. Wireless Commun.}, vol.~23, no.~9, pp. 10\,820--10\,833, Sep. 2024.

\bibitem{pegoraro2024jump}
J.~Pegoraro \emph{et~al.}, ``{JUMP}: Joint communication and sensing with unsynchronized transceivers made practical,'' \emph{IEEE Trans. Wireless Commun.}, vol.~23, no.~8, pp. 9759--9775, Aug. 2024.

\bibitem{wang2025clock}
Y.~Wang \emph{et~al.}, ``Time-varying offset estimation for clock-asynchronous bistatic {ISAC} systems,'' \emph{IEEE Trans. Wireless Commun.}, vol.~25, pp. 14\,943--14\,957, 2026.

\bibitem{asymov}
G.~Ventura, M.~Rossi, and J.~Pegoraro, ``{AsyMov}: Integrated sensing and communications with asynchronous moving devices,'' \emph{IEEE Trans. Wireless Commun.}, vol.~25, pp. 11\,480--11\,496, 2026.

\bibitem{bsense}
C.~Meng \emph{et~al.}, ``Needle in a haystack: Tracking {UAVs} from massive noise in real-world {5G-A} base station data,'' in \emph{Proc. 24th Annu. Int. Conf. Mobile Syst., Appl., Services (MobiSys)}, Jun. 2026, pp. 14--27.

\bibitem{yang2019}
L.~Yang \emph{et~al.}, ``Joint position and velocity estimation of a moving target in multistatic radar by bistatic range, {TDOA}, and {Doppler} shifts,'' \emph{Int. J. Antennas Propag.}, vol. 2019, p. 4943872, Nov. 2019.

\bibitem{kang2023}
X.~Kang \emph{et~al.}, ``An efficient hybrid multi-station {TDOA} and single-station {AOA} localization method,'' \emph{IEEE Trans. Wireless Commun.}, vol.~22, no.~8, pp. 5657--5670, Aug. 2023.

\bibitem{aerpaw}
C.~Dickerson \emph{et~al.}, ``Impact of altitude, bandwidth, and {NLOS} bias on {TDOA}-based {3D UAV} localization: Experimental results and {CRLB} analysis,'' in \emph{Proc. IEEE Int. Conf. Commun. Workshops (ICC Workshops)}, Jun. 2025, pp. 671--677.

\bibitem{fuseconf}
W.~Huang \emph{et~al.}, ``Fuse-then-detect for passive {UAV} localization using multi-{UE} {5G} uplink signals,'' in \emph{Proc. IEEE 1st Annu. Integr. Sens. Commun. Conf. (ISAC)}, Nov. 2026, accepted.

\bibitem{srs38211}
{3GPP}, ``{NR}; {P}hysical channels and modulation,'' 3GPP, Technical Specification (TS) 38.211, version 19.5.0, Sep. 2026.

\bibitem{ta38213}
------, ``{NR}; {P}hysical layer procedures for control,'' 3GPP, Technical Specification (TS) 38.213, version 19.5.0, Sep. 2026.

\bibitem{mdmodel}
H.~C.~A. Costa \emph{et~al.}, ``Modeling micro-{Doppler} signature of multi-propeller drones in distributed {ISAC},'' \emph{IEEE J. Sel. Topics Electromagn. Antennas Propag.}, vol.~1, no.~1, pp. 208--222, Sep. 2025.

\bibitem{weitwc}
J.~Wei \emph{et~al.}, ``{UAV}'s rotor micro-{Doppler} feature extraction using integrated sensing and communication signal: Algorithm design and testbed evaluation,'' \emph{IEEE Trans. Wireless Commun.}, vol.~24, no.~12, pp. 10\,166--10\,182, Dec. 2025.

\bibitem{ritchie2016}
M.~Ritchie \emph{et~al.}, ``Monostatic and bistatic radar measurements of birds and micro-drone,'' in \emph{Proc. IEEE Radar Conf. (RadarConf)}, May 2016, pp. 1--5.

\bibitem{rahman2018}
S.~Rahman and D.~A. Robertson, ``Radar micro-{Doppler} signatures of drones and birds at {K}-band and {W}-band,'' \emph{Sci. Rep.}, vol.~8, no.~1, p. 17396, Nov. 2018.

\bibitem{pos38305}
{3GPP}, ``{NG Radio Access Network} ({NG-RAN}); {S}tage 2 functional specification of {User Equipment} ({UE}) positioning in {NG-RAN},'' 3GPP, Technical Specification (TS) 38.305, version 19.3.0, Sep. 2026.

\bibitem{tr38901}
------, ``Study on channel model for frequencies from 0.5 to 100 {GHz},'' 3GPP, Technical Report (TR) 38.901, Release 19, 2025.

\bibitem{ts22137}
------, ``Integrated sensing and communication,'' 3GPP, Technical Specification (TS) 22.137, version 19.1.0, Release 19, Jan. 2026.

\end{thebibliography}
\end{document}